\documentclass[a4paper,english,cleveref,autoref,thm-restate,numberwithinsect]{lipics-v2021}

\usepackage{thmtools}
\usepackage{xspace}
\AtBeginDocument{%
}

\usepackage[textwidth=23mm,textsize=scriptsize]{todonotes}

\newcommand\Ifthen[2]{{#1}\,?\,{#2}}
\newcommand\Ifthenelse[3]{{#1}\,?\,{#2}:{#3}}
\newcommand\Sum[1]{{\textstyle\sum_{#1}}}
\newcommand\Prod[1]{{\textstyle\prod_{#1}}}
\newcommand\zero{\mathbf{0}}
\newcommand\one{\mathbf{1}}
\newcommand\N{\mathbb{N}}

\newcommand\Weights{\mathsf{R}}
\newcommand\Variables{\mathcal V}

\newcommand\multiset[1]{\{\!\{#1\}\!\}}
\newcommand\etams{\widetilde\eta}
\newcommand{\suff}[1]{\mathsf{suff}(#1)}
\def\val(#1,#2){\mathsf{val}_{#1}(#2)}
\newcommand{\sem}[1]{[\![ #1 ]\!]}
\def\stepsem#1(#2,#3){[\![ #1 ]\!]^{#2}_{#3}}
\def\usem#1(#2,#3){[\![ #1 ]\!]^{#2}_{#3}}
\def\wsem#1(#2,#3,#4){[\![ #1 ]\!]^{#2}_{#3,#4}}
\newcommand{\True}{\top}
\newcommand{\False}{\bot}
\newcommand{\alphabet}{\Sigma}
\newcommand{\fst}{\mathsf{fst}}
\newcommand{\lst}{\mathsf{lst}}
\newcommand{\Fst}{\mathsf{Fst}}
\newcommand{\Lst}{\mathsf{Lst}}
\newcommand{\pos}[1]{\mathsf{pos}(#1)}
\newcommand{\Free}[1]{\mathsf{free}(#1)}
\newcommand\restrict{{\upharpoonright}}
\newcommand{\LTL}{\ensuremath{\mathsf{LTL}}\xspace}
\newcommand{\MSO}{\ensuremath{\mathsf{MSO}}\xspace}
\newcommand{\stepMSO}{\ensuremath{\mathsf{step\text{-}wMSO}}\xspace}
\newcommand{\wMSO}{\ensuremath{\mathsf{core{-}wMSO}}\xspace}
\newcommand{\LDL}{\ensuremath{\mathsf{LDL}}\xspace}
\newcommand{\wLDL}{\ensuremath{\mathsf{wLDL}}\xspace}
\newcommand{\FO}{\ensuremath{\mathsf{FO}}\xspace}
\newcommand{\stepFO}{\ensuremath{\mathsf{step\text{-}wFO}}\xspace}
\newcommand{\wFO}{\ensuremath{\mathsf{wFO}}\xspace}
\newcommand{\wFOfull}{\ensuremath{\mathsf{wFO}^{\mathsf{full}}}\xspace}
\newcommand{\stepLTL}{\ensuremath{\mathsf{step\text{-}wLTL}}\xspace}
\newcommand{\wLTLf}{\ensuremath{\mathsf{wLTL}_f}\xspace}
\newcommand{\wLTLb}{\ensuremath{\mathsf{wLTL}_b}\xspace}
\newcommand{\wLTLs}{\ensuremath{\mathsf{wLTL}_s}\xspace}
\newcommand{\wLTL}{\ensuremath{\mathsf{wLTL}}\xspace}
\newcommand{\wLTLmx}{\ensuremath{\mathsf{wLTL}{-}\times}\xspace}
\newcommand{\wLTLfull}{\ensuremath{\mathsf{wLTL}^{\mathsf{full}}}\xspace}
\newcommand{\nextp}[1]{\mathsf{next}^{+}(#1)}
\newcommand{\prevp}[1]{\mathsf{prev}^{+}(#1)}
\newcommand{\test}[1]{\mathsf{test}(#1)}
\newcommand{\stay}{\mathsf{stay}}
\newcommand{\existsp}[1]{\langle #1\rangle}
\newcommand{\fwpm}[1]{\langle #1\rangle} 
\newcommand{\bwpm}[1]{\langle #1\rangle^{-1}} 
\newcommand{\nU}{\mathbin{\mathsf{U}}}
\newcommand{\nS}{\mathbin{\mathsf{S}}}
\newcommand{\Z}{\mathbin{\mathsf{Z}}}	
\newcommand{\X}{\operatorname{\mathsf{X}}}
\newcommand{\Y}{\operatorname{\mathsf{Y}}}
\newcommand{\F}{\operatorname{\mathsf{F}}}
\newcommand{\G}{\operatorname{\mathsf{G}}}
\newcommand{\nP}{\operatorname{\mathsf{P}}}

\newcommand{\Next}{\mathsf{next}}
\newcommand{\prev}{\mathsf{prev}}

\newcommand{\wX}[2]{{#1}\mathbin{\mathsf{X}}{#2}}
\newcommand{\wY}[2]{{#1}\mathbin{\mathsf{Y}}{#2}}
\newcommand{\wU}[2]{{#1}\mathbin{\mathsf{U}}{#2}}
\newcommand{\wS}[2]{{#1}\mathbin{\mathsf{S}}{#2}}
\newcommand{\wF}[1]{\operatorname{\mathsf{F}}{#1}}
\newcommand{\wG}[1]{\operatorname{\mathsf{G}}{#1}}
\newcommand\precdot{\mathrel{{\prec}\!{\cdot}}}

\title{Kamp Theorems for Semiring-Weighted \LTL}

\author{Balder ten Cate}{ILLC, University of Amsterdam}{b.d.tencate@uva.nl} {https://orcid.org/0000-0002-2538-5846}{}

\author{Paul Gastin}{Université Paris-Saclay, ENS Paris-Saclay, CNRS, LMF, 91190, Gif-sur-Yvette, France}{paul.gastin@lmf.cnrs.fr}{https://orcid.org/0000-0002-1313-7722}{}



\authorrunning{Balder ten Cate, Paul Gastin} 
\Copyright{Balder ten Cate, Paul Gastin} 

\hideLIPIcs  
\nolinenumbers

\begin{document}

\maketitle

\begin{abstract}
  Kamp’s theorem characterizes linear temporal logic (\LTL) by its expressive equivalence with
  first-order logic (\FO) over words. We establish semiring-weighted counterparts of both its
  sentence and one-free-variable versions over finite words.
	Weighted \LTL is defined using sums, products, weighted temporal modalities, 
	moving both backward and forward, and Boolean \LTL tests that may inspect both past and future.
	Over arbitrary semirings, including noncommutative ones, weighted \FO formulas with one free
	variable are expressively equivalent to \emph{separated} weighted \LTL formulas, 
	moreover, weighted \FO sentences are expressively equivalent to weighted \LTL formulas evaluated
	at the first position, using only weighted forward modalities and Boolean \LTL tests.
	Over commutative semirings, full weighted \LTL is expressively equivalent to weighted \FO,
	both for sentences and one-free-variable.
	Our proofs build on a decomposition of first-order
  formulas into chains of temporal programs, which also gives a self-contained proof of the
  classical theorem. We lift this decomposition to the weighted setting while preserving
  multiplicities and the order of multiplication. We also establish limitations of these
  equivalences: over noncommutative semirings, weighted \LTL formulas that are not \emph{separated}
  can exceed the expressive power of weighted first-order logic, and even over the commutative
  semiring of the natural numbers, Boolean past tests cannot in general be eliminated.
\end{abstract}

\section{Overview}
\label{sec:overview}

Linear temporal logic (\LTL) describes properties of temporal sequences, such as 
runs of a system,  using modalities that refer to the future
and the past. It is a fundamental formalism in logic, verification, and language theory.
Kamp's theorem characterizes its expressive power in classical model-theoretic terms:  \LTL
has exactly the expressive power of first-order logic (\FO). In a bit more
detail,  \LTL formulas, over a fixed finite alphabet $\Sigma$, are 
generated by
\begin{align}
  \varphi &::= \True
    \mid a 
    \mid \neg\varphi
    \mid \varphi\vee\varphi
    \mid \varphi\wedge\varphi
    \mid \X\varphi
    \mid \varphi\nU\varphi
    \mid \Y\varphi
    \mid \varphi\nS\varphi 
    \qquad a\in\alphabet.
  \tag{\LTL}\label{eq:overview-ltl}
\end{align}
In this paper, \LTL formulas are interpreted over nonempty 
finite words $w\in\alphabet^+$. 
Here $\X$ and $\Y$ are next and previous, while $\nU$ and $\nS$ are future until and past since.
Note that $\F\varphi$ and $\nP\varphi$ can be treated as shorthand for $\top\nU\varphi$ and $\top\nS\varphi$, respectively.
A \emph{future} LTL formula is one that does not contain $\Y$ or $\nS$.
For later comparison, we recall two forms of Kamp's theorem.  Here, first-order formulas
are interpreted over the ordered set of positions of the finite word, with unary predicates for
letters.

\begin{theorem}[Kamp's theorem~\cite{Kamp68}, over finite words]
\label{thm:overview-boolean-kamp}
  ~\begin{description}
	  \item[one-free-variable] For every \FO formula $\phi(x)$ with at most one free variable there is
	  an equivalent \LTL formula $\varphi$, in the sense that $w,\nu\models\phi(x)$ iff
	  $w,\nu(x)\models\varphi$.
	  Conversely, every \LTL formula has an equivalent one-free-variable \FO translation.

	  \item[sentences] Every \FO sentence is equivalent to a future \LTL formula evaluated at the first position. Every \LTL formula evaluated at the first position defines a \FO sentence.
  \end{description}
\end{theorem}

\begin{example}
  The first-order formula $\phi(x)=\exists y\,(x\leq y\wedge a(y))$
  says that the current position $x$ has an $a$-position at or after it.  Its equivalent
  \LTL formula is $\F a=\True\nU a$.
  Thus, for every word $w$ and variable assignment $\nu$, we have that
  $w,\nu\models\phi(x)$ iff $w,\nu(x)\models\F a$.
\end{example}

Kamp's theorem for sentences says that a language is definable in first-order logic iff it
is definable in \LTL. There are other characterizations such as star-free
languages, or languages recognized by finite aperiodic monoids, or languages accepted by
counter-free automata. For more details, we refer the reader to the survey~\cite{DiGa08Thomas} on
first-order definable languages.

\medskip

\emph{Semiring-weighted logics} generalize classical logics by replacing Boolean truth values
with values in a semiring.
Addition aggregates alternative witnesses, while
multiplication combines conjunctive contributions, allowing formulas to describe
counts, costs, multiplicities, formal languages, etc.  This naturally raises a weighted
version of Kamp's question: \emph{how do semiring-weighted first-order and temporal logics
compare in expressive power?}

To make this precise, fix an arbitrary semiring $(\Weights,+,\times,\zero,\one)$. Weighted
sentences map each word to an element of $\Weights$.
We use the syntax and semantics of \emph{weighted first-order logic} as defined by Droste and
Gastin in~\cite{DrosteGastin2019}.  
We refer the reader to \Cref{sub:wFO-history} for historical remarks explaining how
\wFO arose, why it is a natural yardstick of expressive power for weighted logics,
and why the syntax and semantics are defined the way they are below.
Formulas of \wFO are built from value expressions (\stepFO) by summing over first-order variables
and taking ordered products over first-order variables:
\begin{align}
  \alpha &::= r \mid \Ifthenelse{\varphi}{\alpha}{\alpha} \qquad r\in \Weights,
  \tag{\stepFO}\label{eq:overview-step-wFO}\\
  \Phi &::= \alpha \mid 
  \Prod{x}\alpha
  \mid \Sum{x}\Phi
  \mid \Phi+\Phi
  \mid \Ifthenelse{\varphi}{\Phi}{\Phi},
  \tag{\wFO}\label{eq:overview-wfo}
\end{align}
In this grammar, the tests $\varphi$ occurring in if-then-else expressions
$\Ifthenelse{\varphi}{\alpha}{\alpha}$ or $\Ifthenelse{\varphi}{\Phi}{\Phi}$ are Boolean\footnote{The classical or ordinary formulas (\FO, \MSO or \LTL) are called \emph{Boolean} since they are evaluated in the Boolean semiring and take Boolean values.} 
first-order formulas, possibly with free variables. 

Both \stepFO and \wFO formulas denote a semiring value on a word, possibly relative to a variable
assignment for its free variables. The formal semantics of \wFO is given in
\Cref{tab:wfo-semantics}.

\begin{example}
\label{ex:overview-wfo-pg}
  Let the semiring be $\N_{+,\times}=(\N,+,\times,0,1)$. The following \wFO formula with one free
  variable $x$ counts the number of $b$-positions in the suffix starting at $x$:
  \[
    B(x)=\Sum{z}\Ifthenelse{(x\leq z\wedge b(z))}{\one}\zero.
  \]
\end{example}
 
Over arbitrary semirings, \wFO captures precisely the recognizing power of aperiodic polynomially
ambiguous weighted automata~\cite{DrosteGastin2019}.

Given that semirings include a product operation $\times$, it is natural to extend $\wFO$ with a
corresponding binary operator. We will denote this extension by $\wFO(\times)$ and we will refer to
the $\times$ operator as \emph{Hadamard product}, since it can be viewed as applying the product
operation pointwise to two semiring-valued functions.
Over non-commutative semirings, $\wFO(\times)$ formulas may define functions which cannot be computed with weighted automata (see \Cref{sub:wfo_and_hadamard_product}), which explains why the Hadamard product is not an operator of \wFO.
On the other hand, over commutative semirings, functions defined by weighted automata \emph{are} closed under Hadamard product. Similarly, \wFO and $\wFO(\times)$ do have the same expressive
power over commutative semirings (\Cref{prop:wfo-products}).

\medskip

Our goal in this paper is to generalize Kamp's theorem to the weighted setting. To this aim, and by
analogy to \wFO, we define \wLTL with weighted modalities as follows:
\begin{align}
  \alpha &::= r \mid \Ifthenelse{\varphi}{\alpha}{\alpha} \qquad r\in\Weights,
    \tag{\stepLTL}\label{eq:overview-step-wLTL}\\
  \Psi &::= \alpha
    \mid \wX{\alpha}{\Psi}
    \mid \wU{\alpha}{\Psi}
    \mid \wY{\alpha}{\Psi}
    \mid \wS{\alpha}{\Psi}
    \mid \Psi+\Psi
    \mid \Psi\times\Psi
    \mid \Ifthenelse{\varphi}{\Psi}{\Psi}.
  \tag{\wLTL}\label{eq:overview-wltl}
\end{align}
where $\varphi$ is any (Boolean) \LTL formula which may use both past
($\Y$ or $\nS$) and future ($\X$ or $\nU$) Boolean \LTL modalities.
The first argument $\alpha$ of a weighted modality ($\wX{\alpha}{\psi}$, $\wU{\alpha}{\psi}$, $\wY{\alpha}{\psi}$ and $\wS{\alpha}{\psi}$)
must be a step expression and hence cannot itself contain weighted modalities. 
Step formulas and formulas of \wLTL are interpreted on a pointed word, that is,
on a word together with a current position, and return a value in the semiring $\Weights$. We write
$\stepsem{\alpha}(w,i)$ for step expressions and $\usem{\Psi}(w,i)$ for weighted \LTL formulas.
A constant formula $r$ has constant value $r$ at every position.
The complete semantics is given in \Cref{tab:wltl-semantics}.

\begin{example}
  As in \Cref{ex:overview-wfo-pg}, let the semiring be
  $\N_{+,\times}$.  Evaluated at a position $i$, the formula
	$\wU{\one}{(\Ifthenelse{b}{\one}\zero)}$
  counts the number of $b$-positions in the suffix $w[i,|w|]$.
\end{example}

It is not difficult to see that, over the Boolean semiring $(\{0,1\},\lor,\land,0,1)$, \wLTL is
equivalent in expressive power to ordinary (Boolean) \LTL.

Over arbitrary semirings, \wLTL is expressively contained in $\wFO(\times)$ (\Cref{prop:wltl-to-wfo-times}).
It turns out that \wLTL may express functions which cannot be computed with weighted automata, and a fortiori cannot be defined in \wFO. This holds even for the fragment \wLTLmx of \wLTL not using the Hadamard product $\Psi\times\Psi$ (see \Cref{ex:wltl-not-in-wAutomata}).
Therefore, towards the extension of Kamp's theorem to \wFO, we consider several fragments of \wLTL. 

The \emph{forward} fragment \wLTLf is obtained from \wLTL by removing Hadamard product and the weighted backward modalities ($\wY{\alpha}{\psi}$ and $\wS{\alpha}{\psi}$). Similarly, the \emph{backward} fragment \wLTLb is obtained from \wLTL by removing Hadamard product and the weighted forward modalities ($\wX{\alpha}{\psi}$ and $\wU{\alpha}{\psi}$). Finally, the \emph{separated} fragment is obtained by taking finite sums of formulas of the form $\Psi\times\alpha\times\Phi$ with $\Psi\in\wLTLb$, $\alpha\in\stepLTL$ and $\Phi\in\wLTLf$.

We can now state our main result:

\begin{theorem}[Weighted Kamp theorem over finite words]
\label{thm:weighted-kamp-general}
  Over arbitrary semirings,
	\begin{description}
	  \item[(one-free-variable)] For every \wFO formula $\Phi(x)$ with at most one free variable there
	  is an equivalent \wLTLs formula $\Phi^\sharp$, in the sense that
	  $\usem{\Phi}(w,\nu)=\usem{\Phi^\sharp}(w,{\nu(x)})$. Conversely, every \wLTLs formula has an
	  equivalent one-free-variable \wFO translation.

	  \item[(sentences)] Every \wFO sentence $\Phi$ is equivalent to a \wLTLf formula $\Phi^\sharp$
	  evaluated at the first position, i.e., $\usem{\Phi}(w,)=\usem{\Phi^\sharp}(w,1)$.
		Conversely every \wLTLs formula evaluated at the first position defines a \wFO sentence.
  \end{description}
\end{theorem}

\Cref{thm:overview-boolean-kamp} follows from \Cref{thm:weighted-kamp-general} by taking as
semiring the Boolean semiring.

Here, it is important that \wLTL does not allow arbitrary formula nesting in the left argument of
weighted modalities, as this would require arbitrary nested products ($\Prod{x}$) which are not
allowed in \wFO.
Notice also that, \wLTLf is not pure-future: the weighted next and until modalities only move
forward, but the tests $\varphi$ may use Boolean future and past \LTL modalities. This is
important: as shown in \Cref{sub:pure_future_weighted_ltl}, the pure-future fragment of \wLTLf is not expressively complete with respect to \wFO sentences.

To prove \Cref{thm:weighted-kamp-general}, we establish something stronger: every \wFO formula $\Phi(x_1, \ldots, x_n)$ with free variables is expressively equivalent to a finite sum of \wLTLf-chains (\Cref{thm:wfo-to-wltl-chains}), where a \emph{\wLTLf-chain}, intuitively speaking, specifies a linear order on the variables $x_1, \ldots, x_n$ together with constraints  expressed via \wLTLf on the individual segments of this ordering.

\medskip

When the semiring is \emph{commutative}, more classes coincide in expressive power. 

\begin{theorem}[Commutative weighted Kamp theorem over finite words]
	\label{thm:weighted-kamp-commutative}
	Over commutative semirings, the following weighted logics are expressively equivalent:
	\begin{align*}
		\wFO &\equiv \wLTLs \equiv \wLTL \equiv \wFO(\times) \tag{one-free-variable}  \\
		\wFO &\equiv \wLTLf \equiv \wLTL \equiv \wFO(\times) \tag{sentences}  
	\end{align*} 
	where, for sentences, \wLTLf and \wLTL formulas are evaluated at the first position.
\end{theorem}

On the other hand, removing the Hadamard product from \wLTL reduces its expressive power, even over commutative semirings (see \Cref{prop:wltl-product-separation}).

\medskip

Gabbay's \emph{separation} theorem~\cite{GabbayPSS80,Gabbay89} states that
every LTL formula is equivalent to a Boolean combination of pure-past formulas
and pure-future formulas. In particular, it follows that 
every \LTL formula is equivalent, when evaluated at the first position of words, to a 
pure-future \LTL formula. 
These facts do \emph{not} hold, in their analogous form, for \wLTL
over arbitrary or even commutative semirings.
Indeed, we show something stronger in \Cref{sub:pure_future_weighted_ltl}: over the semiring
$\mathbb{N}_{+,\times}$, there is a \wLTLf formula that is not equivalent at first positions to a
pure-future \wLTLf formula (even allowing Hadamard product).

\subparagraph{Related Work}

Fragments of weighted \FO and weighted \LTL were studied in a series of papers by Mandrali and
Rahonis \cite{MandraliRahonis-CAI2013,MandraliRahonis-ActaInf2014,MandraliRahonis-ActaC15}. In
these papers, \emph{restrictions} of weighted \FO and weighted \LTL are proved to be equivalent
over \emph{idempotent} and \emph{commutative} semirings. These are rather strong restrictions on
the semiring. In particular, we do not need to preserve multiplicities in idempotent semirings,
which in general results in much simpler constructions. Also, to get equivalent fragments, the
weighted logics of Mandrali and Rahonis are more restricted than what we define in this paper. For
weighted \LTL, their step formulas only use \emph{pure-future} Boolean \LTL tests (we show in
\Cref{sub:pure_future_weighted_ltl} that pure-future \wLTLf is strictly less expressive than \wLTLf.)
For weighted \FO, they restrict the
universal first-order quantification $\forall x\,\psi$ to a strict subclass of \stepFO,
intuitively, the value of $\psi$ in a segment of the word only depends on its current letter and
not on an arbitrary Boolean \FO formula.

Weighted linear dynamic logic (\wLDL) was introduced and studied by Droste, Grabolle and Rahonis in
\cite{DrosteGrabolleRahonis-IJFCS24}. They prove that \wLDL is expressively equivalent with weighted rational expressions, hence also with weighted automata.
The classic linear dynamic logic (\LDL) is incomparable with our \LTL programs: on one hand, \LDL allows iteration $\pi^*$ on arbitrary programs $\pi$ whereas we restrict iteration to $\nextp{\varphi}$, but on the other hand, the test formulas $\varphi$ in \LDL are \emph{future} only (not using $\Y$ or $\nS$) whereas we use the full power of past and future \LTL in our tests. 
The \emph{weighted} extension of \LDL has another major difference with our weighted \LTL programs in the semantics of composition (concatenation) of weighted programs. Concatenation $\rho_1\cdot\rho_2$ in \wLDL splits the input word $w=uv$ and relativizes the evaluation of $\rho_1$ to the prefix $u$ and of $\rho_2$ to the suffix $v$, whereas our semantics identifies the split with a position assigned to a variable and \emph{does not relativize} the model to a prefix/suffix. This is a major difference since our test formulas may always scan the whole word.
Section 6 in \cite{DrosteGrabolleRahonis-IJFCS24} is devoted to the comparison of \wLDL with other weighted logics. Interestingly they consider a restricted version of weighted \LTL which corresponds to our pure-future \wLTLf \emph{with} Hadamard product. They prove that this weighted logic is expressively contained in weighted \FO with Hadamard product (called restricted weighted \FO in \cite{DrosteGrabolleRahonis-IJFCS24}).

\subparagraph{Outline}
In \Cref{sec:unweighted}, we give a self-contained proof of the classical Kamp theorem based on a decomposition of \FO formulas into chains of temporal programs. In \Cref{sec:weighted-fo}, we recall weighted \FO logic and discuss its origins and expressive power. 
In \Cref{sec:weighted-ltl}, we define weighted \LTL and some of its important fragments. We show how weighted \LTL embeds in \wFO. 
In \Cref{sec:weighted_kamp_theorem}, we lift the chain decomposition to the weighted setting and prove our weighted Kamp theorem. 
In \Cref{sec:expressive_power_of_fragments_of_wltl}, we study the expressive power of fragments of \wLTL. We show that 
Gabbay’s separation theorem fails in the weighted setting. 
In \Cref{sec:discussion}, we discuss directions for future research. Detailed proofs are given in the appendix.

\section{A proof of Kamp's theorem in the unweighted setting} 
\label{sec:unweighted}

This section presents a self-contained proof of Kamp's theorem for finite words.
Besides giving a new, simple and 
accessible proof of this classic result, it also prepares the ground for our
weighted extensions. In particular, some of the material recorded
in this section will be used directly in the later weighted construction.  
Proofs for the statements in this section can be found in
Appendix~\ref{app:unweighted}.

\medskip

We work over nonempty finite words $w\in\alphabet^+$, with positions
$\pos{w}=\{1,\ldots,|w|\}$. We define below classic \LTL formulas, corresponding to first-order formulas with one implicit free variable, but also \LTL programs, corresponding to first-order formulas with two implicit free variables. Chains of such programs are essential for our proof of Kamp's theorem since they can be used to represent \FO formulas with several free variables, see \Cref{def:ltl-order-type-chain-pg}.

\begin{definition}
\label{def:ltl-programs}
  \LTL formulas $\varphi$ and \LTL programs $\pi$ are generated by
  \begin{align*}
    \varphi &::= \True \mid a \mid \neg\varphi \mid \varphi\vee\varphi \mid \varphi\wedge\varphi
      \mid \X\varphi \mid \varphi\nU\varphi \mid \Y\varphi \mid \varphi\nS\varphi,
			\qquad a\in\alphabet
      \tag{\LTL formulas}
			\\
    \pi &::= \test{\varphi} \mid \nextp{\varphi} \mid \prevp{\varphi}
      \mid \pi;\pi \mid \pi\cup\pi,
      \tag{\LTL programs}
  \end{align*}
\end{definition}

Notice that the two sorts of formulas are not mutually recursive and that, for LTL formulas, this matches the usual definition. Formulas are evaluated at one position. 
Atomic and Boolean semantics are standard: $\True$ means \emph{true} and $w,i\models a$ if the $i$th letter of $w$ is $a$.  The temporal modalities have their usual non-strict semantics, given
in \Cref{tab:ltl-program-semantics}.
Programs are evaluated at a pair of positions, as in \Cref{tab:ltl-program-semantics}.

\begin{table}[t]
	\begin{align*}
    w,i &\models\X\varphi &&\text{if } i<|w| \text{ and } w,i+1\models\varphi,\\
    w,i &\models\Y\varphi &&\text{if } i>1 \text{ and } w,i-1\models\varphi,\\
    w,i &\models\varphi\nU\psi &&\text{if } w,j\models\psi \text{ for some } i\leq j\leq|w| 
		  \text{ and } w,k\models\varphi \text{ for all } i\leq k<j,\\
    w,i &\models\varphi\nS\psi &&\text{if } w,j\models\psi \text{ for some } 1\leq j\leq i 
		  \text{ and } w,k\models\varphi \text{ for all } j<k\leq i,\\[2pt]
    w,i,j &\models\test{\varphi} &&\text{if } i=j \text{ and } w,i\models\varphi,\\
    w,i,j &\models\nextp{\varphi} &&\text{if } i<j \text{ and } w,k\models\varphi
      \text{ for all } i<k<j,\\
    w,i,j &\models\prevp{\varphi} &&\text{if } j<i \text{ and } w,k\models\varphi
      \text{ for all } j<k<i,\\
    w,i,j &\models\pi;\rho &&\text{if } w,i,k\models\pi \text{ and } w,k,j\models\rho 
		  \text{ for some } k\in\pos{w},\\
    w,i,j &\models\pi\cup\rho &&\text{if } w,i,j\models\pi \text{ or } w,i,j\models\rho \,.
	\end{align*}
  \caption{Semantics of \LTL formulas and programs.}
  \label{tab:ltl-program-semantics}
\end{table}

The usual \emph{eventually} and \emph{always} modalities are defined by $\F\varphi=\True\nU\varphi$
and $\G\varphi=\neg\F\neg\varphi$.
We use the constants $\False=\neg\True$ (false), $\Fst=\neg\Y\True$ and $\Lst=\neg\X\True$ for the first and last positions of the word.
We use $\stay=\test{\True}$, $\Next=\nextp{\False}$, $\prev=\prevp{\False}$,
$\Next^+=\nextp{\True}$, $\prev^+=\prevp{\True}$,
$\Next^*=\stay\cup\Next^+$, $\prev^*=\stay\cup\prev^+$.

We also define \emph{program modalities} $\existsp{\pi}\varphi$ where $\pi$ is an \LTL 
program and $\varphi$ an \LTL formula. The meaning is that, from the current position, we 
may follow the program $\pi$ and reach a position satisfying $\varphi$. Formally
\[
  w,i\models\existsp{\pi}\varphi
  \text{ if }
  w,i,j\models\pi \text{ and } w,j\models\varphi \text{ for some } j\in\pos{w}.
\]
Adding program modalities $\existsp{\pi}\varphi$ to the syntax of \LTL formulas does not 
increase their expressive power. 

\begin{restatable}
{lemma}{ltlprogramcollapse}
\label{lem:ltl-program-collapse}
  For every \LTL program $\pi$ and every \LTL formula $\varphi$, there is an \LTL formula
  equivalent to $\existsp{\pi}\varphi$.
\end{restatable}

\begin{definition}[Forward and backward programs]
\label{def:forward-backward}
  An \LTL program is \emph{forward} if no $\prevp{\varphi}$ occurs.  
  Dually, an \LTL program is \emph{backward} if no $\nextp{\varphi}$ occurs.
\end{definition}

In a forward program, an \LTL formula $\varphi$ occurring inside $\test{\varphi}$ or $\nextp{\varphi}$ may itself use past modalities $\Y,\nS$.  Thus forward \LTL programs move only forward at the program level, but their tests may inspect both past and future.

In order to translate \FO formulas to \LTL inductively, we need a way to handle \FO formulas with several free variables. 
\emph{Program chains} let us represent such formulas in \LTL by
decomposing a word into consecutive intervals.  This is the technical form of the Boolean
result that will later be lifted to the weighted setting.

\begin{definition}[Order types]
\label{def:order-type}
  Let $X$ be a finite set of first-order variables.
  An \emph{order type} $\tau$ for $X$ is a total preorder $\preceq_\tau$ on
  $\widehat{X}=X\cup\{\fst,\lst\}$
  such that $\fst\preceq_\tau\lst$ and $\fst\preceq_\tau x\preceq_\tau\lst$ for each $x\in X$.

  For each order type $\tau$, let $\chi_\tau(X)$ be the \FO formula given by
  the conjunction of the following conditions, for each $x,y\in X$:
  \begin{enumerate}
    \item $\exists u \exists v (u<v)$ if $\fst\prec_\tau\lst$, and
    $\forall u \forall v (u=v)$ otherwise.
    \item $\exists u\,(u<x)$ if $\fst\prec_\tau x$, and
    $\forall u\,(x\leq u)$ otherwise.
    \item $\exists u\,(x<u)$ if $x\prec_\tau\lst$, and
    $\forall u\,(u\leq x)$ otherwise.
    \item $x<y$ if $x\prec_\tau y$, $x=y$ if $x=_\tau y$, and
    $y<x$ if $y\prec_\tau x$.
  \end{enumerate}
  A valuation $\nu\colon\Variables\to\pos{w}$ where $X\subseteq\Variables$ is
  \emph{compatible} with $\tau$ if $w,\nu\models\chi_\tau$.  
\end{definition}

Each valuation is compatible with exactly one order type.

\begin{definition}[\LTL chains]
\label{def:ltl-order-type-chain-pg}
  Let $X$ be a finite set of first-order variables.  Let $\tau$ be an order type for $X$
  with $\fst\prec_\tau\lst$.  Let $C_0\prec_\tau C_1\prec_\tau\cdots\prec_\tau C_M$ be the
  equivalence classes of $\preceq_\tau$ on $\widehat X=X\cup\{\fst,\lst\}$, listed in
  increasing order.  An \emph{\LTL $\tau$-chain} is a sequence
  $\overline{\pi}=(\pi_1,\ldots,\pi_M)$ of \emph{forward} \LTL programs.

  Let $w$ be a word and $\nu\colon\Variables\to\pos{w}$ be a valuation with
  $X\subseteq\Variables$.  
  Write $\widehat\nu$ for the extension of $\nu$ to
  $\widehat\Variables=\Variables\cup\{\fst,\lst\}$ with $\widehat\nu(\fst)=1$ and
  $\widehat\nu(\lst)=|w|$.
  The semantics of the \LTL $\tau$-chain $\overline{\pi}$ is defined as follows.
  If $\nu$ is not compatible with $\tau$, then $w,\nu\not\models\overline{\pi}$. 
  Otherwise, choose a representative $a_m\in C_m$ for each $0\leq m\leq M$.
  Then $w,\nu\models\overline{\pi}$ if
  $w,\widehat\nu(a_{m-1}),\widehat\nu(a_m)\models\pi_m$ for each $1\leq m\leq M$.
  Compatibility of $\nu$ with $\tau$ ensures that this is well defined. 
\end{definition}

The next theorem establishes an expressive equivalence between \FO formulas
and \LTL chains.
We use first-order logic over words with variables ranging over positions, atomic letter
predicates $P_a(x)$, order atoms $x\leq y$, Boolean connectives, and quantifiers.  

\begin{restatable}[\FO decomposition into \LTL chains]{theorem}{fodecomposition}
\label{thm:fo-decomposition}
  Let $X$ be a finite set of first-order variables.  Let $\tau$ be an order type for $X$
  with $\fst\prec_\tau\lst$.  For every first-order formula $\phi$ with
  $\Free{\phi}\subseteq X$, the formula
  $\phi\wedge\chi_{\tau}$
  is equivalent to a finite disjunction of \LTL $\tau$-chains.
\end{restatable}

This theorem is the form of Kamp's theorem that will be most useful later.  It does more
than translate one-variable formulas: it decomposes an arbitrary first-order formula,
under an assumed order type of its free variables, into interval constraints.  The induction
uses program composition for the existential quantification step, relative complement for the negation step and intersection for conjunctions of chains.  
Most of the remaining effort (described in detail in the appendix) goes into establishing these closure properties for 
\LTL programs. 

\begin{proof}[Proof of \Cref{thm:overview-boolean-kamp}(one-free-variable)]
  The translation from \LTL to \FO is the standard structural translation with one free
  variable.  Conversely, let $\phi(x)$ be first-order.  
  There are four order types $\tau$ on $\widehat{X}=\{\fst,x,\lst\}$ and the 
  formula $\phi$ is equivalent to the disjunction of $\phi\wedge\chi_\tau$ over these 
  four order types.
  
  If $\fst=_\tau\lst$ then $\phi\wedge\chi_\tau$ is equivalent to the \LTL formula
  $\Fst\wedge\Lst\wedge\bigvee_{a\in A}a$ where
  $A=\{a\in\Sigma\mid a,[x\mapsto 1]\models\phi\}$.

  If $\fst\prec_\tau x\prec_\tau\lst$ then, by \Cref{thm:fo-decomposition},
  $\phi\wedge\chi_\tau$ is equivalent to a finite disjunction of
  $\tau$-chains $(\pi_1,\pi_2)$ of forward programs.
  Such a chain is equivalent, at position $x$, to 
  \[
    \neg\Fst \wedge \neg\Lst \wedge
    \existsp{\pi_1^{-1}}\Fst
    \wedge
    \existsp{\pi_2}\Lst.
  \]
  If $\fst=_\tau x\prec_\tau\lst$ then, by \Cref{thm:fo-decomposition},
  $\phi\wedge\chi_\tau$ is equivalent to a finite disjunction of
  $\tau$-chains $(\pi_1)$ of forward programs.
  Such a chain is equivalent, at position $x$, to the formula
  \[
    \Fst \wedge \neg\Lst \wedge \existsp{\pi_1}\Lst.
  \]
  The case $\fst\prec_\tau x=_\tau\lst$ is handled similarly.
  Finally, by \Cref{lem:ltl-program-collapse}, the program modalities in the expressions
  above are equivalent to pure \LTL formulas.
\end{proof}

By a similar proof, an analogous expressive completeness result follows for \LTL programs:

\begin{restatable}[Kamp's theorem for \LTL programs]{corollary}{kampprograms}
\label{thm:kamp-programs}
  For every first-order formula with at most two free variables there is an equivalent
  \LTL program.  Conversely, every \LTL program is equivalent to a first-order formula with
  two free variables.
\end{restatable}


\section{Weighted \FO} 
\label{sec:weighted-fo}

Fix an arbitrary semiring $(\Weights,+,\times,\zero,\one)$. 
Note that the semiring is not assumed to be commutative, hence the order in which 
products are computed matters.
The examples are given with the commutative semiring of natural numbers
$\N_{+,\times}=(\N,+,\times,0,1)$ with the usual addition and multiplication.
By Boolean \FO formulas we will mean the unweighted formulas from \Cref{sec:unweighted}.

We give the syntax and semantics of weighted first-order logic following Droste and
Gastin~\cite{DrosteGastin2019}. In \Cref{sub:wFO-history} we explain how the weighted logics have
been first introduced borrowing the usual syntax of \FO and changing the semantics by using sum
instead of disjunction and product instead of conjunction. We also explain why we finally settled
on the syntax and semantics given below.
 
\begin{definition}[\wFO]
\label{def:wfo}
  \stepFO formulas
	and \wFO formulas are generated by
  \begin{align}
    \alpha &::= r \mid \Ifthenelse{\varphi}{\alpha}{\alpha},
    \tag{\stepFO}\label{eq:step-wFO}\\
    \Phi &::= \alpha \mid 
      \Prod{x}\alpha
      \mid \Sum{x}\Phi
      \mid \Phi+\Phi
      \mid \Ifthenelse{\varphi}{\Phi}{\Phi},
    \tag{\wFO}\label{eq:wfo}
  \end{align}
  where $r\in\Weights$ and $\varphi$ is a Boolean first-order formula.
\end{definition}

Given a nonempty word $w\in\alphabet^+$ and a valuation
$\nu\colon\Variables\to\pos{w}$ whose domain contains the relevant free variables, the
semantics of \stepFO and \wFO is given in \Cref{tab:wfo-semantics}.
A \wFO \emph{sentence} is a \wFO formula with no free variables; we write
$\usem{\Phi}(w,)$ for its value on $w$.

\begin{table}[t]
  \begin{align*}
    \stepsem{r}(w,\nu) &= r 
		&
    \stepsem{\Ifthenelse{\varphi}{\alpha_1}{\alpha_2}}(w,\nu) &=
    \begin{cases}
      \stepsem{\alpha_1}(w,\nu) & \text{if } w,\nu\models\varphi, \\
      \stepsem{\alpha_2}(w,\nu) & \text{otherwise}
    \end{cases} 
    \\
    \usem{\Prod{x}\alpha}(w,\nu) &=
    \prod_{j=1}^{|w|}~\stepsem{\alpha}(w,\nu[x\mapsto j])
		&
    \usem{\Sum{x}\Phi}(w,\nu) &=
    \sum_{j=1}^{|w|}~\usem{\Phi}(w,\nu[x\mapsto j])
		\\
    \usem{\Phi_1+\Phi_2}(w,\nu) &= \usem{\Phi_1}(w,\nu)+\usem{\Phi_2}(w,\nu)
    &
    \usem{\Ifthenelse{\varphi}{\Phi_1}{\Phi_2}}(w,\nu) &=
    \begin{cases}
      \usem{\Phi_1}(w,\nu) & \text{if } w,\nu\models\varphi, \\
      \usem{\Phi_2}(w,\nu) & \text{otherwise}
    \end{cases} 
  \end{align*}
  \caption{Semantics of weighted first-order formulas.}
  \label{tab:wfo-semantics}
\end{table}

We often use an if-then-else formula with the second argument being $\zero$, both for
\stepFO and for \wFO. To lighten the notation, we use if-then formulas defined by
$\Ifthen{\varphi}{\alpha}=\Ifthenelse{\varphi}{\alpha}\zero$ for \stepFO and
$\Ifthen{\varphi}{\Phi}=\Ifthenelse{\varphi}{\Phi}\zero$ for \wFO.

For every \stepFO formula $\alpha$, we can check that the \wFO formula 
$\Phi_\alpha=\Prod{z}\Ifthenelse{(\forall y\, z\leq y)}{\alpha}\one$ is equivalent to 
$\alpha$: we have $\usem{\Phi_\alpha}(w,\nu)=\stepsem{\alpha}(w,\nu)$. Hence, adding 
$\alpha$ to the syntax of \wFO is redundant, but we find this choice more convenient%
\footnote{In the definition of \wFO by Droste and Gastin, a \stepFO formula $\alpha$ was
not directly a \wFO formula.}.

\begin{example}
\label{ex:wFO}
  Let $L\subseteq\alphabet^+$ be a first-order definable language, and let $\varphi$ be an
  \FO sentence defining it.  The number of prefixes, infixes, and suffixes of a word that
  belong to $L$ are computed, respectively, by
  \begin{align*}
    \Phi_p &= \Sum{x}\Ifthen{\varphi^{\leq x}}{\one},
    &
    \Phi_i &= \Sum{x,y}\Ifthen{(x\leq y\wedge\varphi^{[x,y]})}{\one},
    &
    \Phi_s &= \Sum{x}\Ifthen{\varphi^{\geq x}}{\one} \,.
  \end{align*}
  Here $\varphi^{\leq x}$, $\varphi^{[x,y]}$, $\varphi^{\geq x}$ are the
  relativisations of $\varphi$ to the prefix ending at $x$, the infix from $x$ to $y$, 
  the suffix starting at $x$.  
  \qed
\end{example}

We provide below a normal form for \wFO formulas. 
The proof is by structural induction.

\begin{restatable}{lemma}{lemwfonormalform}
\label{lem:wfo-normal-form}
  Every \wFO formula $\Phi$ is equivalent to a finite sum of \emph{simple} formulas of the form
  \begin{equation}
    \Sum{x_1,\ldots,x_N}\Prod{z}~\alpha
    \label{eq:simple-wFO}
  \end{equation}
  with $N\geq0$ and $\alpha$ a \stepFO formula.  If $\Phi$ is a sentence, then
  $\Free{\alpha}\subseteq\{x_1,\ldots,x_N,z\}$.
\end{restatable}

\subsection{Weighted \FO and Hadamard product} 
\label{sub:wfo_and_hadamard_product}

It is natural to consider the extention $\wFO(\times)$ obtained by adding the operation
$\Phi\times\Phi$ to the syntax of \wFO. The semantics is obtained using the Hadamard (pointwise)
product of functions:
$\usem{\Phi_1\times\Phi_2}(w,\nu)=\usem{\Phi_1}(w,\nu)\times\usem{\Phi_2}(w,\nu)$ for all words $w$
and valuations $\nu$.

Over non-commutative semirings, \wFO is in general \emph{not} closed under Hadamard product, i.e.,
$\wFO(\times)$ is strictly more expressive than \wFO. Consider for instance the alphabet
$\Sigma=\{a,b\}$, the semiring of non-commutative polynomials over the variables $c,d$ and the \wFO
sentence $\Phi=\Prod{x} \Ifthenelse{a(x)}{c}{d}$.
Then, $\sem{\Phi}(w)=\overline{w}$ where $\overline{w}$ is the monomial obtained from $w$ by
replacing $a$ with $c$ and $b$ with $d$. For the Hadamard product $\Phi\times\Phi$, we get
$\sem{\Phi\times\Phi}(w)=\overline{w}\overline{w}$, and this function cannot be computed with
a weighted automaton, a fortiori it cannot be defined in \wFO.
On the other hand, over commutative semirings, functions defined by weighted automata \emph{are} closed
under Hadamard product. Similarly, we show that \wFO and $\wFO(\times)$ do have the same expressive
power over commutative semirings.

\begin{restatable}{proposition}{propwfoproducts}
  \label{prop:wfo-products}
  \stepFO is closed under Hadamard product over \emph{arbitrary} semirings.
  \wFO is closed under Hadamard product over \emph{commutative} semirings.
\end{restatable}

For \stepFO expressions, closure follows by distributing the product through
their conditional structure.  For general \wFO formulas, the normal form provided by
\Cref{lem:wfo-normal-form} allows us to restrict attention to Hadamard products of the form
$\Prod{z}\alpha_1 \times\Prod{z}\alpha_2$,
and using commutativity, we can express this as a single
ordered product $\Prod{z}(\alpha_1\times\alpha_2)$.

\begin{example}
\label{ex:Hadamard-wfo}
  Let the semiring be $\N_{+,\times}=(\N,+,\times,0,1)$.  The following \wFO formulas
  with one free variable $x$ count respectively the number of $a$-positions in the prefix ending at
  $x$ and the number of $b$-positions in the suffix starting at $x$:
	\begin{align*}
    A_{\leq x} &= \Sum{y}\Ifthen{(y\leq x\wedge a(y))}{\one} &
    B_{\geq x} &= \Sum{z}\Ifthen{(x\leq z\wedge b(z))}{\one}.
	\end{align*}
  Suppose we wish to count the number of pairs $(y,z)$ such that $y\leq x\leq z$, the
  position $y$ carries $a$, and the position $z$ carries $b$.  
  This is computed by the Hadamard product $A_{\leq x}\times B_{\geq x}$.
  Since the semiring in question is commutative, it follows from \Cref{prop:wfo-products} that the
  same quantity can already be computed in \wFO without using pointwise product.
  Indeed, we can take the \wFO formula
  \[
    \Sum{y}\Sum{z}
      \Ifthen{(y\leq x\leq z\wedge a(y)\wedge b(z))}{\one}.
  \]
\end{example}


\subsection{A brief history of weighted logics over finite words} 
\label{sub:wFO-history}

We briefly give some historical context on \wFO, which also will explain the  
syntactic presentation of the logic and why it is a natural yardstick for expressive power.

When weighted logics were introduced by Droste and Gastin in 2005
\cite{DrosteGastin-ICALP2005,DrosteGastin-TCS2007}, the goal was to supplement the well-established
and robust theory of weighted automata with a logical characterization. In the
weighted/quantitative setting, languages $L \subseteq \Sigma^+$ of (finite nonempty) words are
replaced with functions $f\colon \Sigma^+\to\Weights$ from words to a semiring
$(\Weights,+,\times,0,1)$. Languages are the special case of the Boolean semiring
$(\mathbb{B},\vee,\wedge,\False,\True)$.

Regular languages admit several equivalent definitions: finite automata, morphism to a finite
monoid, rational expressions, \MSO logic, etc. The first three have been extended to the weighted
setting: weighted automata, linear representations, rational series. Lifting \MSO logic to the
quantitative setting is quite natural: use any weight $r\in\Weights$ as constant instead of simply
true and false, interpret atoms such as $x<y$, $x\in X$ or $a(x)$ as $1$ or $0$ depending on their
truth value, interpret disjunction as $+$ and conjunction as $\times$, and more generally,
existential quantification as sum $\sum$ over all positions of a word and universal quantification
as product $\prod$. There is no natural interpretation of negation in an arbitrary semiring (except
flipping $0$ and $1$), hence negation was restricted to atoms such as $\neg(x<y)$, $\neg(x\in X)$ or
$\neg a(x)$.
The syntax of the (unrestricted) weighted \MSO logic used in \cite{DrosteGastin-ICALP2005,DrosteGastin-TCS2007} was 
\begin{align*}
  \Phi ::= r &\mid a(x) \mid \neg a(x) \mid x<y \mid \neg(x<y) \mid x\in X \mid \neg(x\in X) 
  \\
  &\mid \Phi\vee\Phi \mid \Phi\wedge\Phi \mid \exists x\,\Phi \mid \forall x\,\Phi
  \mid \exists X\,\Phi \mid \forall X\,\Phi
\end{align*}
with $r\in\Weights$ and $a\in\Sigma$ and the semantics is as explained above. For instance, for every word $w$ and valuation $\nu$ we define 
\begin{align*}
	\usem{\exists x\,\Phi}(w,\nu) &= \sum_{i=1}^{|w|} \usem{\Phi}(w,\nu[x\mapsto i])  &
	\usem{\forall x\,\Phi}(w,\nu) &= \prod_{i=1}^{|w|} \usem{\Phi}(w,\nu[x\mapsto i]) \,. 
\end{align*}

Consider now the semiring $\N_{+,\times}$, and let $\Phi$ be a weighted \MSO sentence.
For simplicity, let us assume that $\Phi$ does not contain any semiring values as constants,
so that we can also read $\Phi$ as a logical sentence under the classical (Boolean) semantics.
Under the semiring $\N_{+,\times}$, 
$\usem{\Phi}(w,)$ then has a natural intuitive interpretation, namely as \emph{the number of 
ways in which one can show that $\Phi$ is true}. For example, for
the sentence $\exists x\,a(x)$ this is the number of occurrences of $a$ in the input word: $\usem{\exists x\,a(x)}(w,)=|w|_a$. 
Similarly, $\usem{\exists x\,a(x)\lor\exists x\,b(x)}(w,)= |w|_a+|w|_b$.
When $\usem{\Phi}(w,)>1$, we say that $\Phi$ is \emph{ambiguous} on $w$: its truth can be accounted
for in multiple ways. We can thus interpret $\usem{\Phi}(w,)$ as the degree of ambiguity of $\Phi$
on $w$. This use of the word \emph{ambiguity} mirrors the one in automata theory,
where we say that a non-deterministic automaton $A$ is ambiguous on a word $w\in L(A)$ if there are
multiple accepting runs. The situation there is analogous: a weighted automaton over the same semiring $\N_{+,\times}$,
can be seen as computing the degree of ambiguity of its underlying unweighted automaton on the input word.
This interpretation of weighted formulas over $\N_{+,\times}$ extends naturally to formulas containing natural numbers as
constants: we may think of $1$ as the logical truth constant and may treat $n$ as shorthand for 
the $n$-fold disjunction $1\lor\cdots\lor 1$ (which indeed computes $n$ over this semiring).
In particular, the sentence $\forall x\,2$ computes $\usem{\forall x\,2}(w,)=2^{|w|}$ and the sentence $\forall x\,\forall y\,2$ computes $\usem{\forall x\,\forall y\,2}(w,)=2^{|w|^2}$. 

Unfortunately, this last function grows too fast to be computed with a weighted automaton, which is
the yardstick for weighted functions. Indeed, still in the semiring of natural numbers, a function
$f$ defined by a weighted automaton satisfies $f(w)=2^{\mathcal{O}(|w|)}$.
It follows that the sentence $\forall x\,\forall y\,2$  is not equivalent to a weighted automaton \cite{DrosteGastin-ICALP2005,DrosteGastin-TCS2007}.
For the same reason, the sentence 
$\forall x\,\exists y\,1$ cannot be computed with a weighted automaton \cite{DrosteGastin-Handbook2009}, since 
$\usem{\forall x\,\exists y\,1}(w,)=|w|^{|w|}$ grows too fast.
It is even worse for universal set quantification since $\usem{\forall X\,2}(w,)=2^{2^{|w|}}$ grows
even faster. Since the goal in \cite{DrosteGastin-ICALP2005,DrosteGastin-TCS2007} was to define a
weighted \MSO logic that is expressively equivalent to weighted automata, the universal quantifiers had to
be strongly restricted: universal set quantification $\forall X\,\Phi$ is disallowed, and
universal first-order quantification $\forall x\,\Phi$ is restricted to
\emph{almost-unambiguous} (or \emph{almost-boolean}) formulas $\Phi$. A formula $\Phi$ is called \emph{unambiguous} (or, \emph{boolean}) if its weighted semantics $\sem{\Phi}$ is a function which takes only values in $\{0,1\}$, or, in other words, if it is unambiguous on every word.  (We may allow negation on unambiguous formulas.) A formula is \emph{almost-unambiguous} (or \emph{almost-boolean}) if it is obtained from constants $r\in\Weights$
and unambiguous formulas using (weighted) disjunctions and conjunctions.
For commutative semirings, the resulting logic then captures weighted automata
\cite{DrosteGastin-ICALP2005,DrosteGastin-TCS2007}.

A second restriction must be taken when dealing with non-commutative semirings. Consider for
instance the alphabet $\Sigma=\{a,b\}$, the semiring of non-commutative polynomials over the
variables $c,d$ and the formula $\Phi=\forall x\,((a(x)\wedge c)\vee(b(x)\wedge d))$. Then,
$\usem{\Phi}(w,)=\overline{w}$ where $\overline{w}$ is the monomial obtained from $w$ by replacing
$a$ with $c$ and $b$ with $d$. 
Since conjunction is interpreted as Hadamard (pointwise) product, we get
$\usem{\Phi\wedge\Phi}(w,)=\overline{w}\overline{w}$, and this function cannot be computed with a
weighted automaton \cite{DrosteGastin-Handbook2009}. Note that functions computed by weighted automata are closed under Hadamard product if
the semiring is commutative. Since the goal in \cite{DrosteGastin-Handbook2009}
was to get a weighted logic which is as expressive as weighted automata over \emph{arbitrary}
semirings, the use of conjunction had to be restricted: conjunction $\Phi\wedge\Psi$ is allowed
if at least one of the two formulas is \emph{unambiguous}. This is the case for instance in the
conjunction $a(x)\wedge c$ since the atom $a(x)$ is unambiguous. 
Under these restrictions, weighted \MSO logic has the same expressive power as weighted automata over arbitrary semirings \cite{DrosteGastin-Handbook2009}. 

Suppose that we want a sentence $\Psi$ which counts the number of $b$ positions for which there exists some $a$ on the left and some $c$ on the right. 
Let $\varphi=(x\leq y\leq z \wedge a(x) \wedge b(y) \wedge c(z))$. 
The formula $\exists x\exists y\exists z\,\varphi(x,y,z)$ does not have the intended behavior: it counts all triples of positions satisfying
$\varphi(x,y,z)$. We have to find an unambiguous formula $\psi(y)$ which is equivalent, with respect to the Boolean semantics, to $\exists x\exists z\,\varphi(x,y,z)$.
Then $\exists y\,\psi$ has the intended behavior.
For instance, we may choose
\begin{align*}
	\psi(y) &= \exists x\,\exists z\,(\varphi(x,y,z) \wedge 
	\forall u\, \big((\neg a(u)\vee(a(u)\wedge x\leq u))  
	\wedge(\neg c(u)\vee(c(u)\wedge u\leq z))) \big) \,.
\end{align*}
We can check that the formula $\psi$ is unambiguous, i.e., its weighted semantics takes values in $\{0,1\}$. Moreover, it takes value $1$ under assignment
$[y\mapsto j]$ if and only if
there exists positions $i,k$ such that $\varphi(x,y,z)$ is satisfied under the assignment $[x\mapsto i,y\mapsto j,z\mapsto k]$. Since $\psi$ is unambiguous, the sentence $\Psi=\exists y\,\psi$ counts the number of $b$ positions for which there exists some $a$ on the left and some $c$ on the right.

As seen in the previous example, being \emph{unambiguous} or \emph{almost-unambiguous} 
is a semantic condition on the formula and is not convenient to work with, and it can be quite
cumbersome to write weighted formulas in which we want some parts to be interpreted unambiguously. 

If $\Phi$ is unambiguous, then a more natural syntax for $\Phi\wedge\Psi$ is 
$\Ifthen{\Phi}\Psi$ (i.e, ``if $\Phi$ is true, return the value of $\Psi$ else return 0'').
Using this construct, it is possible to give a syntactic account of almost-unambiguity:
every almost-unambiguous formula is equivalent to an expression built 
built from semiring constants using if-then-else with unambiguous tests.
Such expressions, also called \emph{step-formulas}, are 
much more readable and convenient to work with than the semantically defined class of almost-unambiguous formulas.

These considerations, among others, naturally led Gastin and Monmege 
\cite{GastinMonmege2018} to
introduce a different syntax and semantics:
  \begin{align}
    \alpha &::= r \mid \Ifthenelse{\varphi}{\alpha}{\alpha},
    \tag{\stepMSO}\label{eq:step-wMSO}\\
    \Phi &::= \alpha \mid 
      \Prod{x}\alpha
      \mid \Sum{x}\Phi
      \mid \Sum{X}\Phi
      \mid \Phi+\Phi
      \mid \Ifthenelse{\varphi}{\Phi}{\Phi},
    \tag{\wMSO}\label{eq:wmso}
  \end{align}
where $r\in\Weights$ is any weight from the semiring and $\varphi$ is any Boolean \MSO formula.
\stepMSO formulas correspond to almost-unambiguous formulas and the two-sorted logic allows one to
syntactically restrict the first-order universal quantification $\Prod{x}$ to \stepMSO formulas.
Also, in the syntax of \wMSO, $+$ is used instead of $\vee$, $\Prod{x}$ instead of $\forall x$,
$\Sum{x}$ instead of $\exists x$, and $\Sum{X}$ instead of $\exists X$. This is more natural, makes
a clear distinction between Boolean evaluation (tests $\varphi$ in \stepMSO or \wMSO) and weighted
computation (in \wMSO), and avoids possible confusion.

With this new syntax, to define the number of $b$ positions with some $a$ on the left and some $c$
on the right, we simply write $\Psi'=\Sum{y}\Ifthen{(\exists x\,\exists z\,\varphi)}\one$ using the
formula $\varphi$ defined earlier (to be compared with $\Psi=\exists y\,\psi$ defined above).

\medskip

Considering this background on weighted \MSO logics, it was thus very natural in \cite{DrosteGastin2019} to define \stepFO and \wFO by simply restricting the Boolean tests $\varphi$ to be in \FO and dropping set variables and $\Sum{X}$ from \wMSO. One main result of \cite{DrosteGastin2019} is that \wFO has the same expressive power as 
aperiodic and polynomially ambiguous weighted automata (meaning weighted automata whose underlying automaton is aperiodic and polynomially ambiguous). 
Moreover, the expressive power of aperiodic finitely ambiguous weighted automata is obtained by removing $\Sum{x}\Phi$ from \wFO. We also obtain aperiodic unambiguous weighted automata by removing both $\Sum{x}\Phi$ and $\Phi+\Phi$ from \wFO.



\section{Weighted \LTL} 
\label{sec:weighted-ltl}

In this section, we introduce and study weighted \LTL and several fragments of \wLTL.

\begin{definition}
\label{def:wltl}
  \stepLTL formulas and weighted \LTL formulas are generated by
  \begin{align}
    \alpha &::= r \mid \Ifthenelse{\varphi}{\alpha}{\alpha},
    \tag{\stepLTL}\label{eq:step-wLTL}\\
    \Phi &::= \alpha 
      \mid \wX{\alpha}{\Phi}
      \mid \wU{\alpha}{\Phi}
      \mid \wY{\alpha}{\Phi}
      \mid \wS{\alpha}{\Phi} 
      \mid \Phi+\Phi
      \mid \Phi\times\Phi
      \mid \Ifthenelse{\varphi}{\Phi}{\Phi}.
    \tag{\wLTL}\label{eq:two-way-wltl}
  \end{align}
  where $r\in\Weights$ and $\varphi$ is a Boolean \LTL formula (which may use both past and future
  modalities).
\end{definition}

A \wLTL formula has one implicit free variable, the current position.  For
$w\in\alphabet^+$ and $i\in\pos{w}$, the semantics $\stepsem{\alpha}(w,i)$ of a \stepLTL formula and $\usem{\Phi}(w,i)$ of a \wLTL formula is given in \Cref{tab:wltl-semantics}.
The formula $\wX{\alpha}{\Phi}$ computes the weight $\alpha$ at the current position and
then moves forward to evaluate $\Phi$ at the next position.  An until formula sums over possible target positions; empty products contribute the factor $\one$.
Weighted previous and weighted since are duals moving backward. We also use the Hadamard product.

\begin{table}[t]
	\noindent
  \begin{align*}
    \stepsem{r}(w,i) &= r 
		&
    \stepsem{\Ifthenelse{\varphi}{\alpha_1}{\alpha_2}}(w,i) &=
    \begin{cases}
      \stepsem{\alpha_1}(w,i) & \text{if } w,i\models\varphi, \\
      \stepsem{\alpha_2}(w,i) & \text{otherwise}
    \end{cases} 
		\\
    \usem{\wX{\alpha}{\Phi}}(w,i) &= 
    \begin{cases}
      \stepsem{\alpha}(w,i)\times\usem{\Phi}(w,i+1) & \text{if }i<|w|,\\
      \zero & \text{otherwise}
    \end{cases}
    &
    \usem{\wU{\alpha}{\Phi}}(w,i) &=
    \sum_{k=i}^{|w|} \left(\prod_{j=i}^{k-1}\stepsem{\alpha}(w,j)\right)
      \times\usem{\Phi}(w,k)
		\\
	  \usem{\wY{\alpha}{\Phi}}(w,i) &=
	    \begin{cases}
	      \usem{\Phi}(w,i-1)\times\stepsem{\alpha}(w,i) & \text{if }i>1,\\
	      \zero & \text{otherwise}
	    \end{cases}
	  &
	  \usem{\wS{\alpha}{\Phi}}(w,i) &=
	    \sum_{k=1}^{i} ~ \usem{\Phi}(w,k) \times\!\!\!
	    \prod_{j=k+1}^{i}\stepsem{\alpha}(w,j)
		\\
    \usem{\Phi_1+\Phi_2}(w,i) &= \usem{\Phi_1}(w,i)+\usem{\Phi_2}(w,i)
    &
    \usem{\Phi_1\times\Phi_2}(w,i) &= \usem{\Phi_1}(w,i)\times\usem{\Phi_2}(w,i)
		\\
    \usem{\Ifthenelse{\varphi}{\Phi_1}{\Phi_2}}(w,i) &=
    \begin{cases}
      \usem{\Phi_1}(w,i) & \text{if } w,i\models\varphi, \\
      \usem{\Phi_2}(w,i) & \text{otherwise}
    \end{cases} 
  \end{align*}
  \caption{Semantics of \stepLTL formulas and weighted \LTL formulas.}
  \label{tab:wltl-semantics}
\end{table}

As for \wFO, we derive if-then from if-then-else with 
$\Ifthen{\varphi}{\alpha}=\Ifthenelse{\varphi}{\alpha}\zero$ for \stepLTL and
$\Ifthen{\varphi}{\Phi}=\Ifthenelse{\varphi}{\Phi}{\zero}$ for \wLTL.
Recall that $\Lst=\neg\X\True$.
The weighted always modality is defined as $\wG{\alpha}=\wU{\alpha}{(\Ifthen{\Lst}\alpha)}$ and gives $\usem{\wG{\alpha}}(w,i)=\prod_{j=i}^{|w|}\stepsem{\alpha}(w,j)$.
The weighted eventually modality is defined as
$\wF{\Phi}=\wU{\one}{\Phi}$ and gives
$\usem{\wF{\Phi}}(w,i)=\sum_{j=i}^{|w|}\usem{\Phi}(w,j)$.

We obtain a word-level value from a \wLTL formula by evaluating it at the first position:
$\usem{\Phi}(w,)=\usem{\Phi}(w,1)$.  

\begin{example}
\label{ex:wLTL}
  Let $L\subseteq\alphabet^+$ be a first-order definable language.  We explain how to
  count in \wLTL the number of nonempty prefixes, respectively suffixes, in $L$.
  Let $\varphi$ be an \LTL formula and consider the \wLTL formula $\Phi=\wF{(\Ifthen{\varphi}{\one})}$.
  On words $w\in\alphabet^+$, the value $\usem{\Phi}(w,1)$ is the number of positions
  $1\leq i\leq |w|$ such that $w,i\models\varphi$.

  If $\varphi$ is a past\footnote{We say that an \LTL formula is \emph{past} (resp.\ \emph{future})
  if it does not use the next or until modalities (resp.\ the previous or since modalities).}
  \LTL formula which defines $L$ at the last position, meaning that $v\in L$ iff
  $v,|v|\models\varphi$, then $\Phi$, evaluated at the first position, counts the number of
  prefixes in $L$ of $w$. 
  Similarly, if $\varphi$ is a future \LTL formula which defines $L$ at the first position, meaning
  that $v\in L$ iff $v,1\models\varphi$, then the \wLTL formula $\Phi$, evaluated at the first
  position, counts the number of suffixes in $L$.

  As we will see later (cf.~\Cref{ex:weighted-forward-ltl-programs}), it will follow from our
  Kamp theorem for \LTL programs that there is also a \wLTL formula counting the number of 
  \emph{infixes} in $L$. Writing such a formula directly does not seem easy.
  \qed
\end{example}

\begin{example}\label{ex:Hadamard-wltl} 
  As in \Cref{ex:Hadamard-wfo}, let the semiring be $\N_{+,\times}$. Evaluated at
  a position $i$, the formula $\wS{\one}{(\Ifthen{a}{\one})}$
  counts the number of $a$-positions in the prefix $w[1,i]$.  Similarly, the formula
  $\wU{\one}{(\Ifthen{b}{\one})}$ counts the number of $b$-positions in the suffix $w[i,|w|]$.
  To count the number of pairs $(j,k)$ such that $j\leq i\leq k$, the position $j$ carries $a$, and
  the position $k$ carries $b$, we can use the \wLTL formula
  $\big( \wS{\one}{(\Ifthen{a}{\one})} \big) \times \big( \wU{\one}{(\Ifthen{b}{\one})} \big)$.

  This formula does not appear to be equivalent to a \wLTLmx formula, i.e., a \wLTL formula not using the Hadamard product.
\end{example}

We show below that \wLTL is expressively contained in $\wFO(\times)$ over arbitrary semirings.
Here, it is important that
(i) \wLTL does not allow arbitrary formula nesting in the left argument of
weighted until and since operators, as this would require nested $\Prod{x}$
products, which are not allowed in \wFO; and
(ii) both the forward- and backward-looking weighted operators
are interpreted using multiplication in left-to-right word order.  

\begin{proposition}[Translation from \wLTL to $\wFO(\times)$]
\label{prop:wltl-to-wfo-times}
	Over arbitrary semirings, for every \wLTL formula $\Psi$ there is an equivalent $\wFO(\times)$
	formula $\Psi^\sharp(x)$ with at most one free variable such that, for every word $w$ and
	position $i$, $\usem{\Psi}(w,i)=\usem{\Psi^\sharp}(w,[x\mapsto i])$.
	Moreover, the formula $\Psi^\sharp$ uses only three variable names.
\end{proposition}

\begin{proof}
  By \Cref{thm:overview-boolean-kamp}, every Boolean \LTL formula $\varphi$ has an equivalent
  one-free-variable \FO formula $\varphi^\sharp(x)$. Hence, by induction, every \stepLTL formula
  $\alpha$ has an equivalent \stepFO formula $\alpha^\sharp(x)$. We extend this translation to
  \wLTL formulas $\Psi$ by structural induction. Sums, Hadamard
  products, and conditionals translate trivially:
  \begin{align*}
    (\Psi_1+\Psi_2)^\sharp(x)
      &=\Psi_1^\sharp(x)+\Psi_2^\sharp(x),
		&
    (\Psi_1\times\Psi_2)^\sharp(x)
      &=\Psi_1^\sharp(x)\times\Psi_2^\sharp(x),\\
    (\Ifthenelse{\varphi}{\Psi_1}{\Psi_2})^\sharp(x)
      &=\Ifthenelse{\varphi^\sharp(x)}{\Psi_1^\sharp(x)}{\Psi_2^\sharp(x)}.
  \end{align*}

  Weighted next and previous are translated by
  \begin{align*}
    (\wX{\alpha}{\Psi})^\sharp(x)
      &=\Sum{y}\Ifthen{(x\lessdot y)}
          {\bigl(\alpha^\sharp(x)\times\Psi^\sharp(y)\bigr)},\\
    (\wY{\alpha}{\Psi})^\sharp(x)
      &=\Sum{y}\Ifthen{(y\lessdot x)}
          {\bigl(\Psi^\sharp(y)\times\alpha^\sharp(x)\bigr)}.
  \end{align*}
  where   $x\lessdot y$ abbreviates the first-order formula saying that
  $y$ is the successor of $x$. Notice that
  the two factors in the second formula occur in left-to-right word order.

  Finally, the translation of weighted until and weighted since are given by
	\begin{align*}
		(\wU{\alpha}{\Psi})^\sharp(x) &= \Sum{y}\Ifthen{(x\leq y)}{\left( 
	  \Big(\Prod{z} \Ifthenelse{(x\leq z<y)}{\alpha^\sharp(z)}\one \Big)\times\Psi^\sharp(y) \right)},
	  \\
		(\wS{\alpha}{\Psi})^\sharp(x) &= \Sum{y}\Ifthen{(y\leq x)}{\left( \Psi^\sharp(y) \times
	  \Big(\Prod{z} \Ifthenelse{(y<z\leq x)}{\alpha^\sharp(z)}\one \Big) \right)} \,.
	\end{align*}
  Note that, again, the factors occur in precisely the order prescribed by the semantics of weighted
  until and since. This completes the induction.
\end{proof}

From \Cref{prop:wltl-to-wfo-times} and \Cref{prop:wfo-products}, we deduce that \wLTL is expressively contained in \wFO over commutative semirings.

On the other hand, over arbitrary semirings, we can express in \wLTL functions that cannot be computed with weighted automata, hence cannot be defined in \wFO. 

\begin{example}\label{ex:wltl-not-in-wAutomata} 
	As in \Cref{sub:wfo_and_hadamard_product}, consider the alphabet $\Sigma=\{a,b\}$, the semiring
	of non-commutative polynomials over the variables $c,d$, the \stepLTL formula
	$\alpha=\Ifthenelse{a}{c}{d}$ and the \wLTL formula $\Phi=\wG{\alpha}$.
	Then, $\usem{\Phi}(w,1)=\overline{w}$ where $\overline{w}$ is the monomial obtained from $w\in\Sigma^*$ by replacing $a$ with $c$ and $b$ with $d$.
	Taking the Hadamard product $\Phi\times\Phi$, we obtain $\usem{\Phi\times\Phi}(w,1)=\overline{w}\overline{w}$ which cannot be computed with a weighted automaton,
	and hence is not \wFO-definable. 

	We also give an example of a \wLTLmx formula not using Hadamard product which cannot be computed
	with a weighted automaton:
	$\Psi=\wU{\alpha}{\bigl(\Ifthen{\Lst}{\bigl(\wS{\alpha}{(\Ifthen{\Fst}{\one})}\bigr)}\bigr)}$.
	Restrict attention to words in $a\{a,b\}^*a$. We have
	$\usem{\Psi}(awa,1)=c\overline{w}\overline{w}c$. This function also cannot be computed with a
	weighted automaton, and hence is not \wFO-definable. 
\end{example}

This motivates the definition of several fragments of \wLTL.

\begin{definition}\label{def:wltlf-wltlb-wltls}
	\emph{Forward} \wLTL formulas and \emph{backward} \wLTL formulas are generated by
  \begin{align}
    \Phi &::= \alpha
      \mid \wX{\alpha}{\Phi}
      \mid \wU{\alpha}{\Phi}
      \mid \Phi+\Phi
      \mid \Ifthenelse{\varphi}{\Phi}{\Phi},
    \tag{\wLTLf}\label{eq:wltlf}
		\\
    \Psi &::= \alpha 
      \mid \wY{\alpha}{\Psi}
      \mid \wS{\alpha}{\Psi}
      \mid \Psi+\Psi
      \mid \Ifthenelse{\varphi}{\Psi}{\Psi}
    \tag{\wLTLb}\label{eq:wltlb}
  \end{align}
  where $\alpha$ is a \stepLTL formula and $\varphi$ is a Boolean \LTL formula (which may use both past and future modalities).
	
	We also define \emph{separated} \wLTL formulas (\wLTLs) as finite sums of formulas of the form
	$\Psi\times\alpha\times\Phi$ where $\Psi\in\wLTLb$, $\alpha\in\stepLTL$ and $\Phi\in\wLTLf$.
\end{definition}

\wLTLf formulas only move \emph{forward} in the weighted semantics, but the Boolean tests $\varphi$ may scan the whole word using past and future \LTL modalities. 
The formula $\wF{(\Ifthen{\varphi}{\one})}$ of \Cref{ex:wLTL} is in \wLTLf.
Dually, the formulas of \wLTLb only move \emph{backward} when computing weights.
The \emph{separated} formulas combine these two possibilities.
For instance, the formula $\big( \wS{\one}{(\Ifthen{a}{\one})} \big) \times \big( \wU{\one}{(\Ifthen{b}{\one})} \big)$ of \Cref{ex:Hadamard-wltl} is in \wLTLs.

It will be very convenient to write weighted \LTL formulas as finite sums of \emph{simple} ones.

\begin{definition}\label{def:simple-wLTL}
	\emph{Simple} \wLTLf formulas and \emph{simple} \wLTLb formulas are generated by
	\begin{align}
	  \Phi &::= \alpha
	    \mid \wX{\alpha}{\Phi}
	    \mid \wU{\alpha}{\Phi}
	  \tag{simple \wLTLf}\label{eq:simple-wltlf}
		\\
	  \Psi &::= \alpha 
	    \mid \wY{\alpha}{\Psi}
	    \mid \wS{\alpha}{\Psi}
	  \tag{simple \wLTLb}\label{eq:simple-wltlb}
	\end{align}
	where $\alpha$ is a \stepLTL formula.
	We also define \emph{simple} \wLTLs formulas as products $\Psi\times\alpha\times\Phi$ where $\Psi\in\wLTLb$ is simple, $\alpha\in\stepLTL$ and $\Phi\in\wLTLf$ is simple.
\end{definition}

\begin{restatable}{lemma}{lemwltlnormalform}
\label{lem:wltl-normal-form}
  Every \wLTLf (resp.\ \wLTLb, \wLTLs) formula is equivalent to a finite sum of \emph{simple} \wLTLf (resp.\ \wLTLb, \wLTLs) formulas. 
\end{restatable}

For \wLTLf and \wLTLb, the proof is by structural induction. The result for \wLTLs then follows by distributivity of the Hadamard product.

\begin{proposition}
\label{prop:wltls-to-wfo}
  Over arbitrary semirings, for every \wLTLf (resp.\ \wLTLb, \wLTLs) formula $\Phi$ there is an equivalent \wFO formula $\Phi^\sharp(x)$ with at most one free variable such that, for every word $w$ and position $i$, we have $\usem{\Phi}(w,i)=\usem{\Phi^\sharp}(w,[x\mapsto i])$.
\end{proposition}

\begin{proof}
  By \Cref{thm:overview-boolean-kamp}, every Boolean \LTL formula $\varphi$ has an equivalent
  one-free-variable \FO formula $\varphi^\sharp(x)$. Hence every \stepLTL formula $\alpha$ has a
  corresponding \stepFO formula $\alpha^\sharp(x)$, obtained by induction on $\alpha$.

  We start with \emph{forward} \wLTL. By \Cref{lem:wltl-normal-form}, it suffices to translate
  simple \wLTLf formulas. The translation will keep all weights inside one ordered product.
  More precisely, we translate a \emph{simple} \wLTLf formula $\Phi$ into a simple \wFO formula
  $\Phi^\sharp(x)$ of the form
  \[
    \Sum{\overline u}\Prod{z}~\Ifthenelse{(x\leq z)}{\gamma(x,\overline u,z)}\one
  \]
  where $\gamma$ is a \stepFO formula.  The variables $\overline u$ name the positions
  chosen by the future modalities.  The formula $\gamma$ determines, for each position
  $z$, which local weight is contributed at $z$; positions before the current position $x$
  contribute $\one$.  Thus the construction preserves the order of multiplication by
  inserting new factors into this single product over $z$, rather than by multiplying
  already constructed \wFO formulas.

  For the base case $\Phi=\alpha$, take the product formula with no summed variables
  \[
		\Phi^\sharp(x) = \Prod{z}~\Ifthenelse{(x\leq z)}{\gamma(x,z)}\one
	  \qquad\text{with}\qquad 
    \gamma(x,z) := \Ifthenelse{(z=x)}{\alpha^\sharp(z)}\one \,.
  \]
  We have $\usem{\Phi^\sharp}(w,\nu)=\stepsem{\alpha}(w,i)$ if $\nu(x)=i$.

  Suppose now that, for the continuation $\Phi$ evaluated at a position $y$, we have 
  \[
    \Phi^\sharp(y)=\Sum{\overline u}\Prod{z}~\Ifthenelse{(y\leq z)}{\gamma(y,\overline u,z)}\one.
  \]
  This means that, once $y$ is fixed, the product over $z$ gives the value 
  of $\Phi$ at $y$, with only neutral factors before $y$ (i.e., when $z<y$).

  For $\Psi=\wX{\alpha}{\Phi}$, the translation is given by
  \[
    \Psi^\sharp(x) = \Sum{y,\overline u}\Prod{z}~\Ifthenelse{(x\leq z)}
    {\Big(\Ifthen{(x\lessdot y)}
      {\big(\Ifthenelse{(z=x)}{\alpha^\sharp(z)}{\gamma(y,\overline u,z)}\big)}\Big)}
	  \one 
  \]
  where $x\lessdot y:=x<y\wedge\neg\exists z\,(x<z\wedge z<y)$ is the successor relation.
  If $y$ is the successor of $x$, the factor at $z=x$ is replaced by the weight
  $\alpha^\sharp(x)$, and all factors at later positions come from the translation of
  $\Phi$ at $y$.  If $y$ is not the successor of $x$, the factor at $z=x$ is $\zero$, so the
  product contributes $\zero$.

  For $\Psi=\wU{\alpha}{\Phi}$ we replace the same summand by
  \[
    \Psi^\sharp(x) = \Sum{y,\overline u}\Prod{z}~\Ifthenelse{(x\leq z)}
    {\Big(\Ifthen{(x\leq y)}
      {\big(\Ifthenelse{(x\leq z<y)}{\alpha^\sharp(z)}{\gamma(y,\overline u,z)}\big)}\Big)}
		\one \,.
  \]
  Here $y$ is the target position selected by the until.  The product contributes
  $\alpha^\sharp(z)$ exactly for $x\leq z<y$, and then continues with the translated value
  of $\Phi$ at $y$.  This is precisely the product order in
  \Cref{tab:wltl-semantics}.  
	
	The same translation applies, mutatis mutandis, to the \emph{backward} fragment of \wLTL.
  Starting from a \emph{simple} \wLTLb formula $\Psi$, we obtain an equivalent \emph{simple} \wFO
  formula
  \[
    \Psi^\sharp(x)=\Sum{\overline v}\Prod{z}~\Ifthenelse{(z\leq x)}{\delta(x,\overline v,z)}\one
  \]
  where $\delta$ is a \stepFO formula.
	
	Consider now a \emph{simple} \wLTLs formula $\Psi\times\alpha\times\Phi$ with $\Psi\in\wLTLb$
  simple, $\alpha\in\stepLTL$ and $\Phi\in\wLTLf$ simple. Consider the \wFO translations
	\begin{align*}
    \Psi^\sharp(x)&=\Sum{\overline v}\Prod{z}~\Ifthenelse{(z\leq x)}{\delta(x,\overline v,z)}\one \,,
		\\
		\Phi^\sharp(x)&=\Sum{\overline u}\Prod{z}~\Ifthenelse{(x\leq z)}{\gamma(x,\overline u,z)}\one \,.
	\end{align*}
	The translation of $\Psi\times\alpha\times\Phi$ is the \emph{simple} \wFO formula $(\Psi\times\alpha\times\Phi)^\sharp(x)$
  \[
    \Sum{\overline u,\overline v}\Prod{z}~\Ifthenelse{(z<x)}{\delta(x,\overline v,z)}
		{\Big( \Ifthenelse{(z=x)}
		   {\big( \delta(x,\overline v,z) \times \alpha^\sharp(x) \times \gamma(x,\overline u,z) \big)}
		   {\gamma(x,\overline u,z)} \Big)} \,.
  \]

	Finally, finite sums of simple \wLTLf (resp.\ \wLTLb, \wLTLs) formulas are translated by
  sums of the corresponding simple \wFO formulas.	
\end{proof}

It follows from \Cref{ex:wltl-not-in-wAutomata} together with \Cref{prop:wltls-to-wfo} that \wLTLf is not closed under Hadamard product over arbitrary semirings. 
On the other hand, we have

\begin{restatable}{proposition}{propwltlproducts}
\label{prop:wltl-products}
  Over commutative semirings, \wLTLf  is closed under Hadamard product: 
	for all \wLTLf formulas $\Phi$ and $\Psi$, there is a \wLTLf formula $\Theta$ such that,
	for every word $w$ and position $i$, we have
	$\usem{\Theta}(w,i)=\usem{\Phi}(w,i)\times\usem{\Psi}(w,i)$.
  The same holds for $\wLTLb$.
\end{restatable}

The proof relies on the above normal form together with distributivity to reduce
to the case of products of two simple formulas. It then proceeds by a lexicographic 
induction on their weighted-until occurrences and size. 

Finally, we note that, over arbitrary semirings, the product of a \stepLTL formula $\alpha$ with a \wLTLf formula $\Phi$ is expressible in \wLTLf, and similarly for \wLTLb.

\begin{restatable}{lemma}{lemclosurestepproduct}(Step-products)
\label{lem:wltl-step-products}
  For every \stepLTL formula $\alpha$ and every \wLTLf (resp.\ \wLTLb) formula $\Phi$, there is a \wLTLf (resp.\ \wLTLb) formula equivalent to $\alpha\times\Phi$ (resp.\  $\Phi\times\alpha$).
\end{restatable}


\section{Proof of weighted Kamp theorems} 
\label{sec:weighted_kamp_theorem}

We saw in \Cref{sec:weighted-ltl} how to translate \wLTLs formulas to \wFO over arbitrary semirings. The goal here is to prove the converse, i.e., the harder part of the weighted Kamp theorem. We follow the line of proof explained in \Cref{sec:unweighted} for the Boolean Kamp theorem. We introduce and study \wLTLf programs, chains of \wLTLf programs, and prove a decomposition theorem for \wFO formulas into finite sums of \wLTLf chains.

In order to generalize \Cref{thm:fo-decomposition} to the weighted setting, we need to be careful with the multiplicities. To this end, we need to use \emph{unambiguous} \LTL programs.

\begin{definition}[Unambiguous programs]
\label{def:unambiguous}
  Let $\pi,\rho$ be \LTL programs.
  The union $\pi\cup\rho$ is unambiguous if $\pi\cap\rho$ is unsatisfiable.  
  More generally, a finite union $\bigcup_{r=1}^n\pi_r$ is called unambiguous if its
  summands denote pairwise disjoint relations, that is, if $\pi_r\cap\pi_s$ is
  unsatisfiable whenever $r\neq s$.
  
  The composition $\pi;\rho$ is unambiguous if, for every word $w$ and positions $i,j$,
  there is at most one position $k$ such that $w,i,k\models\pi$ and $w,k,j\models\rho$.
  
  An \LTL program is unambiguous if all its unions and compositions are unambiguous.
\end{definition}

Notice that associativity of program composition does not preserve unambiguity.
For instance, $\Next^*;(\Next^*;\test{\False})$ is unambiguous but
$(\Next^*;\Next^*);\test{\False}$ is not.  Hence, special care has to be taken with
transformations of unambiguous programs.

\begin{restatable}[Disambiguation of programs]{proposition}{programdisambiguation}
\label{prop:program-disambiguation}
  Every \LTL program (resp.\ forward program, backward program) is equivalent to an
  \emph{unambiguous} \LTL program (resp.\ forward program, backward program).
  Moreover, every forward \LTL program is equivalent to an unambiguous finite union of
  unambiguous \emph{simple} forward \LTL programs.
\end{restatable}

\wLTLf programs add weights to \emph{forward} \LTL programs.
The underlying Boolean program controls which pairs of positions are connected, while \stepLTL
formulas supply the weights that are multiplied along the intervals.

\begin{definition}
\label{def:weighted-forward-ltl-programs}
  \wLTLf programs are generated by
  \begin{align}
    \Psi &::= \pi(\alpha) \mid \Psi;\alpha;\Psi \mid \Psi+\Psi ,
    \tag{\wLTLf program}\label{eq:weighted-forward-ltl-program}
  \end{align}
  where $\pi$ is a \emph{forward} \LTL program and $\alpha$ is a \stepLTL formula.  
 \end{definition}

\begin{table}[t]
	\begin{align*}
    \wsem{\pi(\alpha)}(w,i,j) &=
		  \begin{cases}
        \zero & \text{if } j\leq i \text{ or } w,i,j\not\models\pi,\\
        \displaystyle\prod_{i<k<j}\stepsem{\alpha}(w,k) & \text{otherwise}
      \end{cases}
		\\[4pt]
    \wsem{\Psi_1;\alpha;\Psi_2}(w,i,j) &= \sum_{i<\ell<j}
      \wsem{\Psi_1}(w,i,\ell)\times \stepsem{\alpha}(w,\ell)\times \wsem{\Psi_2}(w,\ell,j)
		&
    \wsem{\Psi_1+\Psi_2}(w,i,j) &=
      \wsem{\Psi_1}(w,i,j)+\wsem{\Psi_2}(w,i,j)
	\end{align*}
  \caption{Semantics of \wLTLf programs.}
  \label{tab:weighted-forward-ltl-program-semantics}
\end{table}

 In the composition $\Psi_1;\alpha;\Psi_2$, the step formula $\alpha$ supplies the weight
  of the intermediate position. More precisely,
for $w\in\alphabet^+$ and $i,j\in\pos{w}$, the semantics of \wLTLf programs
is given in \Cref{tab:weighted-forward-ltl-program-semantics}. 
It is a product of weights, one for each position in the open interval $(i,j)$.
An atomic program $\pi(\alpha)$ has value $\zero$ on equal endpoints.  
By induction on $\Psi$, every \wLTLf program has value $\zero$ on equal endpoints.
Also, if $w,i,i+1\models\pi$, then $\wsem{\pi(\alpha)}(w,i,i+1)=\one$, because the product
is empty.

We now define \emph{weighted program modalities} and then show that they can be expressed
in \wLTLf.

\begin{definition}[\wLTLf program modalities]
\label{def:wltlf-program-modality}
  A \wLTLf program modality is a weighted formula $\fwpm{\Psi}\Phi$ where $\Psi$ is a \wLTLf
  program and $\Phi$ is a \wLTLf formula. The semantics is given by
  $$
  \usem{\fwpm{\Psi}\Phi}(w,i)=
  \sum_{i<j\leq|w|}\wsem{\Psi}(w,i,j)\times\usem{\Phi}(w,j) \,.
  $$
\end{definition}

Notice that weighted next and weighted until can be expressed with \wLTLf program
modalities (recall \Cref{lem:wltl-step-products}):
$$
\wX{\alpha}{\Phi} \equiv \alpha\times\fwpm{\Next(1)}\Phi
\qquad\text{and}\qquad
\wU{\alpha}{\Phi} \equiv \Phi + \alpha\times\fwpm{\nextp{\alpha}}\Phi \,.
$$
Conversely, \wLTLf program modalities can be expressed in \wLTLf.

\begin{lemma}
\label{lem:wltlf-program-modality}
  Every \wLTLf program modality $\fwpm{\Psi}\Phi$ is equivalent to a \wLTLf formula.
\end{lemma}

\begin{proof}
  The proof is by structural induction on the \wLTLf program $\Psi$.
  The program sum and composition constructors are translated by
	\begin{align*}
    \fwpm{\Psi_1+\Psi_2}\Phi
    &\equiv
    \fwpm{\Psi_1}\Phi+\fwpm{\Psi_2}\Phi
		\qquad \text{and} 
    &
    \fwpm{\Psi_1;\alpha;\Psi_2}\Phi
    &\equiv
    \fwpm{\Psi_1}\bigl(\alpha\times\fwpm{\Psi_2}\Phi\bigr).
	\end{align*}
  We are left with the base case $\Psi=\pi(\alpha)$.
  By \Cref{prop:program-disambiguation},
	the forward \LTL program $\pi$ is equivalent to an
  \emph{unambiguous} union of \emph{unambiguous} simple forward \LTL programs.
  When the union $\pi_1\cup\pi_2$ is \emph{unambiguous} we have 
  $(\pi_1\cup\pi_2)(\alpha)=\pi_1(\alpha)+\pi_2(\alpha)$.
  We have seen above how to deal with sums of \wLTLf programs.
  Hence, it remains to deal with $\Psi=\pi(\alpha)$ where $\pi$
  is an \emph{unambiguous} simple forward \LTL program.
  We may write 
	\begin{align}
    \pi=\test{\varphi'_0};&\nextp{\varphi_1};\test{\varphi'_1};\cdots; 
    \test{\varphi'_{n-1}};\nextp{\varphi_n};\test{\varphi'_n}
    \label{eq:simple-unambiguous-pi}
	\end{align}
  with $n\geq0$.  This is achieved, preserving unambiguity, by rewriting
  $\test{\varphi};\test{\varphi'}=\test{\varphi\wedge\varphi'}$ and by inserting 
  $\stay=\test{\True}$ if needed.

  If $n=0$ then $\pi$ is just a test program and $\wsem{\pi(\alpha)}(w,i,j)=\zero$ for all 
  $i<j$. We deduce that $\fwpm{\pi(\alpha)}\Phi$ is equivalent to the \wLTLf 
  formula $\zero$. 
  
  We assume now that $n>0$.  Then, the \wLTLf program modality
  $\fwpm{\pi(\alpha)}\Phi$ is equivalent to the \wLTLf formula $\Phi_0$ where
  \begin{align*}
    \Phi_n &= \Ifthen{\varphi'_n}{\Phi} \\
    \Phi_\ell &= \wX{(\Ifthen{\varphi'_\ell}{\alpha})}
                    {(\wU{(\Ifthen{\varphi_{\ell+1}}{\alpha})}{\Phi_{\ell+1}})} 
                    &&\text{for } 0<\ell<n \\
    \Phi_0 &= \wX{(\Ifthen{\varphi'_0}{\one})}
                 {(\wU{(\Ifthen{\varphi_{1}}{\alpha})}{\Phi_{1}})} \,.
  \end{align*}
  Notice that the \emph{unambiguity} of the simple forward program $\pi$ of 
  \Cref{eq:simple-unambiguous-pi} is crucial for the equivalence to hold.
  Indeed, we have
  $$
  \usem{\Phi_0}(w,i)=\sum_{j_1,\ldots,j_n} 
	\Big( \prod_{i<k<j_n} \stepsem{\alpha}(w,k) \Big)
  \times \usem{\Phi}(w,j_n)
  $$
  where the sum ranges over all sequences of positions $i=j_0<j_1<\cdots<j_n=j\leq|w|$ such
  that $w,j_\ell\models\varphi'_\ell$ for all $0\leq\ell\leq n$ and
  $w,k\models\varphi_\ell$ for all $1\leq\ell\leq n$ and $j_{\ell-1}<k<j_\ell$.
  Since the program $\pi$ is \emph{unambiguous}, for all $j>i$, either $w,i,j\models\pi$ 
  and there is exactly one such sequence, or $w,i,j\not\models\pi$ 
  and there are no such sequences. Therefore,
	\begin{align*}
	  \usem{\Phi_0}(w,i)&=\sum_{j>i\mid w,i,j\models\pi} 
		\Big( \prod_{i<k<j} \stepsem{\alpha}(w,k) \Big)
	  \times \usem{\Phi}(w,j) 
	  = \usem{\fwpm{\pi(\alpha)}\Phi}(w,i) \,.
	\end{align*}
  This concludes the proof.
\end{proof}

\begin{example}
\label{ex:weighted-forward-ltl-programs}
  We revisit \Cref{ex:wFO,ex:wLTL}.  Let $L\subseteq\alphabet^+$ be a first-order
  definable language.  With the help of \wLTLf program modalities, we explain how to
  count in \wLTLf the number of infixes in $L$.

  Let $\psi=\bigvee_{a\in\Sigma\cap L}a$ be the \LTL formula such that $w,i\models\psi$ if
  and only if the infix of length one $w[i,i]\in L$. Then, the \wLTLf formula
  $\wF{(\Ifthen{\psi}{\one})}$ counts the number of such infixes in $L$.
  
  We turn to the infixes of length greater than one.  Let $\varphi(x_1,x_2)$ be a
  first-order formula with two free variables such that, for all words $w\in\alphabet^+$
  and positions $i,j\in\pos{w}$, we have $w\models\varphi(i,j)$ if and only if $i<j$ and
  the infix $w[i,j]$ belongs to $L$.  By \Cref{thm:kamp-programs},
  there is an \LTL program $\pi$ equivalent to $\varphi$, that is,
  $w,i,j\models\pi$ if and only if $i<j$ and $w[i,j]\in L$.  
  In fact, it follows from \Cref{lem:forward-part} proved in appendix, that we can choose $\pi$ to
	be a \emph{forward} \LTL program.  Now, we can check that the
  \wLTLf formula   $\wF{(\fwpm{\pi(\one)}{\one})}$ 
  computes the number of infixes $w[i,j]\in L$ with $i<j$.
  Hence, the \wLTLf formula $\wF{(\Ifthen{\psi}{\one})} + \wF{(\fwpm{\pi(\one)}{\one})}$
  counts the number of infixes in $L$.
  \qed
\end{example}

\begin{definition}[\wLTLf chains]
\label{def:wltl-chain}
  Let $\tau$ be an order type for a finite variable set $X$.  Let
  $C_0\prec_\tau C_1\prec_\tau\cdots\prec_\tau C_m$
  be the sequence of equivalence classes of $\preceq_\tau$ on
  $\widehat{X}=X\cup\{\fst,\lst\}$, listed in increasing order.  A
  \emph{\wLTLf $\tau$-chain} is an alternating sequence
  \[
    \overline{\Psi}
      =
    (\alpha_0,\Psi_1,\alpha_1,\ldots,\Psi_m,\alpha_m),
  \]
  where each $\alpha_r$ is a \stepLTL formula and each $\Psi_r$ is a \wLTLf
  program.
  
  Given a nonempty word $w$ and a valuation $\nu\colon\Variables\to\pos{w}$ with
  $X\subseteq\Variables$, 
  the value of the chain is 
  $\usem{\overline{\Psi}}(w,\nu)=\zero$ if $\nu$ is
  not compatible with $\tau$.  If $\nu$ is compatible with $\tau$, let $p_r$ be the
  position represented by the class $C_r$: namely, $p_r=1$ if $\fst\in C_r$,
  $p_r=|w|$ if $\lst\in C_r$, and $p_r=\nu(x)$ if $x\in C_r$.  Compatibility
  ensures that this is well defined.  Then
  \[
    \usem{\overline{\Psi}}(w,\nu)
      =
    \stepsem{\alpha_0}(w,p_0)\times
    \prod_{r=1}^{m}
      \left(
        \wsem{\Psi_r}(w,p_{r-1},p_r)\times
        \stepsem{\alpha_r}(w,p_r)
      \right).
  \]
\end{definition}

Thus equal variables, or variables equal to the first or last position, are represented
by the same boundary class and are not separated by an interval program.  Since 
\wLTLf programs are open at both endpoints, weights at the boundary positions are supplied
only by the adjacent \stepLTL formulas $\alpha_r$.  We also use finite sums of \wLTLf $\tau$-chains,
with semantics given by summing the values of the summands.

\medskip

The weighted analogue of \Cref{thm:fo-decomposition} translates \wFO formulas, once an
order type $\tau$ has been fixed, into finite sums of \wLTLf $\tau$-chains.  Recall from
\Cref{def:order-type} that $\chi_\tau$ is the Boolean \FO formula saying that the valuation
realizes order type $\tau$.

\begin{theorem}[Decomposition of \wFO into \wLTLf chains]
\label{thm:wfo-to-wltl-chains}
  Let $X$ be a finite set of variables and let $\tau$ be an order type on $X$.
  For every \wFO formula $\Phi$ with $\Free{\Phi}\subseteq X$, the guarded formula
  $\Ifthen{\chi_\tau}{\Phi}$ is equivalent to a finite sum of \wLTLf $\tau$-chains.
\end{theorem}

\Cref{thm:wfo-to-wltl-chains} will be proved in Appendix~\ref{app:weighted-kamp-theorem}.
We explain below how it implies our weighted Kamp theorem stated in \Cref{sec:overview}.
We use \emph{backward} weighted program modalities of the form $\bwpm{\Psi}\Phi$ with
$\Psi$ a \wLTLf program and $\Phi\in\wLTLb$. Notice that $\Psi$ is a \emph{forward} weighted program and the superscript ${}^{-1}$ belongs to the modality and does not denote a separately defined reverse weighted program. The semantics is defined by 
$$
\usem{\bwpm{\Psi}\Phi}(w,i)=
\sum_{j<i}~\usem{\Phi}(w,j)\times\wsem{\Psi}(w,j,i) \,. 
$$
Every \emph{backward} weighted program modalitiy $\bwpm{\Psi}\Phi$ can be translated to an equivalent \wLTLb formula (the proof of \Cref{lem:wltlf-program-modality} applies, mutatis mutandis).

\begin{proof}[Proof of \Cref{thm:weighted-kamp-general}]
  We already proved (\Cref{prop:wltls-to-wfo}) that every \wLTLs formula $\Phi$ has an equivalent
  one-free-variable \wFO formula $\Phi^\sharp(x)$. It follows also that $\Phi$ evaluated at the
  first position is equivalent to the \wFO sentence $\Sum{x}\Ifthen{(\forall y\,x\leq
  y)}{\Phi^\sharp(x)}$.

  Conversely, let $\Phi(x)$ be a \wFO formula.  Split $\Phi$ into the finite sum of its order-type
  components $\Ifthen{\chi_\tau}{\Phi}$, where $\tau$ ranges over order types on $\{x\}$.
  For each $\tau$, \Cref{thm:wfo-to-wltl-chains} gives a finite sum of
  \wLTLf $\tau$-chains.  There are four possible order types for $\{x\}$.
  In the translated formulas below, weighted program modalities are used only as
  shorthand for the corresponding \wLTLb or \wLTLf formulas.

  Suppose $\fst\prec_\tau x\prec_\tau\lst$. Then a \wLTLf $\tau$-chain has the form
  $(\alpha_0,\Psi_1,\alpha_1,\Psi_2,\alpha_2)$.
  It is translated to the following \wLTLs formula evaluated at $x$:
  \[
    \big( \bwpm{\Psi_1}(\Ifthen{\Fst}{\alpha_0}) \big)
		\times\alpha_1\times
    \big( \fwpm{\Psi_2}(\Ifthen{\Lst}{\alpha_2}) \big) \,.
  \]
  Here the last factor has value
  $\wsem{\Psi_2}(w,x,|w|)\times\stepsem{\alpha_2}(w,|w|)$,
  while the first factor has value
  $\stepsem{\alpha_0}(w,1)\times\wsem{\Psi_1}(w,1,x)$.
  Together with the middle factor $\alpha_1$, these give the contribution from the first
  position to $x$, the boundary weight at $x$, and the contribution from $x$ to the last
  position.

  Next suppose that $\fst=_\tau x\prec_\tau\lst$. Then a \wLTLf $\tau$-chain has the form
  $(\alpha_0,\Psi_1,\alpha_1)$, and it is translated to
  $\one\times(\Ifthen{\Fst}{\alpha_0})\times\fwpm{\Psi_1}(\Ifthen{\Lst}{\alpha_1})$.

  If $\fst\prec_\tau x=_\tau\lst$, a $\tau$-chain $(\alpha_0,\Psi_1,\alpha_1)$ translates to
  $(\bwpm{\Psi_1}(\Ifthen{\Fst}{\alpha_0}))\times(\Ifthen{\Lst}{\alpha_1})$.
  Finally, if $\fst=_\tau x=_\tau\lst$, a $\tau$-chain $(\alpha_0)$ yields
  $\Ifthen{(\Fst\wedge\Lst)}{\alpha_0}$.
  Summing these formulas over the finitely many chains and order types gives a \wLTLs formula
  equivalent to $\Phi(x)$.
	This concludes the proof of \Cref{thm:weighted-kamp-general}~(one-free-variable).

  \medskip

	It remains to prove that, given a \wFO sentence $\Phi$ we can construct an equivalent \wLTLf formula evaluated at the first position. Consider first the \wLTLs formula $\Phi^\sharp$ constructed above, equivalent to the \wFO formula $\Phi$: 
	$\usem{\Phi^\sharp}(w,i)=\usem{\Phi}(w,[x\mapsto i])=\usem{\Phi}(w,)$ for all positions $i$ in $w$. This holds in particular for the first position $i=1$. 
	
	Evaluated at the first position, a \emph{simple} \wLTLb formula $\Psi$ is equivalent to a \stepLTL formula. Indeed, we have $\usem{\wY{\alpha}{\Psi}}(w,1)=\zero$ and $\usem{\wS{\alpha}{\Psi}}(w,1)=\usem{\Psi}(w,1)$. 
	It follows, using \Cref{lem:wltl-step-products}, that every \wLTLs formula is equivalent, at the first position, to some \wLTLf formula.
\end{proof}

\begin{proof}[Proof of \Cref{thm:weighted-kamp-commutative}]
	From our main result (\Cref{thm:weighted-kamp-general}), we already have the expressive equivalences $\wFO\equiv\wLTLs$ (one-free-variable) and $\wFO\equiv\wLTLf$ (sentences).
	It remains to use the expressive equivalence between \wFO and $\wFO(\times)$ over commutative semirings (\Cref{prop:wfo-products}), and the fact that \wLTL is expressively contained in $\wFO(\times)$, even over arbitrary semirings (\Cref{prop:wltl-to-wfo-times}).
\end{proof}


\section{Expressive incompleteness of fragments of \wLTL} 
\label{sec:expressive_power_of_fragments_of_wltl}

The Hadamard product operator is necessary for the expressive power of \wLTL. 
Recall that \wLTLmx is the fragment of \wLTL without Hadamard product.

Consider the \wLTL formula
$\psi=(\wS{p}{(\Ifthen{\Fst}{\one})})\times(\wU{q}{(\Ifthen{\Lst}{\one})})$
over the commutative semiring $\N[p,q]$.
On a word of length $n$ at position $i$ it computes the monomial $p^{i-1}q^{n-i}$.
Using an aperiodicity argument, we show that $\psi$ cannot be expressed in \wLTLmx.

\begin{restatable}{proposition}{proptwowltlhadamard}
\label{prop:wltl-product-separation}
  Over the commutative semiring $\N[p,q]$, \wLTLmx is
  not closed under Hadamard product (when evaluated at arbitrary positions).
\end{restatable}

The weighted past modalities of \wLTL are also necessary for its expressive power at arbitrary positions, even over commutative semirings. Consider the commutative semiring $\N_{+,\times}$ and the \wLTLb formula $\Psi=\wS{2}{(\Ifthen{\Fst}{2})}$. 
We have $\usem{\Psi}(w,|w|)=2^{|w|}$. It is easy to see that this cannot be defined with a \wLTLf formula
$\Phi$ evaluated at the \emph{last} position. At the last position, we cannot use weighted next,
and weighted until boils down to its second argument. A \wLTLf formula which does not use weighted next or weighted until defines a function which takes finitely many values.

\subsection{Pure-future weighted \LTL} 
\label{sub:pure_future_weighted_ltl}

Since \wLTLf formulas only move \emph{forward}, it is natural to consider the fragment obtained by
restricting the Boolean test formulas $\varphi$ used in \stepLTL or in \wLTLf to be \emph{future}
\LTL formulas (not using $\Y$ or $\nS$). We call this fragment \emph{pure-future} \wLTLf. Given a
pure-future \wLTLf formula $\Phi$, for all words $w\in\Sigma^+$ and positions $i\in\pos{w}$, the
value $\usem{\Phi}(w,i)$ only depends on the suffix of $w$ starting at position $i$, hence the name
\emph{pure-future}. We show below that \emph{pure-future} \wLTLf is strictly less expressive than
\wFO or \wLTLf. This explains why, in the definition of \wLTLf, we allow arbitrary Boolean \LTL
formulas in tests.

We consider the semiring $\N_{+,\times}$ of natural numbers, the alphabet $\Sigma=\{a,b,c\}$ and
the \wLTLf formula $\Psi=\wG(\Ifthenelse{(b\nS a)}{2}{1})$ Given a word and a position
$i\in\pos{w}$ we have
\begin{equation}\label{eq:value}
  \usem{\Psi}(w,i)=2^{|\{j\geq i\mid w,j\models b\nS a\}|} \,.
\end{equation}
Notice that $\Psi$ evaluated at the first position is equivalent to the \wFO sentence
$\Prod{x} \Ifthenelse{\varphi(x)}{2}{1}$
where $\varphi(x)$ is an \FO formula with one free variable equivalent to the \LTL formula $b\nS a$.

\begin{restatable}{proposition}{proppurefuturewltl}\label{prop:pure-future-wltl}
	Consider the \wLTLf formula $\Psi=\wG(\Ifthenelse{(b\nS a)}{2}{1})$ and let the semiring be $\N_{+,\times}$.
  There is no pure-future \wLTLf formula $\Phi$ such that $\usem{\Psi}(w,1)=\usem{\Phi}(w,1)$ for
  all $w\in\Sigma^+$.
\end{restatable}

The proof idea is as follows. The Boolean tests of a pure-future formula depend only on the image
of the current suffix under a morphism to an aperiodic monoid. Hence, the value of the formula at
the first position is a sum over \emph{weightings}: cuttings of the word into boundedly many
segments, each weighted by a step formula, hence by weights that depend only on the monoid element
of the suffix. Now $b\nS a$ is a flip-flop set by $a$, kept by $b$ and reset by $c$. In a block
$c(b^qa)^{q+1}$, shifting the first $a$ one position to the right halves $\sem{\Psi}$, but a
weighting that does not cut the block cannot notice: by aperiodicity the shift merely permutes the
multiset of monoid elements it sees. Averaging over which block is modified gives the contradiction.

Notice that, over commutative semirings, pure-future \wLTLf is closed under Hadamard product: the
proof of \Cref{prop:wltl-products} applies, mutatis mutandis. It follows that the \wLTLf formula $\Psi$ cannot be expressed in pure-future \wLTL, the fragment of \wLTL without weighted past modalities $\Y$ or $\nS$ and with tests $\varphi$ restricted to \emph{future} \LTL formulas, but allowing Hadamard product.

As a consequence, we obtain that \wLTL lacks a natural analogue of the separation property of \LTL
first established by Gabbay~\cite{GabbayPSS80,Gabbay89} . The latter states that every \LTL formula
is equivalent to a Boolean combination of future \LTL formulas and past \LTL formulas.
The pure-separation weighted analogue would state that every \wLTL-formula is equivalent to a sum
of Hadamard products of pure-future \wLTL-formulas and pure-past \wLTL-formulas. Suppose $\Psi$
were equivalent to a pure-separated formula of this form. It is easy to see that every pure-past
\wLTL-formula is equivalent, over first positions, to a pure-present \stepLTL formula (i.e., a
\stepLTL formula not containing any temporal operators). It follows that $\Psi$ is equivalent, over
first positions, to a pure-future $\wLTL$-formula, which we have already established is
not the case. 



\section{Conclusion}\label{sec:discussion} 

In this paper, we have established semiring-weighted analogues of Kamp’s theorem over finite words, based on a general decomposition of weighted first-order formulas into chains of weighted temporal programs. Our results highlight fundamental differences between the Boolean and weighted settings with respect to separation, and they show the impact of commutativity on expressive equivalences between the logics in question. The connections we established between weighted temporal logic, weighted first-order logic, and weighted automata may provide a foundation for future investigations of algorithmic questions concerning weighted temporal logics.

We conclude by discussing some directions for future research.

\subparagraph{\wLTL versus $\wFO(\times)$ over arbitrary semirings}
We have established that, 
\begin{align*}
	\wFO &= \wLTLs \subseteq \wLTL \subseteq \wFO(\times)  
	\tag{one-free-variable, arbitrary semirings} 
	\\
	\wFO &= \wLTLs = \wLTL = \wFO(\times)  
	\tag{one-free-variable, commutative semirings} 
\end{align*}
and \wLTL is strictly more expressive than $\wFO=\wLTLs$ over arbitrary semirings (\Cref{ex:wltl-not-in-wAutomata}).
We conjecture a strict inclusion between \wLTL and $\wFO(\times)$ over arbitrary semirings.
We do not know whether \wLTL admits a natural characterization over arbitrary semirings. 

Note that $\wFO(\times)$ allows for sentences of the form
$\sum_x\sum_y ( \Phi_1(x,y)\times \Phi_2(x,y))$ where $\Phi_i=\prod_z\alpha_i(x,y,z))$.
We can think of such a sentence as
performing, for each pair $(x,y)$,  two consecutive scans of the input word.
While a \wLTL formula can share its current position between the two 
sides of a Hadamard product, it has no evident way of doing so for
a \emph{pair} of positions.

\subparagraph{Finite-variable fragments.}
In the Boolean case, Kamp's theorem implies that first-order logic over words collapses to its
three-variable fragment~\cite{ImmermanK89}. The two-variable
fragment, in turn, is captured by unary temporal logic, which uses
only the modalities next, previous, eventually, and once in the
past~\cite{EtessamiVW02}. 

Let the semiring be commutative. Our translation of \wLTL into $\wFO(\times)$ given in the
proof of \Cref{prop:wltl-to-wfo-times} only uses three variable names. Using the equivalence
$\wFO(\times)\equiv\wLTL$, we deduce that $\wFO(\times)$ has the three-variable
property:
every one-free-variable $\wFO(\times)$ formula has an equivalent $\wFO(\times)$ formula using at
most three variable names.

This does not imply that \wFO has the three-variable property over commutative semirings
since the proof that $\wFO\equiv\wFO(\times)$ (\Cref{prop:wfo-products}) uses the normal form of
\Cref{lem:wfo-normal-form} which does not reuse variable names.
Note that our direct translation of \wLTLf, \wLTLb, \wLTLs into \wFO over arbitrary
semirings (\Cref{prop:wltls-to-wfo}) does not reuse variables either: each weighted
modality introduces a summation variable that remains in scope.
This suggests the question of whether \wFO has a strict variable hierarchy.

A second question is whether there is a weighted analogue of the Etessami--Vardi--Wilke theorem,
characterizing the two-variable fragment of \wFO by a weighted unary temporal logic. If there is,
one can further ask for a corresponding class of weighted automata.

\subparagraph{Allowing arbitrary operator/quantifier nesting}
The restriction in the \wFO grammar is that the product quantifier $\Prod{x}$ may only be applied
to a first-order value expression $\alpha$. One variant is \wFOfull, obtained from \wFO by allowing
$\Prod{x}\Phi$ for an arbitrary weighted formula $\Phi$, thereby allowing sum and product
quantifiers to be nested arbitrarily. This logic is closed under Hadamard products already over
arbitrary semirings. Intuitively, this is so because pointwise products can be simulated by nested
product quantifiers.
Allowing arbitrary nesting of sum and product quantifiers, as in \wFOfull, leads in general beyond
the expressive power of ordinary weighted automata. Such unrestricted nesting is already present in
the broader weighted-logical framework of Droste and Gastin~\cite{DrosteGastin-TCS2007}. Over
commutative semirings, Nevatia and Monmege characterize $\wFOfull$ using aperiodic polynomially
ambiguous nested two-way weighted automata~\cite{NevatiaMonmege2023}. Their result also applies to
non-commutative semirings, but in that case the logic must distinguish left-to-right and
right-to-left product quantifiers.
In weighted temporal logics, the first argument of a weighted modality ($\X$, $\Y$, $\nU$ or $\nS$)
must be a step expression and hence cannot itself contain weighted modalities.  We can also consider \wLTLfull by allowing weighted modalities to be nested on the left as well: 
$\wX{\Phi}{\Phi}$, $\wU{\Phi}{\Phi}$, $\wY{\Phi}{\Phi}$ and $\wS{\Phi}{\Phi}$.
Is there a Kamp theorem linking \wLTLfull to \wFOfull?

\subparagraph{Other structures.}
Kamp-type theorems are known well beyond finite words, and weighted
logics have been studied on many of these structures. Natural next
targets include 
infinite words and 
Mazurkiewicz traces, as well as trees and nested words. 

\paragraph*{Acknowledgements and AI usage}
The collaboration that led to this paper originates in a Dagstuhl Seminar on
Semirings in Databases, Automata, and Logic (February 2025), where
Manfred Droste posed the question in an open problem workshop. We
thank Manfred, as well as C.\ Aiswarya, for fruitful discussions. 
Fable 5.1 produced an initial proof of \Cref{prop:pure-future-wltl}
featuring both the separating formula and the central proof strategy (segment-weighting,  averaging). The proof was further improved
by the authors.  
The authors checked and substantially revised the AI-generated material and take full responsibility for the result in question and its proof.

\bibliography{wLTL-wFO}

\newpage
\appendix

\section{\texorpdfstring{Details for \Cref{sec:unweighted}}{Details for Section 2}} 
\label{app:unweighted}

\subsection{Program modalities}

\ltlprogramcollapse*
\begin{proof}
  By induction on the  length of $\pi$. We use
	\begin{align*}
    \existsp{\test{\psi}}{\varphi}&\equiv \psi\land\varphi, &
    \existsp{\pi\cup\pi'}\varphi &\equiv \existsp{\pi}\varphi\lor\existsp{\pi'}\varphi, \\
    \existsp{\nextp{\psi}}\varphi&\equiv\X(\psi\nU\varphi), &
    \existsp{\pi;\pi'}\varphi &\equiv \existsp{\pi}(\existsp{\pi'}\varphi), \\
    \existsp{\prevp{\psi}}\varphi&\equiv\Y(\psi\nS\varphi) \,.
	\end{align*}
\end{proof}

\subsection{Normal form and separation} 

In \LTL programs, composition ($;$) distributes over union ($\cup$):
$\pi_1;(\pi_2\cup\pi_3)=\pi_1;\pi_2\cup\pi_1;\pi_3$ and
$(\pi_1\cup\pi_2);\pi_3=\pi_1;\pi_3\cup\pi_2;\pi_3$.
Hence, every program is equivalent to a finite union of union-free programs, and every forward
program is equivalent to a finite union of union-free forward programs (note that ``union-free''
does not forbid disjunctions to be used inside tests). Moreover, such union-free programs can be
rewritten in a simple way by applying associativity of composition:

\begin{definition}[Simple programs]\label{def:simple-programs}
  \emph{Simple} programs are generated by the following syntax:
  \begin{align*}
    \pi &::= \stay \mid \test{\varphi};\pi \mid \nextp{\varphi};\pi \mid \prevp{\varphi};\pi
		\intertext{and simple forward programs are given by} 
    \pi &::= \stay \mid \test{\varphi};\pi \mid \nextp{\varphi};\pi 
  \end{align*}
  where $\varphi$ is an \emph{arbitrary} \LTL formula.
\end{definition}

\begin{restatable}{lemma}{lemsimplenormalform}
\label{lem:simple-normal-form}
  Every \LTL program is equivalent to a finite union of simple \LTL programs.  Every
  forward \LTL program is equivalent to a finite union of simple forward \LTL programs.
\end{restatable}

\begin{proof}
  Sequential composition distributes over union:
  $\pi;(\rho\cup\sigma)\equiv(\pi;\rho)\cup(\pi;\sigma)$ and
  $(\rho\cup\sigma);\pi\equiv(\rho;\pi)\cup(\sigma;\pi)$.  Repeatedly pushing every
  outer-level union upward rewrites the program as a finite union of programs generated
  from $\test{\varphi}$, $\nextp{\varphi}$, and $\prevp{\varphi}$ using only sequential
  composition. Right-associate every resulting union-free composition and
  append a final $\stay$; the resulting summands are simple programs in the prefix
  grammar. If the original program is forward, the rewrite never introduces a backward
  step.
\end{proof}

An \LTL program is \emph{strictly forward} if it is of the form $\nextp{\varphi}$, or it
is a union $\pi\cup\pi'$ of strictly forward programs, or it is a composition $\pi;\pi'$
of forward programs where (at least) one of the two programs is strictly forward.
Strictly backward programs are defined similarly.  Clearly, every strictly forward (resp.\
backward) program is forward (resp.\ backward).

A \emph{stationary} program is an \LTL program that does not use $\nextp{\varphi}$ or
$\prevp{\varphi}$.  Note that $\test{\varphi};\test{\psi}\equiv\test{\varphi\wedge\psi}$
and $\test{\varphi}\cup\test{\psi}\equiv\test{\varphi\vee\psi}$.  Hence, every stationary
program is equivalent to a single test program of the form $\test{\varphi}$.

\begin{lemma}[Program separation]
\label{lem:program-separation}
  Every \LTL program is equivalent to a union of a stationary program, a strictly forward 
  program, and a strictly backward program.
\end{lemma}
\begin{proof}
  By \Cref{lem:simple-normal-form}, it is enough to consider a simple program.  A simple
  program with only tests is a stationary program.  If a simple program contains both forward
  and backward steps, then, after merging adjacent tests and inserting trivial tests
  between adjacent moving steps, it contains a direction change of
  one of the forms
  $\nextp{\varphi_1};\test{\varphi_2};\prevp{\varphi_3}$ or
  $\prevp{\varphi_1};\test{\varphi_2};\nextp{\varphi_3}$.
  Use the rewrite rules
  \begin{align*}
    \nextp{\varphi_1};\test{\varphi_2};\prevp{\varphi_3}
    &\equiv \test{\psi} \\
    &\cup\nextp{\varphi_1};\test{\varphi_1\wedge\psi} \\
    &\cup\test{\psi\wedge\varphi_3};\prevp{\varphi_3}, \\
    \prevp{\varphi_1};\test{\varphi_2};\nextp{\varphi_3}
    &\equiv \test{\psi'} \\
    &\cup\prevp{\varphi_1};\test{\varphi_1\wedge\psi'} \\
    &\cup\test{\psi'\wedge\varphi_3};\nextp{\varphi_3},
  \end{align*}
  where
  $\psi=\existsp{\nextp{\varphi_1\wedge\varphi_3}}\varphi_2$ and
  $\psi'=\existsp{\prevp{\varphi_1\wedge\varphi_3}}\varphi_2$.  Each rewrite reduces
  the number of direction changes.
  Distributing composition over the resulting unions and iterating gives only stationary,
  strictly forward, and strictly backward union-free pieces.
\end{proof}

\subsection{Intersection and relative complement} 
\label{sub:intersection_and_relative_complement}

\begin{definition}[Intersection, complement, reverse]
  \label{def:intersection-complement-reverse}
  For programs $\pi,\rho$, the intersection $\pi\cap\rho$ and the complement $\pi^c$
  are defined semantically by
	\begin{align*}
	  w,i,j &\models\pi\cap\rho
	  &&\text{if}\qquad
	  w,i,j\models\pi\text{ and }w,i,j\models\rho, \\
	  w,i,j &\models\pi^c
	  &&\text{if}\qquad
	  w,i,j\not\models\pi \,.
	\end{align*}
  For a program $\pi$, the reverse $\pi^{-1}$ is defined semantically by
  \[
  w,i,j\models\pi^{-1}\quad\text{if}\quad w,j,i\models\pi .
  \]  
\end{definition}

\LTL programs are closed under reverse by the identities
\begin{align*}
  \test{\varphi}^{-1}&=\test{\varphi},&
  (\pi\cup\rho)^{-1}&=\pi^{-1}\cup\rho^{-1} \\
  (\nextp{\varphi})^{-1}&=\prevp{\varphi},&
  (\pi;\rho)^{-1}&=\rho^{-1};\pi^{-1}, \\
  (\prevp{\varphi})^{-1}&=\nextp{\varphi} \,.
\end{align*}
We see that the reverse of a forward program is backward, and conversely.

\begin{restatable}[Intersection of forward programs]{lemma}{forwardintersection}
\label{lem:forward-intersection}
  Forward \LTL programs are closed under intersection.
\end{restatable}

\begin{proof}
  Since every forward program is a finite union of simple forward programs and
  intersection distributes over union, it is enough to intersect simple forward
  programs.  The induction is governed by
	\begin{align*}
    \stay\cap\stay&=\stay, \\
    \stay\cap(\nextp{\varphi};\pi)&=\test{\False}, \\
    (\test{\varphi};\pi)\cap\rho&=\test{\varphi};(\pi\cap\rho),
	\end{align*}
  together with
  \begin{align*}
    (\nextp{\varphi};\pi)&\cap(\nextp{\psi};\rho)
    =\nextp{\varphi\wedge\psi};(\pi\cap\rho)\\
    &\cup\nextp{\varphi\wedge\psi};\test{\varphi};
      ((\nextp{\varphi};\pi)\cap\rho)\\
    &\cup\nextp{\varphi\wedge\psi};\test{\psi};
      (\pi\cap(\nextp{\psi};\rho)).
  \end{align*}
\end{proof}

\begin{lemma}[Monotonicity of simple programs]
\label{lem:simple-monotone}
  Let $\pi$ be a simple program.  Suppose
  $w,i,j\models\pi$ and $w,i',j'\models\pi$, with $i\leq i'$ and $j'\leq j$.  Then
  $w,i,j'\models\pi$ and $w,i',j\models\pi$.
\end{lemma}

\begin{proof}
  We argue by induction on the length of the simple program.  The case
  $\pi=\stay$ is immediate.  If
  $\pi=\test{\varphi};\rho$, then the two assumptions give
  $w,i\models\varphi$, $w,i'\models\varphi$,
  $w,i,j\models\rho$, and $w,i',j'\models\rho$.  The induction hypothesis for
  $\rho$ gives $w,i,j'\models\rho$ and $w,i',j\models\rho$; reattaching the source
  tests yields the desired conclusions.

  Suppose $\pi=\nextp{\varphi};\rho$.  Choose witnesses $k,k'$ such that
  $w,i,k\models\nextp{\varphi}$, $w,k,j\models\rho$,
  $w,i',k'\models\nextp{\varphi}$, and $w,k',j'\models\rho$.
  If $k\leq k'$, the induction hypothesis applied to $\rho$ gives
  $w,k,j'\models\rho$ and $w,k',j\models\rho$, so
  $w,i,j'\models\pi$ and $w,i',j\models\pi$.  If $k'\leq k$, then
  $w,i,k'\models\nextp{\varphi}$ and $w,i',k\models\nextp{\varphi}$, because every
  position between the corresponding endpoints still satisfies $\varphi$.  Together
  with $w,k',j'\models\rho$ and $w,k,j\models\rho$, this again yields the desired
  conclusions.  The case $\pi=\prevp{\varphi};\rho$ is symmetric.
\end{proof}

In the following, we often need to test whether we can follow an \LTL program $\pi$ from the current position. Hence, we write $\existsp{\pi}$ as shorthand for $\existsp{\pi}\True$.

\begin{restatable}[Convexity]{lemma}{simpleconvexity}
\label{lem:convexity}
  Let $\pi$ be a simple \LTL program.  \\
  Suppose $w,i,j\models\pi$ and $w,i,\ell\models\pi$, with $j\leq\ell$. 
  If $j\leq k\leq\ell$, then
  \[
    w,i,k\models\pi
    \quad\text{iff}\quad
    w,k\models\existsp{\pi^{-1}} .
  \]
  Dually, suppose $w,i,j\models\pi$ and $w,\ell,j\models\pi$, with $i\leq\ell$.
  If $i\leq k\leq\ell$, then
  \[
    w,k,j\models\pi
    \quad\text{iff}\quad
    w,k\models\existsp{\pi} .
  \]
\end{restatable}

\begin{proof}
  We start with the first part of the statement.
  The forward implication is immediate: from $w,i,k\models\pi$ we get
  $w,k,i\models\pi^{-1}$.

  Conversely, assume $w,k\models\existsp{\pi^{-1}}$.  Then for some $k'$ we have
  $w,k,k'\models\pi^{-1}$, equivalently $w,k',k\models\pi$.  If $k'\leq i$, apply
  \Cref{lem:simple-monotone} to $w,k',k\models\pi$ and $w,i,j\models\pi$; since
  $k'\leq i$ and $j\leq k$, we obtain $w,i,k\models\pi$.  If $i\leq k'$, apply the
  same lemma to $w,i,\ell\models\pi$ and $w,k',k\models\pi$; since $i\leq k'$ and
  $k\leq\ell$, we again obtain $w,i,k\models\pi$.

  For the second part of the statement, the forward implication is again immediate.  Conversely, assume
  $w,k\models\existsp{\pi}$ and choose $k'$ with $w,k,k'\models\pi$.  If $k'\leq j$,
  apply \Cref{lem:simple-monotone} to $w,i,j\models\pi$ and
  $w,k,k'\models\pi$; since $i\leq k$ and $k'\leq j$, we obtain
  $w,k,j\models\pi$.  If $j\leq k'$, apply the same lemma to
  $w,k,k'\models\pi$ and $w,\ell,j\models\pi$; since $k\leq\ell$ and
  $j\leq k'$, the conclusion is again $w,k,j\models\pi$.
\end{proof}

\begin{definition}[First and last targets]
\label{def:min-max}
  For a program $\pi$, define $\min\pi$ and $\max\pi$ semantically by
  \[
  \begin{array}{rll}
    w,i,j &\models\min\pi
      &\text{if }w,i,j\models\pi\text{ and }w,i,k\not\models\pi
        \text{ for all }k<j,\\
    w,i,j &\models\max\pi
      &\text{if }w,i,j\models\pi\text{ and }w,i,k\not\models\pi
        \text{ for all }k>j.
  \end{array}
  \]
\end{definition}

\begin{lemma}[Monotonicity of first and last targets]
\label{lem:min-max-monotone}
  Let $\pi$ be simple.  If $w,i,j\models\min\pi$,
  $w,i',j'\models\min\pi$, and $i\leq i'$, then $j\leq j'$.  Similarly, if
  $w,i,j\models\max\pi$, $w,i',j'\models\max\pi$, and $i\leq i'$, then $j\leq j'$.
\end{lemma}

\begin{proof}
  For $\min\pi$, suppose toward contradiction that $j'<j$.  By
  \Cref{lem:simple-monotone}, applied to $w,i,j\models\pi$ and $w,i',j'\models\pi$,
  we get $w,i,j'\models\pi$, contradicting that $j$ is the first target from $i$.
  The proof for $\max\pi$ is symmetric.
\end{proof}

\begin{restatable}[Definability of first and last targets]{lemma}{minmaxdefinability}
\label{lem:min-max-definability}
  If $\pi$ is a simple \LTL program, then $\min\pi$ and $\max\pi$ are equivalent
  to simple \LTL programs.
  Moreover, if $\pi$ is a simple \emph{forward} \LTL program, then $\min\pi$ and $\max\pi$
  are equivalent to simple \emph{forward} \LTL programs.
\end{restatable}

\begin{proof}
  For each simple program $\pi$, we define by induction simple programs $\pi_{\min}$ and 
  $\pi_{\max}$ equivalent to $\min\pi$ and $\max\pi$ respectively.
  When $\pi=\stay$, set $\pi_{\min}=\pi_{\max}=\stay$.  
  If $\pi=\test{\varphi};\rho$, set
  $\pi_{\min}=\test{\varphi};\rho_{\min}$ and
  $\pi_{\max}=\test{\varphi};\rho_{\max}$.

  Suppose $\pi=\nextp{\varphi};\rho$.  Define
	\begin{align*}
    \pi_{\min}&=\nextp{\varphi\wedge\neg\existsp{\rho}};\rho_{\min},
    \\
    \pi_{\max}&=\nextp{\varphi};\test{\neg(\varphi\wedge\existsp{\pi})};\rho_{\max} \,.
	\end{align*}
  For $\pi_{\min}$, the correctness can be seen as follows: Put
  $\psi=\varphi\wedge\neg\existsp{\rho}$.
  Notice first that $w,i\models\existsp{\pi_{\min}}$ implies 
  $w,i\models\existsp{\pi}$ (using induction for $\rho_{\min}$).
  Suppose now that $w,i\models\existsp{\pi}$ and choose the least $k$ such that
  $w,i,k\models\nextp{\varphi}$ and $w,k\models\existsp{\rho}$.  Then
  $w,i,k\models\nextp{\psi}$.  Let $j$ be such that $w,k,j\models\min\rho$.
  By induction we have $w,k,j\models\rho_{\min}$ and we get $w,i,j\models\pi_{\min}$.
  Assume that a smaller $\pi$-target $j'<j$ is witnessed through $k'$: 
  $w,i,k'\models\nextp{\varphi}$ and $w,k',j'\models\rho$.
  Then, $k'<k$ contradicts the minimality of $k$, 
  and $k\leq k'$ would, by \Cref{lem:simple-monotone} applied to $w,k,j\models\rho$ and
  $w,k',j'\models\rho$, give $w,k,j'\models\rho$, contradicting the minimality of $j$ for
  $\rho$.  Thus $j$ is the first $\pi$-target and $w,i,j\models\min\pi$.

  We spell out $\pi_{\max}$.  If $w,i,j\models\pi_{\max}$, choose $k$ such that
  $w,i,k\models\nextp{\varphi}$, $w,k\not\models\varphi\wedge\existsp{\pi}$, and
  $w,k,j\models\rho_{\max}$.  Then $w,i,j\models\pi$.  If also
  $w,i,j'\models\pi$, witnessed by $k'$ with
  $w,i,k'\models\nextp{\varphi}$ and $w,k',j'\models\rho$, then $k<k'$ is impossible:
  it would imply $w,k\models\varphi\wedge\existsp{\pi}$.  Hence $k'\leq k$.  If $j<j'$, then
  \Cref{lem:simple-monotone}, applied to $w,k',j'\models\rho$ and
  $w,k,j\models\rho$, gives $w,k,j'\models\rho$, contradicting
  $w,k,j\models\max\rho$.  Therefore $j'\leq j$ and $w,i,j\models\max\pi$.
  Conversely, if $w,i,j\models\max\pi$, let $k$ be maximal such that
  $w,i,k\models\nextp{\varphi}$ and $w,k,j\models\rho$.  Then
  $w,k,j\models\max\rho$ by maximality of $j$.  If
  $w,k\models\varphi\wedge\existsp{\pi}$, then for some $k',j'$ we have
  $w,k,k'\models\nextp{\varphi}$ and $w,k',j'\models\rho$.  Since
  $w,k\models\varphi$, this gives $w,i,k'\models\nextp{\varphi}$ and
  $w,i,j'\models\pi$, so $j'\leq j$.  By \Cref{lem:simple-monotone},
  $w,k',j\models\rho$, contradicting the maximality of $k$.
  We deduce that $w,i,j\models\pi_{\max}$.

  For $\pi=\prevp{\varphi};\rho$, the construction is similar with
	\begin{align*}
    \pi_{\min}&=\prevp{\varphi};\test{\neg(\varphi\wedge\existsp{\pi})};\rho_{\min}
    \\
    \pi_{\max}&=\prevp{\varphi\wedge\neg\existsp{\rho}};\rho_{\max} \,.
	\end{align*}
  The proofs are the order-duals of the forward arguments.
\end{proof}

\begin{restatable}[Forward part of programs]{lemma}{forwardpart}
\label{lem:forward-part}
  For every \LTL program $\pi$, the program $\Next^*\cap\pi$ is equivalent to a forward
  \LTL program.
\end{restatable}

\begin{proof}
  By \Cref{lem:program-separation}, $\pi$ is equivalent to a union of a stationary program,
  a strictly forward program, and a strictly backward program.
  Intersecting with $\Next^*$ keeps the stationary part and the strictly forward part, and
  makes the strictly backward part empty.  The resulting union is a forward \LTL program.
\end{proof}

\begin{restatable}[Relative complement of forward programs]{lemma}{forwardrelativecomplement}
\label{lem:forward-relative-complement}
  If $\pi$ is a forward \LTL program, then there is a forward \LTL program equivalent to
  the relative complement $\Next^*\cap\pi^c$.
\end{restatable}

\begin{proof}
  First suppose $\pi$ is a simple forward program.  We claim that
	\begin{align*}
    \Next^*\cap\pi^c &=
    (\test{\neg\existsp{\pi}};\Next^*)
    \cup(\Next^*\cap(\min\pi;\prev^+)) \\
    &\cup(\max\pi;\Next^+)
    \cup(\Next^*;\test{\neg\existsp{\pi^{-1}}}) \,.
	\end{align*}
  If a pair $(i,k)$ satisfies the right-hand side, then it is forward and cannot satisfy
  $\pi$: the first term says no target exists from $i$, the second lies before the first
  target, the third lies after the last target, and the fourth says $k$ is not a target
  from any source through $\pi^{-1}$.

  Conversely, suppose $w,i,k\models\Next^*\cap\pi^c$ and the first and fourth terms do
  not apply.  Then $w,i\models\existsp{\pi}$ and
  $w,k\models\existsp{\pi^{-1}}$.  Let $j,\ell$ be the first and last targets of $\pi$
  from $i$.  If the second and third terms do not apply, then $j\leq k\leq\ell$.
  By \Cref{lem:convexity}, $w,i,k\models\pi$, contradicting the assumption.  Thus the
  formula is correct.

  By \Cref{lem:min-max-definability}, $\min\pi$ and $\max\pi$ are forward programs, and by
  \Cref{lem:forward-part}, the second term can be made forward.  Hence the relative
  complement of a simple forward program is a forward program.
  
  For a finite union $\bigcup_r\pi_r$ of simple forward programs, use
  \[\textstyle
    \Next^*\cap\Bigl(\bigcup_r\pi_r\Bigr)^c
    =
    \Next^*\cap\Bigl(\bigcap_r\pi_r^c\Bigr)
    =
    \bigcap_r\bigl(\Next^*\cap\pi_r^c\bigr)
  \]
  and \Cref{lem:forward-intersection}.
\end{proof}


\subsection{First-order decomposition} 
\label{sub:first_order_decomposition}

\fodecomposition*
\begin{proof}
  Let $C_0\prec_\tau C_1\prec_\tau\cdots\prec_\tau C_M$ be the equivalence classes of
  $\preceq_\tau$ on $\widehat X=X\cup\{\fst,\lst\}$, listed in increasing order.
  Let $\True_\tau=(\Next^+,\ldots,\Next^+)$ be the 
  $\tau$-chain satisfied by all valuations compatible with $\tau$ and let 
  $\False_\tau=(\stay,\ldots,\stay)$ be the $\tau$-chain equivalent to false.
  
  The proof is by induction on $\phi$.
  If $\phi=(x\leq y)$ is an order atom, then $\phi\wedge\chi_\tau$ is equivalent to 
  $\True_\tau$ if $x\preceq_\tau y$ and it is equivalent to $\False_\tau$ otherwise.
  Assume that $\phi=P_a(x)$ and let $0\leq m\leq M$ be such that $x\in C_m$. 
  Then, $\phi\wedge\chi_\tau$ is equivalent to the chain of $\Next^+$ in which the $m$th 
  component is replaced with $\Next^+;\test{a}$ if $m>0$ and with $\test{a};\Next^+$ if 
  $m=0$. Disjunction is immediate.  
  
  For the last two cases, existential quantification and negation, we show below that
  $\phi\wedge\chi_\tau$ is equivalent to a finite disjunction of $\tau$-chains of forward
  \LTL programs, not necessarily simple.  To get the stronger statement, we decompose each
  forward program into a union of simple forward programs by \Cref{lem:simple-normal-form}
  and pull those unions out of the chains.
  
  Assume now that $\phi=\exists z\,\phi'$. We consider every possible refinement of 
  $\tau$ with $z$. For $1\leq m\leq M$, let $\tau_m^\circ$ be the refinement of $\tau$ 
  with $z$ strictly between $C_{m-1}$ and $C_m$. 
  For $0\leq m\leq M$, let $\tau_m$ be the refinement of $\tau$ with $z$ in $C_m$.
  The formula $\phi\wedge\chi_\tau$ is equivalent to the finite disjunction
  $$
  \phi\wedge\chi_\tau \equiv \bigvee_{0\leq m\leq M} \exists z\,(\phi'\wedge\chi_{\tau_m})
  \vee\bigvee_{1\leq m\leq M} \exists z\,(\phi'\wedge\chi_{\tau_m^\circ}) \,.
  $$
  By the induction hypothesis, $\phi'\wedge\chi_{\tau_m^\circ}$ is equivalent to a finite
  disjunction of $\tau_m^\circ$-chains of the form
  $(\pi_1,\ldots,\pi_{m-1},\pi'_m,\pi''_m,\pi_{m+1},\ldots,\pi_M)$.
  We deduce that $\exists z\,(\phi'\wedge\chi_{\tau_m^\circ})$ is equivalent to the 
  finite disjunction of the $\tau$-chains
  $(\pi_1,\ldots,\pi_{m-1},\pi_m,\pi_{m+1},\ldots,\pi_M)$ where the two programs 
  $\pi'_m,\pi''_m$ around $z$ are replaced with 
  $$
  \pi_m = (\Next^+\cap\pi'_m);(\Next^+\cap\pi''_m) \,.
  $$
  Let $a_m\in\widehat{X}$ be a representative of the class $C_m$.
  Given a nonempty word $w$ and a valuation $\nu$ compatible with $\tau$, we have
  $$
  w,\nu\models\exists z\,(\phi'\wedge\chi_{\tau_m})
  \quad\text{iff}\quad
  w,\nu[z\mapsto\widehat{\nu}(a_m)]\models\phi'\wedge\chi_{\tau_m}
  $$
  Using again the induction hypothesis, $\phi'\wedge\chi_{\tau_m}$ is equivalent to a finite
  disjunction of $\tau_m$-chains. Notice that a $\tau_m$-chain $\overline{\pi}$ consists 
  of $M$ programs and can also be interpreted as a $\tau$-chain. Moreover, we have
  $w,\nu[z\mapsto\widehat{\nu}(a_m)]\models\overline{\pi}$ when $\overline{\pi}$ is seen 
  as a $\tau_m$-chain if and only if $w,\nu\models\overline{\pi}$ when $\overline{\pi}$ 
  is seen as a $\tau$-chain. Therefore, $\exists z\,(\phi'\wedge\chi_{\tau_m})$ is 
  equivalent to a finite disjunction of $\tau$-chains.
  
  It remains to deal with negation: $\phi=\neg\phi'$.   Negating a $\tau$-chain
  $\overline{\pi}=(\pi_1,\ldots,\pi_M)$ under $\chi_\tau$ says that at least one of its
  interval programs fails:
  $$
  \neg\overline{\pi}\wedge\chi_\tau \equiv \hspace{-.8em}\bigvee_{1\leq m\leq M}\hspace{-.8em}
  (\Next^+,\ldots,\Next^+,\Next^*\cap\pi_m^c,\Next^+,\ldots,\Next^+) \,.
  $$
  By \Cref{lem:forward-relative-complement}, the relative complement $\Next^*\cap\pi_m^c$ 
  is equivalent to a forward program.
  
  Suppose by induction that $\phi'\wedge\chi_\tau$ is a finite disjunction of
  $\tau$-chains $\overline{\pi}^\ell$.  Then,
  $\neg\phi'\wedge\chi_\tau\equiv\neg(\phi'\wedge\chi_\tau)\wedge\chi_\tau$ is a finite
  conjunction of $\neg\overline{\pi}^\ell\wedge\chi_\tau$, each being a finite disjunction
  of $\tau$-chains.
  After De Morgan's law, we obtain a finite disjunction of finite conjunctions of 
  $\tau$-chains. A finite conjunction of $\tau$-chains is again a $\tau$-chain because
  forward \LTL programs are closed under intersection by \Cref{lem:forward-intersection}.  
\end{proof}


\subsection{Expressive completeness for \LTL programs}
\kampprograms*

\begin{proof}
  The translation from \LTL programs to \FO is immediate from the semantics.  
  Conversely, let $\phi(x,y)$ be first-order.  As above, $\phi$ is equivalent to
  the disjunction of $\phi\wedge\chi_\tau$ over all order types $\tau$ for
  $\widehat{X}=\{x,y,\fst,\lst\}$.  If $\fst=_\tau\lst$ then $\phi\wedge\chi_\tau$ is
  equivalent to the \LTL program from $x$ to $y$
  $$
  \bigcup_{a\in A} \test{\Fst \wedge a \wedge \Lst}
  $$
  where 
  $A=\{a\in\Sigma\mid a,[x\mapsto 1,y\mapsto 1]\models\phi\}$.

  This leaves us with the cases with $\fst\prec_\tau\lst$, where we will apply \Cref{thm:fo-decomposition}.
  
  If $\fst\prec_\tau x\prec_\tau y\prec_\tau\lst$ then $\phi\wedge\chi_\tau$
  is equivalent to a finite disjunction of $\tau$-chains
  $(\pi_1,\pi_2,\pi_3)$ of forward \LTL programs.  
  Each such chain is equivalent, as a program from $x$ to $y$, to
  \[
    \test{\neg\Fst\wedge\existsp{\pi_1^{-1}}\Fst};
    (\pi_2\cap\Next^+);
    \test{\neg\Lst\wedge\existsp{\pi_3}\Lst}.
  \]
  Here we use Lemma~\ref{lem:forward-intersection} for taking the intersection of two forward \LTL programs.
  We handle similarly all cases where the order type $\tau$ satisfies $\fst\prec_\tau\lst$ and $x\preceq_\tau y$.
  Taking the union of all these forward programs, including the case $\fst=_\tau\lst$, we
  infer that $\phi(x,y)\wedge(x\leq y)$ is equivalent to a forward program $\rho_1$ from $x$
  to $y$.

  Symmetrically, $\phi(x,y)\wedge(y\leq x)$ is equivalent to a forward program $\rho_2$
  from $y$ to $x$.  Reversing $\rho_2$ and taking the union of the two ordered cases gives
  an \LTL program $\rho_1\cup\rho_2^{-1}$ from $x$ to $y$ equivalent to $\phi(x,y)$.
\end{proof}


\section{\texorpdfstring{Details for \Cref{sec:weighted-fo}}{Details for Section 3}} 
\label{app:wFO}

\lemwfonormalform*
\begin{proof}
  We already explained that including a \stepFO formula $\alpha$ at the level of \wFO is
  redundant.  The if-then-else operator at the level of \wFO is also redundant.  It can be
  pushed down to \stepFO using the following rules,  
  assuming that $x$ is not free in $\varphi$ for the last two equations, 
  \begin{align*}
    \Ifthenelse{\varphi}{\Phi_1}{\Phi_2}
      &\equiv \Ifthen{\varphi}{\Phi_1} + \Ifthen{\neg\varphi}{\Phi_2}, &
    \Ifthen{\varphi}{(\Sum{x}\Phi)} &\equiv \Sum{x}\Ifthen{\varphi}{\Phi},
		\\
    \Ifthen{\varphi}{(\Phi_1+\Phi_2)}
      &\equiv \Ifthen{\varphi}{\Phi_1} + \Ifthen{\varphi}{\Phi_2}, &
    \Ifthen{\varphi}{(\Prod{x}\alpha)} &\equiv \Prod{x}\Ifthen{\varphi}{\alpha},
		\\
    \Ifthen{\varphi_1}{(\Ifthen{\varphi_2}{\Phi})}
      &\equiv \Ifthen{(\varphi_1\wedge\varphi_2)}{\Phi} \,.
  \end{align*}
  Binary sums can then be pulled outward by
  \[
    \Sum{x}(\Phi_1+\Phi_2)
    \equiv
    \Sum{x}\Phi_1+\Sum{x}\Phi_2.
  \]
  This concludes the proof.
\end{proof}

\propwfoproducts*
\begin{proof}
  For \stepFO, closure under the Hadamard product over arbitrary semirings follows from:
  \begin{align*}
	(\Ifthenelse{\varphi}{\alpha_1}{\alpha_2})\times\beta  
	&= \Ifthenelse{\varphi}{(\alpha_1\times\beta)}{(\alpha_2\times\beta)} 
	\\
	\alpha\times(\Ifthenelse{\varphi}{\beta_1}{\beta_2})  
	&= \Ifthenelse{\varphi}{(\alpha\times\beta_1)}{(\alpha\times\beta_2)} 
  \end{align*}

  Closure of \wFO over commutative semirings follows from its equivalence with aperiodic weighted
  automata with polynomial ambiguity~\cite{DrosteGastin-TCS2007} and classical results. We give a
  direct proof below. We apply the normal form from \Cref{lem:wfo-normal-form}. Then, finite sums
  distribute outward and commutativity lets us synchronize the two products:
	\begin{align*}
	  \left(\Sum{\overline x}\Prod{z}\alpha\right)\times
	  \left(\Sum{\overline y}\Prod{z}\beta\right)
	  &\equiv \Sum{\overline x,\overline y}
	    \left(\left(\Prod{z}\alpha\right)\times
	    \left(\Prod{z}\beta\right)\right)
	  \equiv \Sum{\overline x,\overline y}\Prod{z}\alpha\times\beta \,.
	\end{align*}
  This concludes the proof.
\end{proof}


\section{\texorpdfstring{Details for \Cref{sec:weighted-ltl}}{Details for Section 4}} 
\label{app:wLTLf}

\lemwltlnormalform*
\begin{proof}
  The first step is to show that if-then-else is not necessary for \wLTL formulas.
  An if-then-else formula 
  $\Ifthenelse{\varphi}{\Phi}{\Psi} \equiv (\Ifthen{\varphi}{\Phi})+(\Ifthen{\neg\varphi}{\Psi})$
	can be replaced by a sum of two guarded formulas.
  It remains to push the if-then operator downward until it is absorbed by the
  \stepLTL formulas:
  \begin{align*}
    \Ifthen{\varphi_1}{(\Ifthen{\varphi_2}{\Phi})}
      &\equiv
    \Ifthen{(\varphi_1\wedge\varphi_2)}{\Phi},
    \\
    \Ifthen{\varphi}{(\Phi_1+\Phi_2)}
      &\equiv
    (\Ifthen{\varphi}{\Phi_1})+(\Ifthen{\varphi}{\Phi_2}),
		&
    \Ifthen{\varphi}{(\Phi_1\times\Phi_2)}
      &\equiv
    (\Ifthen{\varphi}{\Phi_1})\times(\Ifthen{\varphi}{\Phi_2}),
		\\
    \Ifthen{\varphi}{(\wX{\alpha}{\Phi})}
      &\equiv
    \wX{(\Ifthen{\varphi}{\alpha})}{\Phi},
    &
    \Ifthen{\varphi}{(\wU{\alpha}{\Phi})}
      &\equiv
    (\Ifthen{\varphi}{\Phi}) + \wX{(\Ifthen{\varphi}{\alpha})}{(\wU{\alpha}{\Phi})},
		\\
    \Ifthen{\varphi}{(\wY{\alpha}{\Phi})}
      &\equiv
    \wY{(\Ifthen{\varphi}{\alpha})}{\Phi},
    &
    \Ifthen{\varphi}{(\wS{\alpha}{\Phi})}
      &\equiv
    (\Ifthen{\varphi}{\Phi}) + \wY{(\Ifthen{\varphi}{\alpha})}{(\wS{\alpha}{\Phi})} \,.
  \end{align*}
  Sums can be pulled outward through weighted modalities
	\begin{align*}
    \wX{\alpha}{(\Phi_1+\Phi_2)}
    &\equiv
    \wX{\alpha}{\Phi_1}+\wX{\alpha}{\Phi_2},
    &
    \wU{\alpha}{(\Phi_1+\Phi_2)}
    &\equiv
    \wU{\alpha}{\Phi_1}+\wU{\alpha}{\Phi_2},
		\\
    \wY{\alpha}{(\Phi_1+\Phi_2)}
    &\equiv
    \wY{\alpha}{\Phi_1}+\wY{\alpha}{\Phi_2},
    &
    \wS{\alpha}{(\Phi_1+\Phi_2)}
    &\equiv
    \wS{\alpha}{\Phi_1}+\wS{\alpha}{\Phi_2} \,.
	\end{align*}
  The lemma follows directly for \wLTLf and \wLTLb. We also obtain the result for \wLTLs using distributivity of Hadamard product over sums.
\end{proof}

\propwltlproducts*
\begin{proof}
  By \Cref{lem:wltl-normal-form}, write each formula as a finite sum of simple \wLTLf
  formulas and distribute the product over these sums. It remains to show that the
  product of two simple formulas is \wLTLf-definable. In the identities below, a product
  on the left denotes the desired pointwise product; products on the right will be
  replaced by the equivalent \wLTLf formulas constructed inductively. As in \Cref{prop:wfo-products} for \stepFO, products of \stepLTL formulas are again \stepLTL formulas: distribute through their
  if-then-else constructors and multiply the resulting constants.

  We proceed by induction on the pair consisting of the total number of occurrences of
  weighted until in the two simple formulas, followed by their total syntactic size,
  ordered lexicographically. In this measure, \stepLTL formulas are treated as atoms.
  Consider now $\Phi\times\Psi$ where $\Phi,\Psi$ are simple \wLTLf formulas.
  The cases where $\Phi$ is a \stepLTL formula $\alpha$ or is of the form 
  $\wX{\alpha}{\Phi'}$ are handled by 
	\begin{align*}
	  \alpha&\times\beta
      &&\hspace{-1em}\equiv    (\alpha \times\beta),\\
    \alpha&\times(\wX{\beta}{\Psi})
      &&\hspace{-1em}\equiv\wX{(\alpha\times\beta)}{\Psi},\\
    \alpha&\times(\wU{\beta}{\Psi})
      &&\hspace{-1em}\equiv(\alpha\times\Psi)
        +\wX{(\alpha\times\beta)}{(\wU{\beta}{\Psi})}, \\[1ex]
    (\wX{\alpha}{\Phi})&\times\beta
      &&\hspace{-1em}\equiv\wX{(\alpha\times\beta)}{\Phi},\\
    (\wX{\alpha}{\Phi})&\times(\wX{\beta}{\Psi})
      &&\hspace{-1em}\equiv\wX{(\alpha\times\beta)}{(\Phi\times\Psi)},\\
    (\wX{\alpha}{\Phi})&\times(\wU{\beta}{\Psi})
      &&\hspace{-1em}\equiv((\wX{\alpha}{\Phi})\times\Psi)
        +\wX{(\alpha\times\beta)}{(\Phi\times(\wU{\beta}{\Psi}))}.
	\end{align*}
  By commutativity, this also takes care of the cases where $\Psi$ 
  is a \stepLTL formula $\beta$ or is of the form $\wX{\beta}{\Psi'}$. 
  Therefore, this leaves only the case where
  both sides have weighted until as their main operator.
  Let $\Phi=\wU{\alpha}{\Phi'}$ and $\Psi=\wU{\beta}{\Psi'}$. Then
  \begin{equation*}
    \Phi\times \Psi
      \equiv
    \wU{(\alpha\times\beta)}
      {\bigl((\Phi'\times \Psi)+((\wX{\alpha}{\Phi})\times\Psi')\bigr)}.
  \end{equation*}
  To verify the identity directly, expand the product of the two until sums at a
  position $i$. Its summands are indexed by a pair of target positions $j,\ell\geq i$,
  chosen for $\Phi$ and $\Psi$, respectively. Partition the pairs into $j\leq\ell$ and
  $\ell<j$. In the first case, the weights from $i$ through $j-1$ combine to give
  $\alpha\times\beta$ at each position, and the remaining contribution at $j$ is
  $\usem{\Phi'\times \Psi}(w,j)$. In the second case, the same combined weights $\alpha\times\beta$
  run through $\ell-1$, and the remaining contribution at $\ell$ is
  $\usem{(\wX{\alpha}{\Phi})\times\Psi'}(w,\ell)$. By commutativity, these factors may be
  collected in that order. Since the cases are disjoint and exhaustive, their sum is
  precisely the displayed weighted-until formula.

  Note that, in the last identity, both $\Phi'\times \Psi$ and
  $(\wX{\alpha}{\Phi})\times\Psi'$ have one fewer occurrence of weighted until than
  $\Phi\times \Psi$. Thus the induction is well founded.
	
	The same proof applies, mutatis mutandis, for \wLTLb.
\end{proof}

\lemclosurestepproduct*

\begin{proof}
  First note that \stepLTL formulas are closed under Hadamard products: for $\stepLTL$ formulas
  $\alpha,\beta$ there is a \stepLTL formula equivalent to $\alpha\times\beta$, i.e., with value
  $\stepsem{\alpha}(w,i)\times\stepsem{\beta}(w,i)$. This follows by induction from the conditional
  syntax of \stepLTL formulas.

  We now argue by induction on the \wLTLf-formula $\Phi$.  The sum and conditional cases are handled by
  \[
    \alpha\times(\Phi_1+\Phi_2)
    \equiv
    \alpha\times\Phi_1+\alpha\times\Phi_2,
    \qquad
    \alpha\times(\Ifthenelse{\varphi}{\Phi_1}{\Phi_2})
    \equiv
    \Ifthenelse{\varphi}{(\alpha\times\Phi_1)}{(\alpha\times\Phi_2)} \,.
  \]
  The weighted modalities are handled with
  \begin{align*}
    \alpha\times(\wX{\beta}{\Phi})
      &\equiv
    \wX{(\alpha\times\beta)}{\Phi},
    &
    \alpha\times(\wU{\beta}{\Phi})
      &\equiv
    (\alpha\times\Phi)+\wX{(\alpha\times\beta)}{(\wU{\beta}{\Phi})} \,.
  \end{align*}
	The proof is similar for $\Phi\times\alpha$ where $\Phi$ is a $\wLTLb$-formula.
\end{proof}


\section{\texorpdfstring{Details for \Cref{sec:weighted_kamp_theorem}}{Details for Section 5}} 
\label{app:weighted-kamp-theorem}

\subsection{Unambiguous \LTL programs} 
\label{sub:unambiguous_programs}

\programdisambiguation*

In order to prove this proposition, we have to revisit all the results of \Cref{sub:intersection_and_relative_complement} and establish unambiguous versions of these results. 

In the following, compositions displayed without parentheses in union-free programs are understood to be right-associated, in accordance with the grammar in \Cref{def:simple-programs}.

\begin{lemma}[Intersection in unambiguous simple normal form]
\label{lem:unambiguous-intersection}
  The intersection of two unambiguous simple forward \LTL programs is equivalent to a
  finite unambiguous union of unambiguous simple forward \LTL programs.  Consequently,
  the same holds for the intersection of two finite unambiguous unions of unambiguous
  simple forward programs.
\end{lemma}

\begin{proof}
  We strengthen the induction from \Cref{lem:forward-intersection}, using the sum of the
  lengths of the two unambiguous simple forward programs as induction parameter.  The
  $\stay$ cases and the test cases use
	\begin{align*}
    \stay\cap\stay&\equiv\stay,
    \\
    \stay\cap(\nextp{\varphi};\pi)&\equiv\test{\False};\stay,
    \\
    (\test{\varphi};\pi)\cap\rho&\equiv\test{\varphi};(\pi\cap\rho),
	\end{align*}
  together with the symmetric identities.  If the inductive intersection $\pi\cap\rho$ is
  a union, the test prefix is distributed over its summands.  This preserves simplicity,
  unambiguity, and disjointness.

  The only nontrivial case is
  \begin{align*}
    (\nextp{\varphi};\pi)&\cap(\nextp{\psi};\rho)
    \equiv\nextp{\varphi\wedge\psi};(\pi\cap\rho)\\
    &\cup\nextp{\varphi\wedge\psi};\test{\varphi};
      ((\nextp{\varphi};\pi)\cap\rho)\\
    &\cup\nextp{\varphi\wedge\psi};\test{\psi};
      (\pi\cap(\nextp{\psi};\rho)) \,.
  \end{align*}
  Apply the induction hypothesis to the three intersections on the right and distribute
  the displayed prefixes over the resulting unions.  The outputs are simple forward
  programs because
  the prefixes are added without changing the right-associated structure.
  To establish unambiguity, we have to show that in the right-hand side, the two
  unions and the first composition of each term are unambiguous.
  Unambiguity of the unions and compositions coming from the induction hypothesis
  applied to the three intersections is preserved when distributing the prefixes.

  Assume that $w,i,j$ satisfies the left-hand side and let $k$ and $k'$ be the unique cuts
  of the two programs: $w,i,k\models\nextp{\varphi}$, $w,k,j\models\pi$, and
  $w,i,k'\models\nextp{\psi}$, $w,k',j\models\rho$.  
  The three displayed terms in the right-hand side correspond respectively to $k=k'$,
  $k'<k$, and $k<k'$, so they are disjoint. 
  The first cut of the first term is a cut for both $\nextp{\varphi};\pi$ and $\nextp{\psi};\rho$; 
  the first cut of the second term is a cut for $\nextp{\psi};\rho$;
  and the first cut of the last term is a cut for $\nextp{\varphi};\pi$.
  These cuts are therefore unique.

  Finally, if $\bigcup_r\pi_r$ and $\bigcup_s\rho_s$ are unambiguous unions, distribute
  their intersection as $\bigcup_{r,s}(\pi_r\cap\rho_s)$.  An overlap between branches
  with different indices would contradict disjointness in one of the two original unions.
\end{proof}

\begin{lemma}[Unambiguous first and last targets]
\label{lem:unambiguous-min-max}
  If $\pi$ is a simple program, then the simple programs defining $\min\pi$ and
  $\max\pi$ in \Cref{lem:min-max-definability} can be chosen unambiguous.  Moreover, if
  $\pi$ is simple forward, they can be chosen simple forward.
\end{lemma}

\begin{proof}
  Use the inductive constructions from \Cref{lem:min-max-definability}.  The cases
  $\pi=\stay$ and $\pi=\test{\varphi};\rho$ are immediate from the induction
  hypothesis.  Suppose $\pi=\nextp{\varphi};\rho$ and put
  $\psi=\varphi\wedge\neg\existsp{\rho}$.  The constructions are
	\begin{align*}
    \pi_{\min}&=\nextp{\psi};\rho_{\min},
    \\
    \pi_{\max}&=\nextp{\varphi};\test{\neg(\varphi\wedge\existsp{\pi})};\rho_{\max} \,.
	\end{align*}
  If two first cuts $k<k'$ occurred in a computation of $\pi_{\min}$ with fixed endpoints
  $i,j$, then $w,k\models\psi$ because $i<k<k'$ lies inside the second $\nextp{\psi}$ step,
  whereas the suffix $w,k,j\models\rho_{\min}$ implies $w,k\models\existsp{\rho}$, a
  contradiction.

  For $\pi_{\max}$, suppose similarly that $k<k'$ are two first cuts.  The second
  $\nextp{\varphi}$ step gives $w,k\models\varphi$, and its suffix through $k'$ gives
  $w,k\models\existsp{\pi}$.  This contradicts the test at $k$ in the first
  computation.  Thus the first cuts are unique, and uniqueness within
  $\rho_{\min}$ and $\rho_{\max}$ follows by induction.

  The case $\pi=\prevp{\varphi};\rho$ is the order dual.
\end{proof}

\begin{lemma}[Unambiguous before-minimum region]
\label{lem:unambiguous-min-prev-forward}
  If $\pi$ is a simple forward program, then
  $\Next^*\cap(\min\pi;\prev^+)$ is equivalent to a finite unambiguous union of
  unambiguous simple forward programs.
\end{lemma}

\begin{proof}
  We proceed by induction on $\pi$.  For $\pi=\stay$ the relation is empty and is
  represented by the unambiguous simple forward program $\test{\False};\stay$.  If
  $\pi=\test{\varphi};\rho$, then
  \[
    \Next^*\cap(\min\pi;\prev^+)
    \equiv
    \test{\varphi};\bigl(\Next^*\cap(\min\rho;\prev^+)\bigr).
  \]
  Distribute the test prefix over the unambiguous union supplied by the induction
  hypothesis.

  Let $\pi=\nextp{\varphi};\rho$ and put $\psi=\varphi\wedge\neg\existsp{\rho}$.
  We have $\min\pi\equiv\pi_{\min}=\nextp{\psi};\rho_{\min}$.
  We obtain
  \begin{align*}
    \Next^*\cap(\min\pi;\prev^+)
    \equiv \test{\existsp{\pi}}
    &\cup\nextp{\psi};\test{\psi\wedge\existsp{\pi}}
	  \tag{$*$}
		\\
    &\cup\nextp{\psi};\bigl(\Next^*\cap(\min\rho;\prev^+)\bigr) \,.
		\notag
  \end{align*}
  Indeed, relative to the first cut in the program $\pi_{\min}$, a position
  before the first $\pi$-target is either the source itself, strictly between the source
  and that cut, or at or beyond the cut but before the first $\rho$-target.  These are
  exactly the three displayed cases.

  Append a terminal $\stay$ to the first two terms, and distribute the prefix
  $\nextp{\psi}$ over the unambiguous union obtained inductively in the third term.  This
  puts every summand in simple forward form.
  
  The first term stays at the source, whereas the other two move strictly forward, hence
  are disjoint from the first term.  We show that the second and third terms are also
  disjoint by contradiction. Suppose the second and third terms are satisfied by $w,i,j$ 
  and the third term is witnessed through a cut $k\leq j$.  Its suffix implies
  $w,k\models\existsp{\rho}$.  If $k<j$, the second term's $\nextp{\psi}$ step requires
  $w,k\models\psi$; if $k=j$, its endpoint test requires the same.  Both are
  contradictions with $w,k\models\existsp{\rho}$.

  Finally, the cut in a third-term computation is unique: if $k<k'$ were two such cuts,
  the $\nextp{\psi}$ step ending at $k'$ would give $w,k\models\psi$, while the inductive
  suffix starting at $k$ would give $w,k\models\existsp{\rho}$, a contradiction.
  Disjointness and unambiguity after the cut follow from the induction hypothesis.  Thus
  the union in $(*)$ has the required form.
\end{proof}

\begin{lemma}[Unambiguous after-maximum region]
\label{lem:unambiguous-max-next-forward}
  If $\pi$ is a simple forward program, then $\max\pi;\Next^+$ is equivalent to an
  unambiguous simple forward program.
\end{lemma}

\begin{proof}
  We construct directly by induction an unambiguous simple forward program $A_\pi$ equivalent to
  $\max\pi;\Next^+$, rather than starting from the unamgibuous program 
  $(\pi_{\max});\Next^{+}$ and right-reassociating to get a simple forward program complying with the 
  grammar of \Cref{def:simple-programs} (recall that associativity does not preserve 
  unambiguity).  
  Set $A_{\stay}=\nextp{\True};\stay$.  If $\pi=\test{\varphi};\rho$, set
  $A_\pi=\test{\varphi};A_\rho$.
  Suppose $\pi=\nextp{\varphi};\rho$.  The construction in
  \Cref{lem:min-max-definability} uses
  \[
    \pi_{\max}=\nextp{\varphi};
      \test{\neg(\varphi\wedge\existsp{\pi})};\rho_{\max}.
  \]
  Accordingly, define
  \[
    A_\pi=\nextp{\varphi};
      (\test{\neg(\varphi\wedge\existsp{\pi})};A_\rho).
  \]
  This is a simple forward program and is equivalent to $\max\pi;\Next^+$ by induction.  To prove
  unambiguity of its first composition, suppose that $k<k'$ are two first cuts for
  fixed endpoints.  The second $\nextp{\varphi}$ step implies $w,k\models\varphi$.
  Moreover, the suffix $A_\rho$ from $k'$ implies that $w,k'\models\existsp{\rho}$, and
  hence that $w,k\models\existsp{\pi}$.  This contradicts the test
  $\neg(\varphi\wedge\existsp{\pi})$ at $k$ in the first computation.  The remaining
  compositions are unambiguous by induction or because one factor is a test.
\end{proof}

\begin{lemma}[Unambiguous relative complement]
\label{lem:unambiguous-relative-complement}
  If $\pi$ is a forward \LTL program, then $\Next^*\cap\pi^c$ is equivalent to a
  finite unambiguous union of unambiguous simple forward programs.
\end{lemma}

\begin{proof}
  We first record two elementary operations on simple forward programs.  Prefixing an
  unambiguous simple forward program by a test preserves simplicity and unambiguity.  For
  an unambiguous simple forward program $\sigma$ and an \LTL formula $\chi$, write
  $\sigma\circ\test{\chi}$ for the program obtained by replacing the
  terminal $\stay$ in $\sigma$ by $(\test{\chi};\stay)$.  This is an unambiguous simple
  forward program equivalent to $\sigma;\test{\chi}$, constructed carefully without
  applying associativity (since associativity does not in general preserve unambiguity).
  Both operations also preserve disjointness between summands.

  Suppose first that $\pi$ is a simple forward program.  
  By \Cref{lem:unambiguous-min-prev-forward}, choose a finite unambiguous union
  \[
    B_\pi=\bigcup_{r=1}^m\beta_r
    \quad\text{equivalent to}\quad
    \Next^*\cap(\min\pi;\prev^+),
  \]
  where every $\beta_r$ is an unambiguous simple forward program.  Let $A_\pi$ be the
  unambiguous simple forward program supplied by
  \Cref{lem:unambiguous-max-next-forward}, so that
  $A_\pi\equiv\max\pi;\Next^+$.  Then:
    \[
  \begin{aligned}
    \Next^*\cap\pi^c \equiv{}
      &\test{\neg\existsp{\pi}};\stay\\
      &\cup\test{\neg\existsp{\pi}};(\Next^+;\stay)\\
      &\cup\test{\existsp{\pi}\wedge\neg\existsp{\pi^{-1}}};\stay\\
      &\cup\test{\existsp{\pi}};(\Next^+;(\test{\neg\existsp{\pi^{-1}}};\stay))\\
      &\cup\bigcup_{r=1}^m
        \test{\existsp{\pi}};\bigl(\beta_r\circ\test{\existsp{\pi^{-1}}}\bigr)\\
      &\cup\test{\existsp{\pi}};\bigl(A_\pi\circ\test{\existsp{\pi^{-1}}}\bigr).
  \end{aligned}
  \]
  Correctness is the same four-case argument as in \Cref{lem:forward-relative-complement}:
  the first two lines cover sources with no $\pi$-target, the next two cover sources with
  a $\pi$-target but endpoints with no incoming $\pi$-edge, and the final two cover
  endpoints respectively before the first and after the last $\pi$-target.  In the first
  two cases, and again in the next two, the stationary and strictly moving alternatives have
  been separated explicitly.

  All displayed summands are unambiguous simple forward programs by construction.  They
  are pairwise disjoint: the source tests separate the first two lines from the
  remaining lines, the target tests separate the next two from the final two, and a
  position cannot be both before the first target and after the last target of $\pi$.
  Disjointness among the $\beta_r$ branches follows from the choice of $B_\pi$.

  For an arbitrary forward program, take simple forward normal form
  $\pi\equiv\bigcup_{i=1}^n\pi_i$.  Then
  \[
    \Next^*\cap\pi^c
      =\bigcap_{i=1}^n(\Next^*\cap\pi_i^c).
  \]
  By the simple-forward case above, each factor $\Next^*\cap\pi_i^c$ is a finite unambiguous 
  union of unambiguous simple forward programs.
  By repeated application of distributivity of intersection over union and 
  of \Cref{lem:unambiguous-intersection} for intersection of unambiguous simple forward 
  programs, we obtain the desired form equivalent to $\Next^*\cap\pi^c$.  
\end{proof}

\begin{proof}[Proof of \Cref{prop:program-disambiguation}.]
  Suppose first that $\pi$ is forward.  
  By \Cref{lem:forward-relative-complement}, choose a forward program $\rho$ equivalent to
  $\Next^*\cap\pi^c$.  Apply \Cref{lem:unambiguous-relative-complement} to the forward
  program $\rho$.  The result is a finite unambiguous union of unambiguous simple forward
  programs equivalent to
  \[
    \Next^*\cap \rho^c
      \equiv\Next^*\cap(\Next^*\cap\pi^c)^c
      \equiv\pi,
  \]
  where the last equivalence uses that every forward relation is contained in $\Next^*$.
  
  Let $\pi$ be a backward \LTL program.  Its reverse $\pi^{-1}$ is a forward \LTL
  program.  We have seen above that we can construct an \emph{unambiguous} forward \LTL
  program $\rho$ which is equivalent to $\pi^{-1}$.
  Notice that the reverse of an \emph{unambiguous} \LTL program is \emph{unambiguous}.
  Hence, $\rho^{-1}$ is an unambiguous backward \LTL program which is equivalent to $\pi$.
  
  For an arbitrary program $\pi$, apply \Cref{lem:program-separation}: the program
  $\pi$ is equivalent to $\pi_b\cup \pi_s\cup \pi_f$ where $\pi_b$ is a strictly backward
  program, $\pi_s$ is a stationary program and $\pi_f$ is a strictly forward program.
  Replace $\pi_f$ and $\pi_b$ by the unambiguous programs obtained above.  Their denoted
  relations remain respectively strictly forward and strictly backward, while $\pi_s$ contains
  only stationary pairs.  Hence these three relations are pairwise disjoint, and their union is
  an unambiguous program equivalent to the original program.
\end{proof}

A finite disjunction of \LTL $\tau$-chains is \emph{unambiguous} if no valuation satisfies two
distinct disjuncts.

\begin{restatable}[Disambiguation of \LTL chains]{lemma}{chaindisambiguation}
\label{lem:chain-disambiguation}
  Let $X$ be a finite set of first-order variables and let $\tau$ be an order type for $X$
  with $\fst\prec_\tau\lst$.  Every finite disjunction of \LTL $\tau$-chains is equivalent
  to an \emph{unambiguous} finite disjunction of \LTL $\tau$-chains of \emph{unambiguous} simple
  forward \LTL programs.
\end{restatable}

\begin{proof}
  Let $C_0\prec_\tau\cdots\prec_\tau C_M$ be the equivalence classes of $\tau$.
  Let $\bigvee_{\ell\in L}\overline{\pi}^{\ell}$ be a finite disjunction of
  $\tau$-chains of forward \LTL programs, with
  $\overline{\pi}^{\ell}=(\pi_1^\ell,\ldots,\pi_{M}^\ell)$.  For $K\subseteq L$ define
  \[
    \pi_m^K =
    \Big(\bigcap_{\ell\in K}\pi_m^\ell\Big)
    \cap
    \Big(\bigcap_{\ell\in L\setminus K}
      \bigl(\Next^*\cap(\pi_m^\ell)^c\bigr)\Big).
  \]
  An empty intersection in this definition is understood as $\Next^*$, the universal
  relation on forward pairs.  By
  \Cref{lem:forward-intersection,lem:forward-relative-complement}, every $\pi_m^K$ is
  equivalent to a forward program; choose such a representative and continue to denote
  it by $\pi_m^K$.

  Choose representatives $a_m\in C_m$ for $0\leq m\leq M$.  For a word $w$ and a valuation
  $\nu$ compatible with $\tau$, define for each $1\leq m\leq M$
  \[
    K_m=\{\ell\in L\mid
      w,\widehat\nu(a_{m-1}),\widehat\nu(a_m)\models\pi_m^\ell\}.
  \]
  Note that $w,\nu\models\pi_m^K$ if and only if $K=K_m$.
  Each valuation compatible with $\tau$ determines a unique tuple $(K_1,\ldots,K_M)$.  It
  satisfies one of the original chains $\overline{\pi}^{\ell}$ precisely when
  $\ell\in\bigcap_m K_m$.  Valuations incompatible with $\tau$ satisfy no $\tau$-chain.
  Hence, the original disjunction is equivalent to the disjunction of the chains
  $(\pi_1^{K_1},\ldots,\pi_M^{K_M})$ for which $\bigcap_m K_m\neq\emptyset$, and this
  disjunction is unambiguous.

  By \Cref{prop:program-disambiguation}, each forward program $\pi_m^K$ is equivalent to a
  finite unambiguous union of unambiguous simple forward programs.  Pull these unions
  outward through the chains.  
  Disjointness of the program union makes its chosen summand unique; disjointness of the
  partition above makes the tuple $(K_1,\ldots,K_M)$ unique.  The resulting finite
  disjunction of $\tau$-chains is therefore unambiguous, and every program occurring in it
  is an unambiguous simple forward program.
\end{proof}


\subsection{Proof of the weighted decomposition theorem} 
\label{sec:proof-wfo-to-wltl-chains}

For an order type $\tau$ on a finite set $X$ of variables, we write $a\precdot_\tau b$
when $a,b\in\widehat{X}=X\cup\{\fst,\lst\}$ are $\tau$-consecutive elements, i.e.,
$a\prec_\tau b$ and $c\preceq_\tau a$ or $b\preceq_\tau c$ for all $c\in\widehat{X}$.

\begin{definition}[Deterministic expansions]
\label{def:deterministic-expansion}
  Let $\tau$ be an order type for $X$ with $\fst\prec_\tau\lst$.
  A \emph{deterministic expansion} of $\chi_\tau$
  is a finite family $\mathcal E$ of triples $(U,\sigma,\overline{\eta})$ such that
  $U\supseteq X$,
  $\sigma$ is an order type over $U$ whose restriction to $X$ is $\tau$,
  $\overline{\eta}$ is an \LTL $\sigma$-chain,
  and the following conditions hold for every word $w$.
  \begin{enumerate}
    \item For every $(U,\sigma,\overline{\eta})$ in the expansion, if a valuation $\nu'$
    of the variables in $U$ satisfies $\overline{\eta}$, then the restriction
    $\nu=\nu'\restrict X$ satisfies $\chi_\tau$, i.e., is compatible with $\tau$.
    
    \item If a valuation $\nu$ of $X$ is compatible with $\tau$,
    then there is a unique
    $(U,\sigma,\overline{\eta})$ in the expansion and a unique valuation $\nu'$ of $U$
    with $\nu'\restrict X=\nu$ and $w,\nu'\models\overline{\eta}$.
  \end{enumerate}
\end{definition}

\begin{definition}[Localization]\label{def:localization}
  Let $U$ be a finite set of variables, let $z\notin U$, and let $\Phi$ be a finite set of
  first-order formulas with free variables among $U\cup\{z\}$.  Let $\sigma$ be an order
  type for $U$ with $\fst\prec_\sigma\lst$ and let $\overline{\eta}$ be an \LTL
  $\sigma$-chain.  We say that $\overline{\eta}$ is $\Phi$-\emph{localized} if
  \begin{enumerate}
    \item for every $\phi\in\Phi$ and every $a\in\widehat U=U\cup\{\fst,\lst\}$, there is
    an \LTL formula $\vartheta_{\phi,a}$ such that, for every word $w$ and valuation $\nu$
    of $U$ satisfying $\overline{\eta}$, we have
    $w,\widehat{\nu}(a)\models\vartheta_{\phi,a}$ iff
    $w,\nu[z\mapsto\widehat{\nu}(a)]\models\phi$.
  
    \item for every $\phi\in\Phi$ and every pair $a,b\in\widehat U=U\cup\{\fst,\lst\}$ 
    with $a\precdot_\sigma b$, there is an \LTL formula
    $\vartheta_{\phi,a,b}$ such that, for every word $w$ and valuation $\nu$ of $U$
    satisfying $\overline{\eta}$, for every position $k$ with
    $\widehat\nu(a)<k<\widehat\nu(b)$ we have $w,k\models\vartheta_{\phi,a,b}$ iff
    $w,\nu[z\mapsto k]\models\phi$.
  \end{enumerate}
\end{definition}
 
\begin{lemma}[Localizing finitely many tests]
\label{lem:localizing-finitely-many-tests-pg}
  Let $X$ be a finite set of variables, let $z\notin X$, and let $\Phi$ be a finite set of
  first-order formulas with free variables among $X\cup\{z\}$.  Let $\tau$ be an order
  type for $X$ with $\fst\prec_\tau\lst$. 
  The formula $\chi_\tau$ has a deterministic expansion whose members are all
  $\Phi$-localized.
\end{lemma}

The proof of this lemma is postponed to \Cref{sub:proof_of_the_localization_lemma}.
Here we show how these localized expansions are used to prove our main result,
\Cref{thm:wfo-to-wltl-chains}.  We start with the following special case.

\begin{proposition}[Product formulas]
\label{prop:product-formulas-pg}
  Let $X$ be a finite set of variables, let $z\notin X$, and let $\alpha$ be a \stepFO
  formula with free variables among $X\cup\{z\}$.
  For every order type $\tau$ over $X$, the guarded product formula
  \[
    \Ifthen{\chi_\tau}{\Prod{z}\alpha}
  \]
  is equivalent to a finite sum of \wLTLf $\tau$-chains.
\end{proposition}

\begin{proof}
  Let $\Phi$ be the finite set of Boolean first-order formulas occurring in $\alpha$.  
  We have $\Free\phi\subseteq X\cup\{z\}$ for each $\phi\in\Phi$. 

  Assume that $\fst=_\tau\lst$. Let $\nu$ be the constant valuation mapping every 
  variable in $X\cup\{z\}$ to 1. For each $\phi\in\Phi$, 
  let $A_\phi=\{a\in\Sigma\mid a,\nu\models\phi\}$.
  Let $\phi^\sharp$ be the \LTL formula $\bigvee_{a\in A_\phi}a$.
  Let $\alpha^\sharp$ be the \stepLTL formula obtained from $\alpha$ by replacing each
  $\phi\in\Phi$ with $\phi^\sharp$.  We can check that for all words $w$ of length 1, the
  \stepFO formula $\alpha$ is equivalent to the \stepLTL formula $\alpha^\sharp$:
  $\stepsem{\alpha}(w,\nu)=\stepsem{\alpha^\sharp}(w,1)$.
  Therefore, the \wFO guarded product $\Ifthen{\chi_\tau}{\Prod{z}\alpha}$ is 
  equivalent to the \wLTLf $\tau$-chain $\overline{\Psi}=(\alpha^\sharp)$.
  
  We assume in the following that $\fst\prec_\tau\lst$.
  By \Cref{lem:localizing-finitely-many-tests-pg}, 
  the formula $\chi_\tau$
  has a finite deterministic expansion whose members are all $\Phi$-localized.
  We show how to turn each member of this expansion into a \wLTLf $\tau$-chain; summing
  over the finitely many members then gives the result, because the expansion is
  deterministic.

  Fix one member $(U,\sigma,\overline{\eta})$ of this expansion.
  Let $D_0\prec_{\sigma}D_1\prec_{\sigma}\cdots\prec_{\sigma}D_q$ be the equivalence
  classes of $\sigma$, and write $\overline{\eta}=(\eta_1,\ldots,\eta_q)$.  
  Let $C_0\prec_\tau C_1\prec_\tau\cdots\prec_\tau C_m$ be the equivalence classes of
  $\tau$ (note that $m>0$ since $\fst\prec_\tau\lst$).  Since $\sigma$ extends $\tau$,
  each $C_r$ is contained in a unique class $D_{j_r}$, with $0=j_0< j_1<\cdots<j_m=q$.
  Choose a representative $a_t\in D_t$ for each $0\leq t\leq q$.  

  For each $0\leq t\leq q$ and $\phi\in\Phi$, let $\vartheta_{\phi,a_t}$ be the formula
  supplied by $\Phi$-localization of $\overline{\eta}$ at $a_t$ and let $\alpha_t$ be the
  \stepLTL formula obtained from $\alpha$ by replacing each $\phi\in\Phi$ with
  $\vartheta_{\phi,a_t}$.

  For each $1\leq t\leq q$, let $\vartheta_{\phi,a_{t-1},a_t}$ be the formula supplied by
  $\Phi$-localization of $\overline{\eta}$ on the interval $(a_{t-1},a_t)$ and let
  $\alpha_t^\circ$ be the \stepLTL formula obtained from $\alpha$ by replacing each
  $\phi\in\Phi$ with $\vartheta_{\phi,a_{t-1},a_t}$.
  
  For each original interval $C_{r-1}\prec_\tau C_r$, define the \wLTLf program
  $\Gamma_r$ by concatenating the refined intervals between $D_{j_{r-1}}$ and $D_{j_r}$:
  \[
    \Gamma_r =
    \eta_{j_{r-1}+1}(\alpha_{j_{r-1}+1}^{\circ});
    \alpha_{j_{r-1}+1};
    \cdots;
    \eta_{j_r-1}(\alpha_{j_r-1}^{\circ});
    \alpha_{j_r-1};
    \eta_{j_r}(\alpha_{j_r}^{\circ}),
  \]
  with the evident convention that if $j_r=j_{r-1}+1$ this is just
  $\eta_{j_r}(\alpha_{j_r}^{\circ})$.  Finally set
  \[
    \overline{\Psi}_{\overline{\eta}}=
    (\alpha_{j_0},\Gamma_1,\alpha_{j_1},\ldots,\Gamma_m,\alpha_{j_m}) \,.
  \]
  This is a \wLTLf $\tau$-chain: the auxiliary classes of $\sigma$ have been absorbed as
  intermediate positions in the weighted programs $\Gamma_r$.
  
  \begin{claim}
    For every word $w$ and valuation $\nu$ of $X$ compatible with $\tau$, 
    the value $\usem{\overline{\Psi}_{\overline{\eta}}}(w,\nu)$ is the sum, over all
    valuations $\nu'\supseteq\nu$ satisfying $\overline{\eta}$, of the ordered product 
    $\usem{\Prod{z}\alpha}(w,\nu)$.

    Since $\overline{\eta}$ belongs to a deterministic expansion of $\chi_\tau$,
    there is at most one such valuation $\nu'$.
  \end{claim}
  
  \begin{proof}
    To prove the claim, first observe that, whenever $w,\nu'\models\overline{\eta}$, since
    $\overline{\eta}$ is $\Phi$-localized the definition of $\alpha_t$ gives
    $\stepsem{\alpha_t}(w,{\widehat\nu'(a_t)})
    =\stepsem{\alpha}(w,{\nu'[z\mapsto \widehat\nu'(a_t)]})$
    at every boundary representative $a_t$, and the definition of $\alpha_t^\circ$ gives
    $\stepsem{\alpha_t^\circ}(w,k)=\stepsem{\alpha}(w,\nu'[z\mapsto k])$
    for every $k$ strictly between $\widehat\nu'(a_{t-1})$ and $\widehat\nu'(a_t)$.
    
    Now, when computing $\usem{\overline{\Psi}_{\overline{\eta}}}(w,\nu)$, the positions of
    variables in $X$ are fixed by $\nu$.  A choice of intermediate positions in the
    compositions defining the programs $\Gamma_r$ is exactly a choice of positions for the
    auxiliary $\sigma$-classes not containing a $\tau$-class.  The Boolean parts $\eta_t$
    ensure that such a choice contributes only when it extends $\nu$ to a
    valuation $\nu'$ satisfying $\overline{\eta}$; otherwise one of the atomic program
    relations $\eta_t(\alpha_t^\circ)$ 
    contributes $\zero$.  If it does extend to such a valuation $\nu'$, then the semantics
    of program composition multiplies, from left to right, the boundary factors and the
    products over the open refined intervals.  By the two identities above, this is
    exactly the ordered product $\prod_{k=1}^{|w|}\stepsem{\alpha}(w,\nu'[z\mapsto k])$.
    
    Notice that $\prod_{k=1}^{|w|}\stepsem{\alpha}(w,\nu'[z\mapsto k])
    =\usem{\Prod{z}\alpha}(w,\nu)$ since $\nu'\restrict X=\nu$ and 
    $\Free\alpha\subseteq X\cup\{z\}$.
  \end{proof}
  
  The deterministic expansion of $\chi_\tau$ gives exactly one member
  $(U,\sigma,\overline{\eta})$ and valuation $\nu'$ of $U$ extending $\nu$ and satisfying
  $\overline{\eta}$ for every $\tau$-compatible valuation $\nu$, and none for valuations
  incompatible with $\tau$.  Hence, summing the \wLTLf $\tau$-chains
  $\overline{\Psi}_{\overline{\eta}}$ obtained from all members $(U,\sigma,\overline{\eta})$
  of the expansion yields precisely $\Ifthen{\chi_\tau}{\Prod{z}\alpha}$.
\end{proof}

\begin{proof}[Proof of \Cref{thm:wfo-to-wltl-chains}]
  By \Cref{lem:wfo-normal-form} (normal form for \wFO), it is enough to consider formulas
  of the form $\Sum{y_1,\ldots,y_M}\Prod{z}\alpha$, where the variables $y_1,\ldots,y_M$
  are fresh and $\Free{\alpha}\subseteq X\cup Y\cup\{z\}$, with $X=\{x_1,\ldots,x_N\}$ and
  $Y=\{y_1,\ldots,y_M\}$.  Indeed, guarded finite sums remain finite sums of guarded
  components, and the Boolean guard $\chi_\tau$ does not involve the summed variables $Y$.

  Let $\sigma$ range over all order types on $X\cup Y$ whose restriction to $X$ is
  $\tau$.  Then
  \[
    \Ifthen{\chi_\tau} {\Bigl(\Sum{Y}\Prod{z}\alpha\Bigr)}
    \equiv
    \sum_{\sigma\restrict X=\tau}
      \Sum{Y}(\Ifthen{\chi_\sigma}{\Prod{z}\alpha}),
  \]
  since every valuation of $X\cup Y$ has a unique order type.  By
  \Cref{prop:product-formulas-pg}, each guarded product
  $\Ifthen{\chi_\sigma}{\Prod{z}\alpha}$ is equivalent to a finite sum of
  \wLTLf $\sigma$-chains.

  Let $\overline{\Psi}=(\alpha_0,\Psi_1,\alpha_1,\ldots,\Psi_q,\alpha_q)$ be a \wLTLf
  $\sigma$-chain.  Write
  $D_0\prec_\sigma D_1\prec_\sigma\cdots\prec_\sigma D_q$ for the $\sigma$-classes and
  $C_0\prec_\tau C_1\prec_\tau\cdots\prec_\tau C_m$ for the $\tau$-classes.  Since
  $\sigma$ extends $\tau$, each $C_r$ is contained in a unique class $D_{j_r}$.  
  Define the projection $\overline{\Psi}\restrict\tau
  =(\alpha_{j_0},\Gamma_1,\alpha_{j_1},\ldots,\Gamma_m,\alpha_{j_m})$ as follows.  For
  $1\leq r\leq m$, let $\Gamma_r$ be the composition of the pieces of
  $\overline{\Psi}$ between $D_{j_{r-1}}$ and $D_{j_r}$:
  \[
    \Gamma_r
      =
    \Psi_{j_{r-1}+1};\alpha_{j_{r-1}+1};
    \cdots;
    \Psi_{j_r-1};\alpha_{j_r-1};\Psi_{j_r},
  \]
  with the evident convention that this is just $\Psi_{j_r}$ when
  $j_r=j_{r-1}+1$.  This is a \wLTLf program by repeated use of the composition
  constructor.

  \begin{claim}
    For every word $w$ and valuation $\nu$ of $X$ compatible with $\tau$, the value
    $\usem{\overline{\Psi}\restrict\tau}(w,\nu)$ is exactly the sum of
    $\usem{\overline{\Psi}}(w,\nu')$ over all valuations $\nu'$ for $X\cup Y$ extending
    $\nu$ and compatible with $\sigma$.  This can be written
    $$
    \Sum{Y}(\Ifthen{\chi_\sigma}{\overline{\Psi}})
    \equiv
    \Ifthen{\chi_\tau}{\overline{\Psi}\restrict\tau} \,.
    $$
  \end{claim}
  
  \begin{proof}
    Indeed, variables of $Y$ lying in a $\sigma$-class that also contains a variable from
    $X$, or contains $\fst$ or $\lst$, are forced to the corresponding boundary position
    by $\chi_\sigma$ and $\nu$, and therefore require no summation.  The remaining
    $\sigma$-classes are exactly the classes strictly between two consecutive
    $\tau$-classes.  Choosing the intermediate positions in the compositions $\Gamma_r$ is
    the same thing as choosing with $\nu'$ positions for these remaining classes, in the
    order prescribed by $\sigma$.  For each such choice, the semantics of program
    composition multiplies the same factors, in the same left-to-right order, as the
    original $\sigma$-chain.  Summing over all choices of intermediate positions is
    therefore precisely summing over all extensions $\nu'\supseteq\nu$ compatible with the
    order type $\sigma$.  This proves the claim.
  \end{proof}

  Applying the projection $\overline{\Psi}\restrict\tau$ to every \wLTLf $\sigma$-chain
  $\overline{\Psi}$ obtained from \Cref{prop:product-formulas-pg} for the guarded product
  $\Ifthen{\chi_\sigma}{\Prod{z}\alpha}$, and summing over the finitely many order types
  $\sigma$ extending $\tau$, gives a finite sum of \wLTLf $\tau$-chains equivalent to the
  guarded normal-form summand $\Ifthen{\chi_\tau}{\Bigl(\Sum{Y}\Prod{z}\alpha\Bigr)}$.
  Summing over the finitely many normal-form summands proves the theorem.
\end{proof}


\subsection{Proof of the localization lemma} 
\label{sub:proof_of_the_localization_lemma}

We first explain how to localize a test which is given by a pair of simple forward \LTL
programs.

\begin{lemma}[Elementary localization]\label{lem:elementary-localization}
  Let $\pi$ and $\pi'$ be simple forward \LTL programs.  
  Consider the \FO \emph{test} formula $\phi(x,x',z)=\pi^\sharp(x,z)\wedge\pi'^\sharp(z,x')$
  where $\pi^\sharp$ and $\pi'^\sharp$ are the \FO formulas equivalent to $\pi$ and 
  $\pi'$ respectively.  We can construct an \FO \emph{local} formula $\vartheta(z)$ and an
  \FO \emph{context} formula $\theta(x,x',y,y')$ such that, 
  \begin{equation}
    \phi(x,x',z) \equiv \vartheta(z) \wedge \exists y \exists y' 
    \big( \theta(x,x',y,y') \wedge y\leq z\leq y' \big) \,.
    \label{eq:elementary-localization}
  \end{equation}
  Moreover, the context formula is \emph{unambiguous} in the following sense:
  for every word $w\in\Sigma^{+}$ and pair of positions $i,i'\in\pos{w}$ there is at most
  one pair of positions $j,j'\in\pos{w}$ such that $\theta(i,i',j,j')$ holds.
\end{lemma}

\begin{proof}
  Let $\vartheta(z)$ be the \FO formula equivalent to the \LTL formula
  $\existsp{\pi^{-1}}\wedge\existsp{\pi'}$.
  
  Let $w\in\Sigma^{+}$ and $i,i'\in\pos{w}$.
  Assume that $w,i\models\existsp{\pi}$ and $w,i'\models\existsp{\pi'^{-1}}$.
  Then, there are unique positions $k,\ell,k',\ell'$ such that
	\begin{align*}
	  w,i,k &\models\min\pi, &
	  w,i,\ell &\models\max\pi,\\
	  w,i',k' &\models\min(\pi'^{-1}), &
	  w,i',\ell' &\models\max(\pi'^{-1}) \,.
	\end{align*}
  By \Cref{lem:convexity} applied to $\pi$ and applied, in its dual form, to $\pi'$,
  and by the definitions of the first and last targets, for all positions $n$ we have
  \begin{align*}
    w,i,n\models\pi &\quad\text{iff}\quad 
    k\leq n\leq\ell \text{ and } w,n\models\existsp{\pi^{-1}} \\
    w,n,i'\models\pi' &\quad\text{iff}\quad 
    k'\leq n\leq\ell' \text{ and } w,n\models\existsp{\pi'} \,.
  \end{align*}
  Let $j=\max(k,k')$, $j'=\min(\ell,\ell')$.
  We deduce that the formula $\phi$ is localized to $\vartheta$ in the interval $[j,j']$ 
  and is false outside this interval. More precisely, for all positions $n$ we have
  \begin{align*}
    w\models\phi(i,i',n) &\quad\text{iff}\quad 
    j\leq n\leq j' \text{ and } w\models\vartheta(n) \,.
  \end{align*}
  
  Define the \FO formula $\theta(x,x',y,y')$ 
  saying that $y=\max(k,k')$ and $y'=\min(\ell,\ell')$ where $k,k',\ell,\ell'$
  are as defined above. Formally, we let $\theta=\theta_1\wedge\theta_2$ 
  where
  \begin{align*}
    \theta_1 &:= \exists u \exists u' \, 
    \big( \min\pi(x,u) \wedge \min\pi'^{-1}(x',u') \wedge y=\max(u,u') \big)
    \\
    \theta_2 &:= \exists u \exists u' \, 
    \big( \max\pi(x,u) \wedge \max\pi'^{-1}(x',u') \wedge y'=\min(u,u') \big) \,.
  \end{align*}
	and
  \begin{align*}
    \min\pi(x,u) &:= 
    \pi^\sharp(x,u) \wedge \big( \forall v\, \pi^\sharp(x,v) \rightarrow u\leq v \big) 
    \\
    \min\pi'^{-1}(x',u') &:= 
    \pi'^\sharp(u',x') \wedge \big( \forall v\, \pi'^\sharp(v,x') \rightarrow u'\leq v \big) 
  \end{align*}  
  Clearly, the context formula $\theta$ is unambiguous. 
  
  We show that \Cref{eq:elementary-localization} holds.
  Let $w\in\Sigma^+$ be a word and $\nu$ be a valuation for $\{x,x',z\}$ on $w$.
  
  If $w,\nu\models\phi(x,x',z)$ then 
  $w,\nu(x)\models\existsp{\pi}$ and $w,\nu(x')\models\existsp{\pi'^{-1}}$.
  From the discussion above, we deduce that $w,\nu$ satisfies the right-hand side of
  \Cref{eq:elementary-localization}.
     
  If $w,\nu\models\exists y \exists y'\, \theta(x,x',y,y')$ then 
  $w,\nu(x)\models\existsp{\pi}$ and $w,\nu(x')\models\existsp{\pi'^{-1}}$.
  Again, from the discussion above, we deduce that if $w,\nu$ satisfies the right-hand side of
  \Cref{eq:elementary-localization} then $w,\nu\models\phi(x,x',z)$.
\end{proof}

\begin{proof}[Proof of \Cref{lem:localizing-finitely-many-tests-pg}]
  We prove that the \FO formula $\chi_\tau$ 
  has a deterministic expansion whose members are all $\Phi$-localized.
  
  Let $C_0\prec_\tau C_1\prec_\tau\cdots\prec_\tau C_M$ be the equivalence classes of
  $\preceq_\tau$ on $\widehat X=X\cup\{\fst,\lst\}$. 
  Fix a representative $a_m\in C_m$ for each $0\leq m\leq M$.
  For each $1\leq m\leq M$, let $\tau_m$ be the order type on $X\cup\{z\}$ obtained from
  $\tau$ by placing $z$ strictly between the consecutive $\tau$-classes $C_{m-1}$ and
  $C_m$.
  
  By \Cref{thm:fo-decomposition}, for each $\phi\in\Phi$ and $1\leq m\leq M$, the formula
  $\chi_{\tau_m}\wedge\phi$ is equivalent to a finite disjunction of $\tau_m$-chains 
  $\big(\overline{\pi}^i\big)_{i\in I_{\phi,m}}$ 
  of simple forward \LTL programs:
  $$
  \chi_{\tau_m}\wedge\phi \equiv \bigvee_{i\in I_{\phi,m}} \overline{\pi}^i \,.
  $$
  We assume that the index sets $I_{\phi,m}$ for $1\leq m\leq M$ and $\phi\in\Phi$
  are pairwise disjoint.  Let $I_m=\bigcup_{\phi\in\Phi}I_{\phi,m}$, 
  and $I=\bigcup_{m} I_{m}$. Notice that since the index sets are pairwise 
  disjoint, for each $i\in I$ there is a unique $m$ such that $i\in I_m$, and for each 
  $i\in I_m$ there is a unique $\phi\in\Phi$ such that $i\in I_{\phi,m}$. This is 
  used implicitly in the following to avoid heavier notation.
  
  For each $i\in I_{\phi,m}$, let $\pi_i,\pi'_i$ be the simple forward \LTL
  programs of $\overline{\pi}_i$ for the intervals $(a_{m-1},z)$ and $(z,a_m)$, and let
  $\psi_i$ be the \FO formula corresponding to the conjunction of the other chain
  components. We have $\Free{\psi_i}\subseteq X$ and 
  $\overline{\pi}_i\equiv\psi_i\wedge\pi_i^\sharp(a_{m-1},z)\wedge\pi_i'^\sharp(z,a_m)$.

  For each $i\in I$, we introduce a pair $(y_i,y'_i)$ of fresh first-order variables.  

  The next step is to apply \Cref{lem:elementary-localization} to each subformula
  $\pi_i^\sharp(a_{m-1},z)\wedge\pi_i'^\sharp(z,a_m)$ with $i\in I_m$.
  Note that $\pi_i,\pi'_i$ are simple forward programs.
  Let $\vartheta_i(z)$ and $\theta_i(a_{m-1},a_m,y_i,y'_i)$ be the \FO formulas given by
  \Cref{lem:elementary-localization}.
  For all $1\leq m\leq M$ and $i\in I_m$, we have
	\begin{align}
    \pi_i^\sharp(a_{m-1},z) \wedge \pi'^\sharp_i(z,a_m) 
		&\equiv 
    \vartheta_i(z) \wedge \exists y_i \exists y'_i
    \big( \theta_i(a_{m-1},a_m,y_i,y'_i) \wedge y_i\leq z\leq y'_i \big) \,.  
    \label{eq:pi-pi'}
	\end{align}
  
  For each $J\subseteq I$, let $Y_J=\{y_i,y'_i\mid i\in J\}$ 
  and define the first-order formula $\Theta_J$ with free variables in $X\cup Y_J$ by
  \begin{equation}
    \Theta_J = \bigwedge_{i\in J} (\psi_i \wedge \theta_i)
    ~\wedge \bigwedge_{i\in I\setminus J} \neg(\psi_i \wedge 
    \exists y_i \exists y'_i \, \theta_i) \,.
    \label{eq:PhiJ}
  \end{equation}
  
  For each $E\subseteq\Phi\times(X\cup Y_J\cup\{\fst,\lst\})$ define the \FO formula
  $\Delta_E$ with free variables in $X\cup Y_J$ by
  \begin{equation}
    \Delta_E = \bigwedge_{(\phi,a)\in E} \phi[a/z]
    ~\wedge \bigwedge_{(\phi,a)\notin E} \neg\phi[a/z] 
    \label{eq:DeltaE}
  \end{equation}
  where $\phi[a/z]$ is obtained from $\phi$ by substituting each occurrence of $z$ with 
  $a$.
  
  Let $\sigma$ be an order type over $X\cup Y_J$ which coincides with $\tau$ on $X$.
  By \Cref{thm:fo-decomposition}, the formula $\chi_\sigma\wedge\Theta_J\wedge\Delta_E$
  can be written as a disjunction of $\sigma$-chains
  $\big(\overline{\eta}_{k}\big)_{k\in K_{J,E,\sigma}}$ 
  of simple forward \LTL programs.  
  By \Cref{lem:chain-disambiguation}, we may assume that the disjunction over 
  $k\in K_{J,E,\sigma}$ of the $\sigma$-chains $(\overline{\eta}_{k})$ is unambiguous.
  We also assume that the index sets $(K_{J,E,\sigma})_{J,E,\sigma}$ are pairwise disjoint.
  
  Finally, define the expansion $\mathcal{E}$ as the set of triples 
  $(X\cup Y_J,\sigma,\overline{\eta}_k)$ where $J\subseteq I$, 
  $\sigma$ is an order type over $X\cup Y_J$ which extends $\tau$, 
  $k\in K_{J,E,\sigma}$ for some $E\subseteq\Phi\times(X\cup Y_J\cup\{\fst,\lst\})$.
  
  \begin{claim}\label{claim:expansion}
    $\mathcal{E}$ is a deterministic expansion of $\chi_\tau$.
  \end{claim}
  
  \begin{proof}
    Fix a word $w\in\Sigma^{+}$.
    Let $(X\cup Y_J,\sigma,\overline{\eta}_k)$ be a member of the expansion and assume 
    that $w,\nu'\models\overline{\eta}_k$ for some valuation $\nu'$ of $X\cup Y_J$.
    By definition, this implies that $\nu'$ is compatible with $\sigma$ and since 
    $\sigma$ extends $\tau$ we deduce that $\nu=\nu'\restrict X$ is compatible with 
    $\tau$, i.e., $w,\nu\models\chi_\tau$.
    
    Conversely, let $\nu$ be a valuation compatible with $\tau$.
    Let $J=\{i\in I\mid w,\nu\models\psi_i\wedge\exists y_i \exists y'_i \, \theta_i\}$.
    Since the context formulas $\theta_i$ are unambiguous, there is a \emph{unique} 
    valuation $\nu'$ on $X\cup Y_J$ extending $\nu$ and such that $w,\nu'\models\Theta_J$.
    Let $\sigma$ be the unique order type on $X\cup Y_J$ compatible with $\nu'$.
    Since $\nu'$ extends $\nu$ and $\nu$ is compatible with $\tau$ we deduce that 
    $\sigma$ extends $\tau$. Finally, let 
    $E=\{(\phi,a)\in\Phi\times(X\cup Y_J\cup\{\fst,\lst\})\mid w,\nu'\models\phi[a/z]\}$.
    We have $w,\nu'\models\chi_\sigma\wedge\Theta_J\wedge\Delta_E$, which is equivalent 
    to the unambiguous disjunctions of the $\sigma$-chains 
    $\big(\overline{\eta}_{k}\big)_{k\in K_{J,E,\sigma}}$. Hence, there is a unique index
    $k\in K_{J,E,\sigma}$ such that $w,\nu'\models\overline{\eta}_k$.
    
    We deduce that $\mathcal{E}$ is a deterministic expansion of $\chi_\tau$.
  \end{proof}
  
  \begin{claim}\label{claim:localization}
    Every member of $\mathcal{E}$ is $\Phi$-localized.
  \end{claim}
  
  \begin{proof}
    Let $(X\cup Y_J,\sigma,\overline{\eta}_k)$ with $k\in K_{J,E,\sigma}$ be a member of
    the expansion $\mathcal{E}$.  Fix a word $w\in\Sigma^+$ and a valuation $\nu$ of
    $X\cup Y_J$ such that $w,\nu\models\overline{\eta}_k$.  We have
    $w,\nu\models\chi_\sigma\wedge\Theta_J\wedge\Delta_E$.
    
    The localization of the $\sigma$-chain $\overline{\eta}_k$ on the boundary points is
    easy.  Since $w,\nu\models\Delta_E$, we deduce that for 
    all $(\phi,a)\in\Phi\times(X\cup Y_J\cup\{\fst,\lst\})$, 
    we have $w,\nu[z\mapsto\widehat\nu(a)]\models\phi$ 
    if and only if $(\phi,a)\in E$.
    Hence, the localization is obtained by setting
    $\vartheta_{\phi,a}=\True$ if $(\phi,a)\in E$ and $\vartheta_{\phi,a}=\False$
    otherwise. 
    
    We turn to the localization on intervals.
    Let $\phi\in\Phi$ and let $a,b\in X\cup Y_J\cup\{\fst,\lst\}$ with $a\precdot_\sigma b$.
    Since $\sigma$ extends $\tau$, there is a unique $1\leq m\leq M$ such that 
    $a_{m-1}\preceq_\sigma a\precdot_\sigma b\preceq_\sigma a_m$.
    The \FO localization formula is
    $$
    \vartheta_{\phi,a,b}(z) = \bigvee_{i\in L}\vartheta_i(z)
		$$
		where
		$$
		L=\{i\in J\cap I_{\phi,m} \mid 
    y_i\preceq_\sigma a\precdot_\sigma b\preceq_\sigma y'_i\} \,.
    $$ 
    with the convention that an empty disjunction is the formula false.
    We get an equivalent \LTL localization formula by
		\Cref{thm:overview-boolean-kamp}(one-free-variable).
    
    Let $p$ be a position with $\widehat{\nu}(a)<p<\widehat{\nu}(b)$.
    Assume that $w,\nu[z\mapsto p]\models\phi$.
    Then, $w,\nu\restrict{X}[z\mapsto p]\models\chi_{\tau_m}\wedge\phi$ and we find 
    $i\in I_{\phi,m}$ such that $w,\nu\restrict{X}[z\mapsto p]\models\overline{\pi}_i$.
    Since 
    $\overline{\pi}_i\equiv\psi_i\wedge\pi_i^\sharp(a_{m-1},z)\wedge\pi_i'^\sharp(z,a_m)$,
    using \Cref{eq:pi-pi'}, we deduce  
    \begin{equation}
      w,\nu\restrict{X}[z\mapsto p]\models 
      \vartheta_i(z)\wedge \exists y_i \exists y'_i
      \big( \theta_i(a_{m-1},a_m,y_i,y'_i) \wedge y_i\leq z\leq y'_i \big) 
      \label{eq:aux}
    \end{equation}
    Therefore, $w,\nu\restrict{X}\models\psi_i\wedge\exists y_i \exists y'_i \, \theta_i$.
    Using $w,\nu\models\Theta_J$, we deduce that $i\in J$, and $i\in J\cap I_{\phi,m}$.
    Since $\theta_i$ is unambiguous and $w,\nu\models\theta_i$, 
    using \Cref{eq:aux} we
    deduce that $\nu(y_i)\leq p\leq\nu(y'_i)$.
    Then, $a\precdot_\sigma b$ and $\widehat{\nu}(a)<p<\widehat{\nu}(b)$ implies
    $i\in L$ since $\nu$ is compatible with $\sigma$.
    Using \Cref{eq:aux} again, we get $w,[z\mapsto p]\models\vartheta_{\phi,a,b}$.
    
    Conversely, assume that $w,[z\mapsto p]\models\vartheta_{\phi,a,b}$ and let 
    $i\in J\cap I_{\phi,m}$ with 
    $y_i\preceq_\sigma a\precdot_\sigma b\preceq_\sigma y'_i$ and 
    $w,[z\mapsto p]\models\vartheta_i$. Since $\nu$ is compatible with $\sigma$, 
    we get $\nu(y_i)\leq p\leq\nu(y'_i)$. Since $w,\nu\models\Theta_J$ and $i\in J$ we 
    have $w,\nu\models\psi_i\wedge\theta_i$.
    We deduce that $w,\nu\restrict{X}[z\mapsto p]$ satisfies the right hand side of  
    \Cref{eq:pi-pi'}. Hence $w,\nu\restrict{X}[z\mapsto p]\models
    \psi_i\wedge\pi_i^\sharp(a_{m-1},z)\wedge\pi_i'^\sharp(z,a_m)$, which is equivalent 
    to $\overline{\pi}_i$. Finally, using $i\in I_{\phi,m}$ we get 
    $w,\nu\restrict{X}[z\mapsto p]\models\phi$.
  \end{proof}
  
  This concludes the proof of \Cref{lem:localizing-finitely-many-tests-pg}.
\end{proof}



\section{\texorpdfstring{Details for \Cref{sec:expressive_power_of_fragments_of_wltl}}{Details for Section 6}} 
\label{app:twowLTL}

\subsection{Future \LTL and aperiodic languages} 
\label{sub:future_ltl_and_aperiodic_languages}

Recall that a language $L\subseteq\Sigma^+$ is \emph{recognized} by a morphism $\eta$ from
$\Sigma^*$ to a finite monoid $M$, if $L=\eta^{-1}(\eta(L))$.
A finite monoid $M$ is aperiodic if there is $N\in\N$ such that for all $m\in M$ we have
$m^N=m^{N+1}$. The least such $N$ is the aperiodic index of $M$ (it is less than $|M|$). A language
$L\subseteq\Sigma^+$ is \emph{aperiodic} if it is recognized by a morphism to some aperiodic monoid.

A language $L\subseteq\Sigma^+$ is definable in future \LTL if there is a future \LTL formula
$\varphi$ such that $w\in L$ iff $w,1\models\varphi$ for all $w\in\Sigma^+$.
Notice that, if $\varphi$ is a future \LTL formula
then, for all words $w\in\Sigma^+$ and positions $i\in\pos{w}$, we have $w,i\models\varphi$ iff the
suffix of $w$ starting at position $i$ satisfies $\varphi$.

A language $L\subseteq\Sigma^+$ is aperiodic if and only if it is definable in future \LTL, cf.\
the survey \cite{DiGa08Thomas} where many other characterizations (\FO, star-free, etc.) are
established.

It follows easily that, given a finite set $T$ of future LTL formulas, there is a morphism $\eta$ from $\Sigma^*$ to a finite aperiodic monoid $M$ which \emph{determines} $T$. This means that there is a map $\tau\colon M\to2^T$ such that for all $w\in\Sigma^+$ and $\varphi\in T$ we have $w,1\models\varphi$ iff $\varphi\in\tau(\eta(w))$.


\subsection{\wLTLmx is less expressive than \wLTL} 
\label{sub:_wltlmx_is_less_expressive_than_wltl}

Note that the proof of \Cref{lem:wltl-normal-form} also shows that every \wLTLmx formula is equivalent to a finite sum of simple \wLTL formulas generated by
\begin{equation}
  \Phi ::= \alpha \mid \wX{\alpha}{\Phi} \mid \wY{\alpha}{\Phi} \mid \wU{\alpha}{\Phi} \mid \wS{\alpha}{\Phi}.
  \label{eq:simple-2wLTL}
\end{equation} 

\proptwowltlhadamard*
\begin{proof}
  Let $\Sigma=\{a\}$. We will denote by $w_n$ the word $a^n$.
	Let $\Psi_1=\wS{p}{(\Ifthen{\Fst}{\one})}$ and
  $\Psi_2=\wU{q}{(\Ifthen{\Lst}{\one})}$.
  On the word $a^n$ at position $i$, we have $\usem{\Psi_1\times \Psi_2}(w_n,i)=p^{i-1}q^{n-i}$.
	
  Suppose for the sake of a contradiction that there was a formula $\Theta$ in \wLTLmx with the same semantics. We may assume that $\Theta$ is a finite sum of \emph{simple} \wLTL formulas.
  
	\begin{claim}\label{claim:one-letter-ltl} 
		There is $K$ such that, for every sufficiently large $n$ and all positions $j,j'$ with $K<j,j'<n-K$, we have $\stepsem{\alpha}(w_n,j)=\stepsem{\alpha}(w_n,j')$ for every step expression $\alpha$ occurring in $\Theta$.
	\end{claim}

	\begin{proof}
		We  construct $K$ such that for all positions $K<j,j'<n-K$ we have $w_n,j\models\varphi$
		if and only if $w_n,j'\models\varphi$ for every Boolean \LTL formula $\varphi$ occurring in
		$\Theta$.
		One way to see this is to mark the current position and use
	  an aperiodic monoid recognizing the resulting language of marked words: beyond its
	  aperiodicity index, additional $a$'s on either side of the mark do not change the monoid
	  value. Taking a common bound across the finitely many \LTL formulas gives the 
	  required bound $K$.		

		Since step expressions are built from constants using Boolean \LTL tests, the above result
		implies $\stepsem{\alpha}(w_n,j)=\stepsem{\alpha}(w_n,j')$ for every step expression $\alpha$
		occurring in $\Theta$.
	\end{proof}
	
	Let $B$ be larger than the maximal length of a simple formula in $\Theta$.
	Let $n$ be sufficiently large and $i$ be a position in $w_n$ such that
	$K+B<i<n-K-B$ ($i$ is far enough from the first and last positions of $w_n$).
	Since the semiring $\N[p,q]$ is cancellation-free, there is one simple summand $\Phi$ of $\Theta$ such that $\usem{\Phi}(w_n,i)=\usem{\Theta}(w_n,i)=p^{i-1}q^{n-i}$ and the other summands of $\Theta$ must evaluate to $\zero$. 
	
	Write $\Phi=\alpha_0 \Z_1 \alpha_1 \Z_2 \alpha_2 \cdots \Z_N \alpha_N$ where $\alpha_\ell$ are \stepLTL formulas and $\Z_1,\ldots,\Z_N$ are weighted modalities. Let $\Phi_N=\alpha_N$ and $\Phi_j=\alpha_j\Z_{j+1}\Phi_{j+1}$ for $0\leq j<N$.

	A sequence $\overline{\imath}=i_0,i_1,\ldots,i_N$ of positions in $w_n$ is compatible with $\Phi$ if for all $0\leq j<N$ we have $i_{j+1}=1+i_j$ if $\Z_{j+1}=\X$, $i_{j+1}\geq i_j$ if $\Z_{j+1}=\nU$, and similarly for $\Y$ and $\nS$. We define inductively the value $\usem{\Phi_j}(w_n,{i_j,\ldots,i_N})$ by
	$\usem{\Phi_N}(w_n,{i_N})=\usem{\alpha_N}(w_n,{i_N})$, 
	$\usem{\Phi_j}(w_n,{i_j,\ldots,i_N})= \big(\prod_{i_j\leq\ell<i_{j+1}}\usem{\alpha_j}(w_n,\ell)\big) \usem{\Phi_{j+1}}(w_n,{i_{j+1},\ldots,i_N})$ if $\Z_{j+1}$ is $\X$ or $\nU$, and
	similarly when $\Z_{j+1}$ is $\Y$ or $\nS$.
	Using again the properties of the semiring $\N[p,q]$, there is one sequence $\overline{\imath}$ compatible with $\Phi$ starting with $i_0=i$ such that $\usem{\Phi}(w_n,\overline{\imath})=\usem{\Phi}(w_n,i)=p^{i-1}q^{n-i}$ and the value is zero for the other sequences.

	Assume that $K<i_j<n-K-1$ for all $0\leq j\leq N$, and let $\overline{\imath}^+$ be the sequence obtained from $\overline{\imath}$ by incrementing all positions by 1. Using \Cref{claim:one-letter-ltl} we obtain $\usem{\Phi}(w_n,\overline{\imath}^+)=\usem{\Phi}(w_n,\overline{\imath})=p^{i-1}q^{n-i}$, a contradiction with $\usem{\Theta}(w_n,i+1)=p^{i}q^{n-i-1}$.

	Assume now that the above condition is not satisfied.
	Since $N<B$ and $K+B<i<n-K-B$ we find $0\leq\ell<N$ such that $|i_{\ell+1}-i_\ell|\geq2$
	and $K<i_j<n-K-1$ for all $0\leq j\leq\ell$. Since $\overline{\imath}$ is compatible with $\Phi$, the modality $\Z_{\ell+1}$ must be $\nU$ or $\nS$.
	Let $\overline{\imath}'$ be the sequence obtained from $\overline{\imath}$ by incrementing by 1 the positions from $0$ to $\ell$ and keeping unchanged the positions from $\ell+1$ to $N$.
	If $\Z_{\ell+1}=\nS$ then, using \Cref{claim:one-letter-ltl}, we see that $\usem{\Phi}(w_n,\overline{\imath}') =\usem{\alpha_\ell}(w_n,i_\ell)\times\usem{\Phi}(w_n,\overline{\imath}) =\usem{\alpha_\ell}(w_n,i_\ell)\times p^{i-1}q^{n-i}$. Notice that the factor $\usem{\alpha_\ell}(w_n,i_\ell)$ is non-zero since it already occurs in $\usem{\Phi}(w_n,\overline{\imath})=p^{i-1}q^{n-i}$. This is a contradiction with $\usem{\Theta}(w_n,i+1)=p^{i}q^{n-i-1}$. We argue similarly when $\Z_{\ell+1}=\nU$.
	This concludes the proof.
\end{proof}


\subsection{Pure-future \wLTLf less expressive than \wLTLf} 
\label{app:sub:pure_future_wltl}

Let the alphabet be $\Sigma=\{a,b,c\}$.

\proppurefuturewltl*

\subparagraph{\wLTLf formulas as sums over segment weightings} 
\label{par:pure_future_wltl_formulas_as_sums_over_segment_weightings}

Fix a \wLTLf formula $\Phi$. The value of $\Phi$ at the first position of $w$ will be written as a
sum over ways of cutting $w$ into boundedly many segments and weighting each segment by one step
formula.

\begin{definition}\label{def:runs}
  Let $m,n\ge1$. An \emph{$n$-segment weighting of length $m$} is an assignment $\kappa\colon
  i\mapsto\beta_i$ ($1\le i\le m$) of step formulas of $\Phi$, or the constant~$1$, to the
  positions $1,\dots,m$ that changes its value at most $n-1$ times, i.e., there are at most $n-1$
  positions $1<i\leq m$ with $\beta_i\ne\beta_{i-1}$; these positions are called the \emph{boundary
  positions} of the weighting. Thus the boundary positions cut $\{1,\dots,m\}$ into at most $n$
  segments, on each of which the assignment is constant. The \emph{value} of the weighting $\kappa$
  on a word $w$ of length $m$ is
  \[
  \val(w,\kappa)=\prod_{i=1}^{m} \stepsem{\beta_i}(w,i) \,.
  \]
\end{definition}

\begin{lemma}\label{lem:runs}
  There are $K\ge1$ and, for every $m\ge1$, a multiset $W_m$ of $K$-segment weightings of length $m$
  such that $\usem{\Phi}(w,1)=\sum_{\kappa\in W_m}\val(w,\kappa)$ for every word $w$ of length $m$.
\end{lemma}

\begin{proof}
  By \Cref{lem:wltl-normal-form}, $\Phi$ is equivalent to a finite sum of \emph{simple} formulas
  $\alpha_1\Z_1\alpha_2\Z_2\cdots\Z_{k-1}\alpha_k$ with $\Z_\ell\in\{\X,\nU\}$.
  Unfolding the semantics of $\X$ and $\nU$ (Table~3) from position~$1$ shows that the value of a
  simple formula on $w$, with $m=|w|$, is obtained by choosing the target position of each modality:
  \[
  \sum_{1=j_0\le j_1\le\dots\le j_{k-1}\le m}~
  \bigg( \prod_{\ell=1}^{k-1}~\prod_{i=j_{\ell-1}}^{j_\ell-1} \stepsem{\alpha_\ell}(w,i) \bigg)
  \times \stepsem{\alpha_k}(w,j_{k-1}),
  \]
  where the sum is restricted to sequences with $j_\ell=j_{\ell-1}+1$ whenever $\Z_\ell=\X$.
  Each such sequence yields the weighting that assigns $\alpha_\ell$ to the positions of
  $[j_{\ell-1},j_\ell)$, $\alpha_k$ to $j_{k-1}$ and the constant $1$ to the positions after
  $j_{k-1}$; it changes its value at most $k$ times, so it is a $(k+1)$-segment weighting, and the
  set of sequences, hence of weightings, only depends on $m$. For a sum of simple formulas, take
  the multiset-union of the multisets of weightings 
	and let $K-2$ be the largest number of weighted modalities ($\X$ or $\nU$) of a summand.
\end{proof}


\begin{proof}[Proof of \Cref{prop:pure-future-wltl}]
  Suppose that there is a pure future \wLTLf formula $\Phi$ such that
  $\usem{\Phi}(w,1)=\usem{\Psi}(w,1)$ for all $w\in\Sigma^+$. Let $T$ be the set of future \LTL
  formulas occurring in the tests of $\Phi$. Let $\eta$ be a morphism from $\Sigma^*$ to a finite
  aperiodic monoid $M$ which \emph{determines} $T$.
  Let $N$ be the aperiodic index of $M$. Put $q=N+1$ and consider the two blocks
  \[
  B=c\,(b^{q}a)^{q+1},\qquad B'=c\;b^{q+1}\,a\;b^{q-1}\,a\;(b^{q}a)^{q-1},
  \]
  that is, $B'$ is $B$ with the first $a$ shifted one position to the right. Fix $n\ge1$ (to be
  chosen at the end), let $u=B^n$, and for $1\le i\le n$ let $u^{(i)}$ be $u$ with its $i$-th block
  replaced by $B'$. These words are fixed for the rest of the proof. Since every block starts with
  $c$, the test $b\nS a$ evaluates blockwise; in $B$ it fails at $c$ and at the first group $b^q$
  and holds everywhere else, and in $B'$ the first group has one position more. So
  by~\eqref{eq:value}
  \begin{equation}\label{eq:halve}
    \usem{\Psi}(u^{(i)},1)=\tfrac12\,\usem{\Psi}(u,1)\qquad(1\le i\le n).
  \end{equation}

  For a finite set of words $L\subseteq\Sigma^*$, let $\etams(L)=\multiset{\eta(v)\mid v\in L}$ be
  the multiset of monoid elements associated with the words of $L$. For a word $w\in\Sigma^*$, we
  denote by $\suff{w}$ the set of suffixes of $w$.

  \begin{claim}\label{claim:block} 
    We have $\eta(B)=\eta(B')$ and $\etams(\suff{B})=\etams(\suff{B'})$.
  \end{claim}

  \begin{proof}
    This follows easily from the choice of $q=N+1$ where $N$ is the aperiodic index of $M$. Indeed,
    from $\eta(b^{q-1})=\eta(b^q)=\eta(b^{q+1})$ we get $\eta(B)=\eta(B')$. For the suffixes, we
    have $\eta(b^pa(b^qa)^q)=\eta(b^pab^{q-1}a(b^qa)^{q-1})$ for all $0\leq p\leq q$ and, using
    $\eta(b^{q-1}a(b^qa)^{q-1})=\eta((b^qa)^q)=\eta((b^qa)^{q-1})$ we also get
    $\eta(b^qa(b^qa)^{q-1})=\eta(b^{q+1}ab^{q-1}a(b^qa)^{q-1})$.
  \end{proof}

  \begin{claim}\label{claim:val}
    Let $1\le i\le n$ and let $\kappa\in W_{|u|}$ be a weighting without a boundary position in the
    $i$-th block of $u$. Then $\val(u^{(i)},\kappa)=\val(u,\kappa)$.
  \end{claim}

  \begin{proof}
    Since $u=B^n$ and $u^{(i)}=B^{i-1}B'B^{n-i}$, they share the suffixes of $B^{n-i}$. By
    \Cref{claim:block}, we have $\eta(B)=\eta(B')$ and we deduce that
    $\eta(vBB^{n-i})=\eta(vB'B^{n-i})$ for all words $v$, in particular, for all suffixes of
    $B^{i-1}$. Since $M$ determines $T$, we deduce that all factors of $\val(u,\kappa)$ and
    $\val(u^{(i)},\kappa)$ outside block $i$ agree. Using again the fact that $M$ determines $T$,
    we see that the factor contributed by block $i$---an interval without boundary positions of
    $\kappa$---depends only on the multiset of monoid values, which is the same in both words:
    $\etams(\suff{B})\cdot\eta(B^{n-i})=\etams(\suff{B'})\cdot\eta(B^{n-i})$ by \Cref{claim:block}.
  \end{proof}

  Sum the assumed identity $\usem{\Phi}(u^{(i)},1)=\usem{\Psi}(u^{(i)},1)$ over $i=1,\dots,n$.
  By~\eqref{eq:halve} the right-hand sides add up to $\frac n2\,\usem{\Psi}(u,1)$. 
  Let $K$ and $W_{|u|}$ be as in \Cref{lem:runs}. 
  Write each $\usem{\Phi}(u^{(i)},1)$ as a sum over the weightings $\kappa\in W_{|u|}$
  (\Cref{lem:runs}; note that $|u^{(i)}|=|u|$). A
  $K$-segment weighting has boundary positions in at most $K-1$ blocks, so \Cref{claim:val}
  applies to it for at least $n-K+1$ values of $i$. Dropping the other pairs $(\kappa,i)$, which
  contribute non-negative terms, gives
	\begin{align*}
    \tfrac n2\, \usem{\Psi}(u,1) 
		&=\sum_{i=1}^{n}\sum_{\kappa\in W_{|u|}}\val(u^{(i)},\kappa) 
    \ge (n-K+1)\sum_{\kappa\in W_{|u|}}\val(u,\kappa)=(n-K+1)\,\usem{\Psi}(u,1) \,.
	\end{align*}
  As $\usem{\Psi}(u,1)>0$ this forces $n\le 2K-2$, which fails if we choose $n=2K-1$. This proves
  \Cref{prop:pure-future-wltl}. 
\end{proof}



\end{document}